\documentclass[12pt]{article}
\usepackage[T1]{fontenc}
\usepackage{lmodern}
\usepackage{amsmath,amssymb,mathtools}
\usepackage{mathrsfs}
\usepackage[left=2.5cm,right=2.5cm,top=2.5cm,bottom=3cm]{geometry}
\usepackage{graphicx}
\usepackage[section]{placeins}

\usepackage{booktabs}
\usepackage{rotating}
\usepackage{enumitem}
\setlist[itemize]{beginpenalty=10000}
\usepackage{xcolor}
\usepackage{tikz}   
\usetikzlibrary{arrows.meta,calc,decorations.pathmorphing,decorations.pathreplacing,decorations.markings,positioning}
\definecolor{phaseA}{HTML}{1F4E9C}
\definecolor{phaseB}{HTML}{C44E52}
\definecolor{neutral}{HTML}{555555}
\definecolor{matter}{HTML}{1B7F79}
\tikzset{%
  scalar/.style={thick, dash pattern=on 3pt off 2pt},
  fermion/.style={thick, postaction={decorate}, decoration={markings, mark=at position 0.55 with {\arrow{Stealth[length=5pt]}}}},
  vector/.style={thick, decorate, decoration={snake, amplitude=1.3pt, segment length=5pt}},
  vertex/.style={circle, fill=black, inner sep=1.3pt},
  insertion/.style={inner sep=0pt, font=\large},
}
\usepackage[nosort]{cite}
\usepackage[colorlinks=true,citecolor=blue!90!black,linkcolor=blue!90!black,%
            urlcolor=red!70!black,linktocpage=true]{hyperref}
\numberwithin{equation}{section}
\allowdisplaybreaks[1]
\newcommand{\CN}{\mathcal{N}}
\newcommand{\R}{\mathbb{R}}

\newcommand{\Z}{\mathbb{Z}}

\newcommand{\CM}{\mathcal{M}}

\usepackage{etoolbox}
\usepackage{array}

\begin{document}

\begin{titlepage}
\begin{center}
~\\[10pt]
{\fontsize{30pt}{37pt}\selectfont Magnetic Vortex Lines and\\ Their Fractional Endpoints\par}
\vskip25pt
Sven Harder and Adar Sharon
\vskip10pt
{\it Mani L.\,Bhaumik Institute for Theoretical Physics,\\[-2pt] Department of Physics and Astronomy,}\\[-2pt]
{\it University of California, Los Angeles, CA 90095, USA}\\[4pt]
\bigskip
\end{center}
\noindent Vortex lines, thin solenoids of magnetic flux, are the basic magnetic line operators of 2+1 dimensional gauge theories. We study vortex lines of flux~$\pi$, whose endpoints are operators of half-integer magnetic charge, in four critical gauge theories at a large number of flavors: scalar QED$_3$, QED$_3$, Gross-Neveu-QED$_3$ and Higgs-Yukawa-QED$_3$. Many of these lines carry an 't Hooft anomaly which forbids them from becoming trivial at long distances. We determine in each theory whether the line becomes a nontrivial conformal line or breaks a symmetry spontaneously. When the line is conformal, we compute the scaling dimensions of its endpoints and use them to diagnose dualities. In scalar QED$_3$ the line breaks a $\mathbb{Z}_2$ symmetry at large numbers of flavors, but we argue that below a critical number, which we estimate to lie between four and five, it flows to a conformal line, which for one flavor is dual to the halon of the $O(2)$ model. In Higgs-Yukawa-QED$_3$ we find two new conformal lines, exchanged by its self-duality, which we expect to flow to the electric and magnetic anyons of the $\mathbb{Z}_2$ gauge theory in which the Higgs field condenses. With two flavors, where Higgs-Yukawa-QED$_3$ is conjectured to be dual to the self-dual multicritical point of the staggered Fradkin-Shenker model, we find that the endpoints support an emergent mirror symmetry at a similar level to local operators.
\vfill
\end{titlepage}

\setcounter{tocdepth}{2}
{\renewcommand{\baselinestretch}{.88}\parskip=0pt \tableofcontents}
\newpage

\section{Introduction}\label{sec:intro}

A quantum field theory is not specified by its local operators alone. Its extended operators, such as lines and surfaces, encode its global structure, its phases and its response to probes, and they often detect physics invisible to local operators. Line defects are the simplest of them, and among the most natural: they describe impurities in materials~\cite{Sachdev:1999qi,Andrei:2018die}, heavy particles moving through a medium, and the probes which diagnose confinement~\cite{Wilson:1974sk}. Even when the bulk theory is conformal, a line defect can have its own renormalization group (RG) flow, which is a separate dynamical question and part of the theory data~\cite{Cuomo:2021rkm}. In gauge theories Wilson lines insert a heavy electric charge, and their magnetic counterparts insert a flux.

Defects that carry magnetic flux are informative probes. In 3+1 dimensions 't~Hooft lines are the worldlines of heavy magnetic monopoles. Together with Wilson lines they are the order parameters for phases of gauge theories~\cite{tHooft:1977nqb}, and electric-magnetic duality exchanges the two~\cite{Kapustin:2005py}. There are also magnetic defects of codimension two, thin solenoids around which the gauge field has a fixed holonomy, such as the surface operators of Gukov and Witten in 3+1 dimensions~\cite{Gukov:2006jk,Gomis:2007fi,Drukker:2008wr,Gukov:2014gja}. In 2+1 dimensions, these defects are the vortex lines~\cite{Drukker:2008jm,Kapustin:2012iw,Drukker:2012sr,Hosomichi:2021gxe}, which we discuss in this paper. While the flux of a monopole spreads isotropically, that of a vortex line is collimated to a line: in Maxwell theory it is a localized magnetic field, a pinning field defect for the magnetic flux, and the line describes a probe with fractional charge under the magnetic symmetry. The lines with flux $\pi$ are singled out, because they are invariant under charge conjugation. In a $\Z_2$ gauge theory they flow to the magnetic anyon~\cite{Kitaev:1997wr}.

When a line can end, its endpoints are operators in their own right: at a conformal point they have scaling dimensions, just like local operators, but they can carry charges that no local operator carries. Vortex lines give the sharpest example. In a $U(1)$ gauge theory in 2+1 dimensions the magnetic flux is conserved and carried by monopole operators, which are among the most important observables of the theory. At the critical point monopole operators are the order parameter of the valence-bond solid~\cite{Read:1989zz,Read:1990zza,Senthil:2004fuw}, and in Dirac spin liquids the monopoles decide whether the spin liquid is stable~\cite{Hermele:2004hkd,Song:2018ccm,Song:2018ial}. A local monopole operator carries an integer flux, while the endpoints are \emph{fractional monopoles}~\cite{Delmastro:2022pfo,Brennan:2022tyl,Bhardwaj:2022dyt,Brennan:2025acl,Komargodski:2025jbu} of charge~$\pm\alpha$ mod~1 for holonomy~$e^{2\pi i\alpha}$. For the $\pi$-flux line it is a half-monopole, with half the flux of the minimal local monopole. Its dimension is a new observable, in a sector of the theory that no local operator reaches.

Conformal lines and their endpoints also serve as observables to test dualities. A duality relates line operators~\cite{Kapustin:2012iw,Drukker:2012sr,Assel:2015oxa,Dimofte:2019zzj} and their endpoints, whose scaling dimensions provide a nontrivial test. Most proposed dualities and emergent symmetries of critical gauge theories in 2+1 dimensions~\cite{Son:2015xqa,Wang:2015qmt,Metlitski:2015eka,Aharony:2015mjs,Seiberg:2016gmd,Karch:2016sxi,Wang:2017txt} are tested on a handful of local operators. We extend these tests to the endpoints of vortex lines, as~\cite{Gabai:2022vri,Gabai:2022mya} did for the endpoints of Wilson lines in Chern-Simons (CS) matter theories.

The large-$N_f$ expansion allows us to compute observables on both sides order by order in~$1/N_f$ and extrapolate the results to a smaller number of flavors at which the duality is proposed. Unfortunately, in some cases the extrapolation fails, most strikingly in abelian gauge theories with scalar matter. In scalar QED$_3$ many local operator dimensions at $\mathcal{O}(1/N_f)$ violate unitarity at small~$N_f$: the flavor-singlet mass operator has $\Delta=2-48/(\pi^2N_f)$, and the flavor-adjoint one has $\Delta=1-16/(\pi^2N_f)$, which is below the unitarity bound~$\frac12$ at $N_f=2$~\cite{Kaul:2008xw,Benvenuti:2019ujm}. The same happens in easy-plane scalar QED$_3$ at $N_f=2$~\cite{Benvenuti:2019ujm}. The dimensions of magnetically charged operators in these theories provide an exception. They are computed via radial quantization from a saddle point on the sphere with magnetic flux, and agree well with numerical results down to a few flavors~\cite{Metlitski:2008dw,Dyer:2015zha,Chester:2022wur,Chester:2023njo,Chester:2025uxb}. The endpoints of vortex lines are computed from the same kind of saddle, on a sphere pierced by the line, and we hope that they share the good extrapolation behavior.

In this paper we study the magnetic defects of four critical $U(1)$ gauge theories in 2+1 dimensions, namely scalar QED$_3$, QED$_3$, Gross-Neveu-QED$_3$ (GNQED$_3$) and Higgs-Yukawa-QED$_3$ (HYQED$_3$), with an emphasis on the $\pi$-flux line. Working at large~$N_f$, we follow each line from its definition in the ultraviolet (UV) to its fate in the infrared (IR). For conformal lines we compute the defect entropy and the scaling dimensions of local defect and endpoint operators. We extrapolate the endpoint dimensions to small~$N_f$ to test the proposed dualities and emergent symmetries of these theories.

\subsection{Vortex Lines and Their Endpoints}\label{ssec:intro-lines}

In $U(1)$ gauge theories in 2+1 dimensions the magnetic flux is the charge of a global symmetry, $U(1)_\CM$, whose charged local operators are the monopole operators~\cite{Borokhov:2002ib}. The simplest probe of this symmetry is a thin solenoid: a \emph{vortex line}~$V_\alpha$, around which the gauge field has the holonomy~$e^{2\pi i\alpha}$. Its endpoints carry the magnetic charge
\begin{equation}\label{eq:intro-endpoint}
q_\CM\in\pm\alpha+\Z~.
\end{equation}

In a theory with charged matter at a critical point, a vortex line defined in the UV by a solenoid does not keep its flux in the IR. The matter responds to the flux and screens or antiscreens it~\cite{Barkeshli:2025cjs,Komargodski:2026vwn}.

The $\pi$-flux line, $\alpha=\frac12$, is especially interesting. Charge conjugation, time reversal and reflection reverse the flux, and they map the $\pi$-flux line to itself only up to a large gauge transformation. If the line preserves one of these symmetries, it carries an anomaly with $U(1)_\CM$~\cite{Komargodski:2025jbu}: its endpoints, the half-monopoles, come in degenerate pairs, and the line cannot flow to a single trivial line. It must instead flow to a nontrivial conformal line, a pair of degenerate trivial lines on which the symmetry is spontaneously broken~\cite{BoyleSmith:2026eac,Antinucci:2026uuh,Harder:2026csj}, or, in a gapped phase, to a nontrivial anyon.

We find all of these options realized by the $\pi$-flux lines of 2+1 dimensional gauge theories, and study the endpoints.

\subsection{Four Critical Abelian Gauge Theories}\label{ssec:intro-theories}

We study the vortex lines of various theories in 2+1 dimensions with a $U(1)$ gauge field coupled to $N_f$ flavors of matter:
\begin{itemize}
    \item {\it Scalar QED$_3$,} with $N_f$ complex scalars, describes the Abelian Higgs model, which at $N_f=1$ is dual to the $O(2)$ Wilson-Fisher fixed point~\cite{Peskin:1977kp,Dasgupta:1981zz}. At the critical point the $\pi$-flux line is mapped to a spin impurity~\cite{Komargodski:2025jbu}.
    \item {\it QED$_3$,} with $N_f$ two-component Dirac fermions, describes Dirac spin liquids~\cite{Affleck:1987zz,Rantner:2000wer,Hermele:2004hkd,Hermele:2005dkq,Song:2018ccm}, and at $N_f=2$ is expected to break $U(2)$ to~$U(1)$ spontaneously through monopole condensation~\cite{Dumitrescu:2024jko,Chester:2024sym}.
    \item {\it GNQED$_3$} adds a real scalar that couples to the fermion singlet mass. It describes the transitions out of the Dirac spin liquid~\cite{Janssen:2017eeu}, and at $N_f=2$ it has been conjectured~\cite{Wang:2017txt} to be dual to the noncompact $\mathbb{CP}^1$ model of the deconfined critical point~\cite{Senthil:2003eed,Senthil:2004fuw}, with emergent $SO(5)$ symmetry~\cite{Nahum:2015vka,Wang:2017txt}.
    \item {\it HYQED$_3$} instead adds a Higgs field of charge two, which pairs the fermions and can higgs the gauge group to~$\Z_2$~\cite{Read:1991zz,Wen:1991sca,Boyack:2018urb}. At $N_f=2$ it has been proposed~\cite{Dumitrescu:2026vre} to describe the self-dual multicritical point of a staggered version of the Fradkin-Shenker model~\cite{Fradkin:1978dv,Tupitsyn:2008ah,Somoza:2020jkq}, the $\Z_2$ gauge theory~\cite{Wegner:1971app} with matter, provided a mirror symmetry emerges.
\end{itemize}

At large~$N_f$, all theories flow from a free theory in the UV to a weakly coupled fixed point. We define a line in the UV by a solenoid, together with boundary conditions for the matter fields at the tube, and track it by solving for a radial saddle of the large-$N_f$ effective action from the tube to the critical point at long distances. Its RG flow becomes a flow in the radius.

\subsection{Conformal Lines at Large \texorpdfstring{$N_f$}{Nf}}\label{ssec:intro-conformal}

When the line becomes conformal in the IR, we determine its defect entropy~$\log g$~\cite{Cuomo:2021rkm,Casini:2022bsu}, the dimensions of its defect operators, which encode possible relevant deformations, and the dimensions of its endpoints. The first two observables are computed conveniently on $H^2\times S^1$, with the line at the boundary of~$H^2$. The conformal line corresponds to a homogeneous saddle whose free energy gives~$\log g$, and whose quadratic fluctuations correspond to the defect operators~\cite{Giombi:2021uae}. For the endpoints we use the state-operator map: an endpoint is a state on the sphere pierced once by the line~\cite{Zhou:2023fqu,Iqbal:2025yop,Lanzetta:2025xfw}, and its dimension is the energy of that state.

Table~\ref{tab:intro-pi-lines} summarizes what the $\pi$-flux line becomes at large~$N_f$. The four theories realize the defect anomaly in different ways:
\begin{itemize}
    \item In scalar QED$_3$ there is no stable conformal $\pi$-flux line. The scalars always screen the flux, and at $\pi$-flux the symmetric saddle, with $\log g_*=0.1617\,N_f$, has a defect operator of complex dimension. The line therefore breaks the symmetry that protects it and flows to a pair of degenerate trivial lines, with $g=2$.
    \item In QED$_3$ the fermions screen or antiscreen the flux depending on their boundary condition, and when the two balance the line stays at $\pi$-flux. These lines form a manifold of conformal lines with the defect entropy
    \begin{equation}\label{eq:intro-qed-logg}
    \log g=N_f\Big[\frac14\log2+\frac{7\zeta(3)}{8\pi^2}\Big]=0.2799\,N_f~,
    \end{equation}
    and subleading orders in $N_f$ lift this manifold to a discrete set of lines protected by symmetry. Here the anomaly is carried by a nontrivial conformal line.
    \item In GNQED$_3$ the scalar destabilizes the conformal lines of QED$_3$ without a condensate. When the scalar condenses around the line, however, there are again stable conformal $\pi$-flux lines, with a lower defect entropy than those of QED$_3$.
    \item In HYQED$_3$ the Higgs field can wind around the $\pi$-flux line, and this gives two new conformal lines, $L_e$ and~$L_m$, which the duality exchanges. They carry the same charges as the anyons $e$ and~$m$ of the $\Z_2$ phase, and we expect them to become these anyons when the Higgs field condenses.
\end{itemize}
In the last two theories the defect entropy decreases from the lines of QED$_3$ to the new lines, consistent with flows between them.

\begin{sidewaystable}
\centering
\renewcommand{\arraystretch}{1.3}
\begin{tabular}{>{\raggedright\arraybackslash}p{3.2cm}>{\raggedright\arraybackslash}p{7.2cm}cc>{\raggedright\arraybackslash}p{5.8cm}}
\toprule
theory & conformal $\pi$-flux lines at $N_f=\infty$ & $\log g$ & $\Delta_{\rm end}$ & small $N_f$ \\
\midrule
scalar QED$_3$ (section~\ref{sec:sqed}) & none: the symmetric line has a defect operator of complex dimension and flows to a pair of degenerate trivial lines (TQM$_2$) & -- & -- & a conformal line below a critical $N_f^\star$ between 4 and~5; at $N_f=1$ the halon, with $g=1.46(3)$ on the fuzzy sphere \\
\addlinespace
QED$_3$ (section~\ref{sec:qed}) & a partly stable manifold of boundary conditions, lifted at $\mathcal{O}(N_f^0)$ to symmetry-protected lines. We quote $\Delta_{\rm end}$ for $L[\pm\frac\pi2]$ & $0.2799\,N_f$ & $0.1345\,N_f$ & at $N_f=2$, a topological line of the Goldstone bosons \\
\addlinespace
GNQED$_3$ (section~\ref{sec:qedgn}) & the flavor-symmetric lines with a condensate of~$\sigma$; $\sigma$ destabilizes the lines without one & $0.1022\,N_f$ & $0.1789\,N_f$ & -- \\
\addlinespace
HYQED$_3$ (section~\ref{sec:hyqed}) & $L_e$ and~$L_m$ (shown), around which the Higgs field winds once, exchanged by the duality; also the stable lines of QED$_3$ that keep the Yukawa pairs & $0.1022\,N_f$ & $0.1219\,N_f$ & at $N_f=2$, the endpoints of $L_m$ test the mirror symmetry \\
\bottomrule
\end{tabular}
\caption{The conformal $\pi$-flux lines of the four theories, with their defect entropy and endpoint dimensions at leading order in~$1/N_f$, and the results at small~$N_f$.}
\label{tab:intro-pi-lines}
\end{sidewaystable}

For these conformal lines we can also compute the dimensions of their endpoints, the half-monopoles. To our knowledge, these are the first computations of the endpoint dimensions of vortex lines without supersymmetry (for BPS endpoints in $\CN=4$ theories see~\cite{Dimofte:2019zzj,Bhardwaj:2023zix}); those of Wilson lines in scalar QED$_3$ were computed in~\cite{Iqbal:2025yop,Maeda:2026tuw}. For example, at leading order in~$1/N_f$,
\begin{equation}\label{eq:intro-endpoints}
\Delta_{\rm end}=\begin{cases}0.1345\,N_f~,&\text{QED}_3~,\\0.1789\,N_f~,&\text{GNQED}_3~,\\0.1219\,N_f~,&\text{HYQED}_3~,\end{cases}
\end{equation}
for the endpoints of the flavor-symmetric lines of QED$_3$, of the lines $L[\pm\frac\pi2]$ with their scalar condensate in GNQED$_3$, and of $L_e$ and~$L_m$ in HYQED$_3$. All three lie well below the lightest monopole operator of QED$_3$, with dimension $0.2651\,N_f$~\cite{Borokhov:2002ib,Pufu:2013vpa}, so at large~$N_f$ the half-monopoles are lighter than any local monopole.

\subsection{Small \texorpdfstring{$N_f$}{Nf} and Testing Dualities}\label{ssec:intro-small}

Extrapolated to small~$N_f$, the large-$N_f$ results say how the $\pi$-flux line behaves in the theories of physical interest. In scalar QED$_3$ the line flows to a pair of degenerate trivial lines at large~$N_f$, but this is not expected to persist down to $N_f=1$: below a critical number of flavors~$N_f^\star$, which we estimate to lie between four and five, the line flows instead to a nontrivial conformal line. At $N_f=1$ this line is the halon, a spin impurity of the dual $O(2)$ model~\cite{Komargodski:2025jbu}. On the fuzzy sphere~\cite{Zhu:2022gjc} we find its defect entropy $g=1.46(3)$, between that of a trivial line and that of the degenerate pair, as this flow requires. In QED$_3$ at $N_f=2$, in the proposed phase with spontaneously broken symmetry~\cite{Dumitrescu:2024jko,Chester:2024sym}, the $\pi$-flux line becomes a topological line of the Goldstone bosons, which matches the defect anomaly without any degrees of freedom on the line.

At $N_f=2$, HYQED$_3$ has been proposed to describe the self-dual multicritical point of the staggered Fradkin-Shenker model, where an emergent mirror symmetry that exchanges magnetic and flavor charges has been conjectured~\cite{Dumitrescu:2026vre}. The mirror is not a symmetry of the Lagrangian, so it can be tested only by comparing dimensions of operators that it relates, so far a monopole and a fermion bilinear. It also relates two endpoints of~$L_m$ that no manifest symmetry relates. Extrapolated to $N_f=2$, these two endpoints have dimensions $0.87$ and~$1.11$, which differ by $24\%$ ($48\%$ for transverse spin~$\pm1$). The monopole and the bilinear have $1.31$ and~$1.46$, which differ by $10\%$, or by $41\%$ without the $\mathcal{O}(1/N_f)$ term of the bilinear, whose analog for the endpoints is not known.\footnote{For the dimension of the local monopole we correct the $\mathcal{O}(N_f^0)$ term computed in~\cite{Dupuis:2021flq} and used in~\cite{Dumitrescu:2026vre}, by treating the Higgs field as a field of gauge charge two in the monopole background.} At the same order the endpoints therefore support the conjectured mirror at a similar level to local operators.

\subsection{Organization of the Paper}\label{ssec:intro-organization}

In section~\ref{sec:uv} we define vortex lines in 2+1 dimensions by their UV data and derive the constraints that their symmetries and anomalies place on their flows and endpoints. In section~\ref{sec:methods} we describe the large-$N_f$ methods: radial saddles that follow the flow of a line, homogeneous saddles on $H^2\times S^1$ for conformal lines, and saddles on the pierced sphere for their endpoints. Sections~\ref{sec:sqed}--\ref{sec:hyqed} apply these methods to scalar QED$_3$, QED$_3$, GNQED$_3$ and HYQED$_3$. Each of these sections follows the flows of the lines, and determines the conformal lines and their endpoints at large~$N_f$, and what the lines flow to in the nearby phases. For some of the theories we also extrapolate to small~$N_f$. The appendices contain our conventions and the details of the computations, including the numerics for the halon on the fuzzy sphere.

\section{Vortex Lines in 2+1 Dimensions}\label{sec:uv}

\subsection{Definition}\label{ssec:definition}

We consider $U(1)$ gauge theories in three dimensions whose couplings are (super-)\hspace{0pt}renormalizable. We define the vortex lines in the UV, where the theory is free and constrained by Gauss's law.

\subsubsection{Definition of the Defect}\label{ssec:monodromy}

We start from Maxwell theory, with the Euclidean action
\begin{equation}\label{eq:uv-maxwell}
    S=\frac{1}{2e^2}\int f^{(2)}\wedge\star f^{(2)}=\frac{1}{4e^2}\int d^3x\,f_{\mu\nu}f_{\mu\nu}~,\qquad f^{(2)}=da^{(1)}~.
\end{equation}
The vortex line $V_\alpha$ along a curve~$\gamma$ is the line around which the gauge field has holonomy~$e^{2\pi i\alpha}$. In terms of the dual photon~\cite{Polyakov:1976fu}, the compact scalar~$\tilde\phi\sim\tilde\phi+2\pi$ with $\star f^{(2)}=\frac{ie^2}{2\pi}\,d\tilde\phi$, it is
\begin{equation}\label{eq:uv-solenoid}
    V_\alpha(\gamma)=\exp\Big(\frac{2\pi\alpha}{e^2}\oint_\gamma\star f^{(2)}\Big)=\exp\Big(i\alpha\oint_\gamma d\tilde\phi\Big)~.
\end{equation}
We call $V_{1/2}$ the $\pi$-flux line following~\cite{Komargodski:2025jbu}. In Maxwell theory $V_\alpha$ is the topological symmetry defect of the electric one-form symmetry~\cite{Gaiotto:2014kfa}.

The flux makes $V_\alpha$ the worldline of a particle probe of charge~$\alpha$ under the magnetic symmetry~$U(1)_\CM$ with conserved current $j_\CM^{(1)}=\star f^{(2)}/2\pi$. In a background~$A^{(1)}_\CM$ the line carries the background Wilson line $e^{i\alpha\oint_\gamma A^{(1)}_\CM}$, which makes the holonomy periodic up to a $c$-number,
\begin{equation}\label{eq:uv-periodicity}
V_{\alpha+1}(\gamma)=V_\alpha(\gamma)\,e^{i\oint_\gamma A^{(1)}_\CM}~.
\end{equation}

\begin{figure}[!tbp]
\centering
\begin{tikzpicture}[scale=1.05,>=Stealth]
\begin{scope}
\fill[phaseA!14] (0,-1.9) -- (0,1.9) -- (2.9,2.35) -- (2.9,-1.45) -- cycle;
\draw[phaseA!70,thin] (0,1.9) -- (2.9,2.35) -- (2.9,-1.45) -- (0,-1.9);
\node[phaseA] at (2.15,1.45) {$S$};
\draw[neutral,thick,dashed] (-1.15,0) arc[start angle=180,end angle=0,x radius=1.15,y radius=0.38];
\draw[very thick] (0,-1.9) -- (0,1.9);
\draw[very thick,->] (0,1.2) -- (0,1.5);
\node[left] at (-0.05,1.6) {$\gamma$};
\draw[neutral,thick,->] (1.15,0) arc[start angle=0,end angle=-180,x radius=1.15,y radius=0.38];
\fill[neutral] (1.15,0) circle (1.6pt);
\node[neutral,below right] at (1.15,-0.05) {$e^{2\pi iq\alpha}$};
\node[neutral] at (-1.55,-0.55) {$q$};
\node at (1.25,-2.45) {(a) $D_\alpha(\gamma)=U_{2\pi\alpha}(S)$};
\end{scope}
\begin{scope}[xshift=7.3cm]
\draw[phaseA!45,thin,dashed] (0,1.9) -- (2.9,2.35) -- (2.9,-1.45) -- (0,-1.9);
\draw[neutral,thick,dashed] (-1.15,0) arc[start angle=180,end angle=0,x radius=1.15,y radius=0.38];
\draw[phaseB,thick] (-0.12,-1.9) -- (-0.12,1.9);
\draw[phaseB,thick] (0.12,-1.9) -- (0.12,1.9);
\foreach \y in {-1.2,0.8} {
  \draw[phaseB,->] (0.26,\y) arc[start angle=-20,end angle=200,x radius=0.27,y radius=0.1];
}
\draw[very thick,->] (0,1.2) -- (0,1.5);
\node[left] at (-0.15,1.6) {$\gamma$};
\node[phaseB,right] at (0.35,1.05) {flux $2\pi\alpha$};
\draw[neutral,thick,->] (1.15,0) arc[start angle=0,end angle=-180,x radius=1.15,y radius=0.38];
\node[neutral,below right] at (1.15,-0.05) {$e^{2\pi iq\alpha}$};
\node[neutral] at (-1.55,-0.55) {$q$};
\node at (1.25,-2.45) {(b) $V_\alpha(\gamma)$ after gauging};
\end{scope}
\end{tikzpicture}
\caption{Schematic of the definition of a vortex line. (a)~Before gauging, the monodromy defect $D_\alpha(\gamma)$ is the boundary of the open symmetry surface $U_{2\pi\alpha}(S)$ (shaded). A field of charge~$q$ carried around~$\gamma$ (gray loop) crosses~$S$ once (dot) and picks up the phase~$e^{2\pi iq\alpha}$. (b)~After gauging, Gauss's law makes the surface invisible (dashed outline), and the line~\eqref{eq:uv-solenoid} carries the flux~$2\pi\alpha$ of the dynamical gauge field (red). The same loop now picks up an Aharonov-Bohm phase~$e^{2\pi iq\alpha}$~\cite{Aharonov:1959fk}.}
\label{fig:uv-monodromy}
\end{figure}
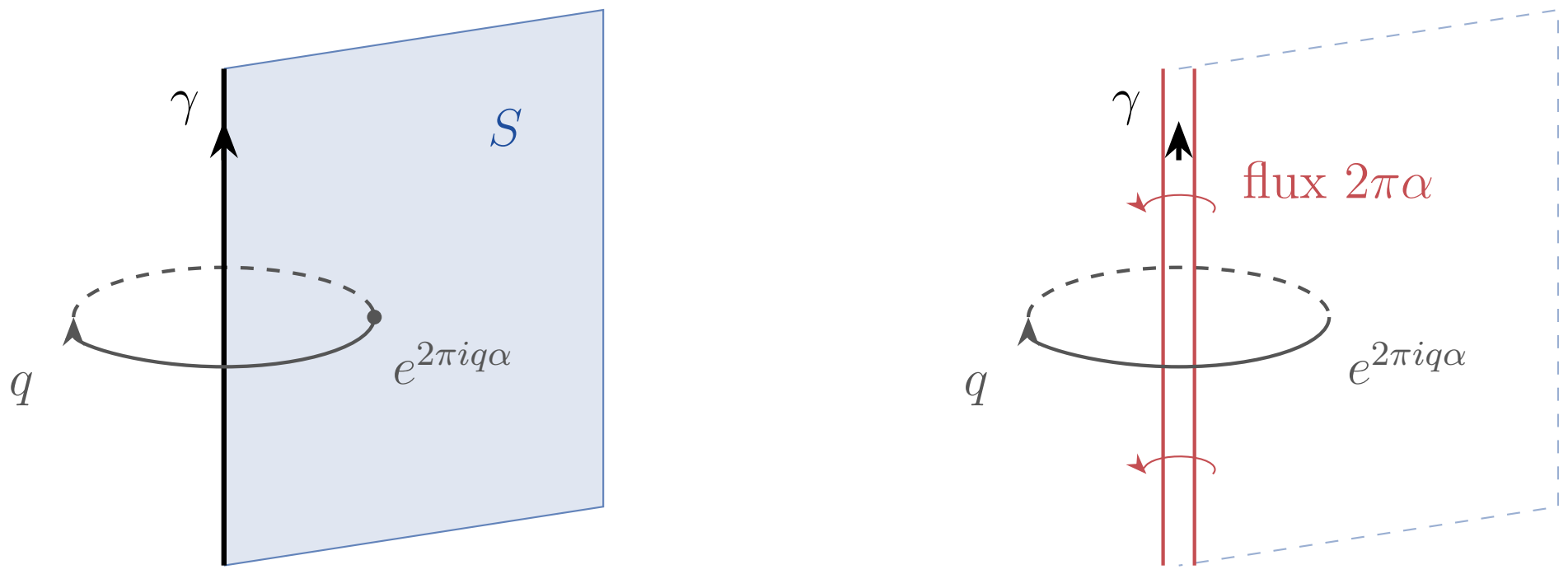

Charged matter breaks the electric one-form symmetry and renders $V_\alpha$ non-topological. The resulting defect is the gauged version of a monodromy defect. Before gauging, a global $U(1)$ symmetry of the matter is implemented by the topological surfaces
\begin{equation}\label{eq:uv-symmetry-defect}
    U_{2\pi\alpha}(S)=\exp\Big(2\pi i\alpha\int_S\star j^{(1)}\Big)~,
\end{equation}
and the boundary of an open surface is the monodromy defect~\cite{Billo:2013jda,Gaiotto:2013nva,Soderberg:2017oaa,Giombi:2021uae,Bianchi:2021snj}
\begin{equation}\label{eq:uv-monodromy}
    D_\alpha(\gamma)=U_{2\pi\alpha}(S)~,\qquad \partial S=-\gamma~,\qquad \alpha\sim\alpha+1~,
\end{equation}
around which a field of charge~$q$ picks up the phase~$e^{2\pi iq\alpha}$ (figure~\ref{fig:uv-monodromy}). After gauging, Gauss's law $\frac{1}{e^2}\,d\star f^{(2)}=-i\star j^{(1)}$\footnote{We work in Euclidean signature, where the gauge field couples to the current as $i\int d^3x\,a_\mu j_\mu$, which is the origin of the factor of~$i$. In Lorentzian signature Gauss's law has no factor of~$i$, and the exponent of~\eqref{eq:uv-solenoid} carries one~\cite{Gaiotto:2014kfa}.} turns the surface operator into the line~\eqref{eq:uv-solenoid}. Since the charged fields can be singular near~$\gamma$, the line is defined only together with boundary conditions for them.

\subsubsection{Boundary Conditions and UV Data}\label{ssec:bc}\label{ssec:uv-data}

Much of the previous work on conformal line defects at large~$N$ defines the lines directly at the critical point, as saddle points of the large-$N$ effective action with prescribed boundary conditions. Examples are the monodromy and pinning-field defects of the $O(N)$ model~\cite{Metlitski:2007mss,Giombi:2021uae,Kravchuk:2025evf,Feng:2026rrk,Cuomo:2021kfm}, line defects of fermionic conformal field theories (CFTs)~\cite{Giombi:2022vnz}, magnetic impurities~\cite{Liu:2021nck}, Wilson lines of conformal gauge theories, including QED$_3$ at large~$N_f$~\cite{Kolezhuk:2006qi,Metlitski:2007fu,Aharony:2022ntz,Cuomo:2022xgw,Aharony:2023amq}, and vortex defects in CFTs with a moduli space~\cite{Cuomo:2026kuo}. Usually, there is a larger set of lines defined in the free UV, which may flow to conformal lines in the IR. Following~\cite{Kapustin:2005py}, a defect can be defined in the presence of matter fields by removing a tube of radius~$\epsilon$ around~$\gamma$ and imposing consistent boundary conditions on the matter fields at its surface before taking $\epsilon\to0$. For supersymmetric vortex defects, regularizations with a smeared flux were studied in~\cite{Kapustin:2012iw,Hosomichi:2017dbc,Hosomichi:2021gxe}.

In the gauge $a^{(1)}=\alpha\,d\varphi$, the free theory close to the defect can be solved exactly. Scalar modes of charge~$q$ carry transverse angular momenta $m\in\Z$, while Dirac fermion modes carry $j\in\Z+\frac12$. The zero-frequency solutions of the free equations near the line behave as $r^{\pm\nu}$ ($1,\log r$ at $\nu=0$) for a scalar and as $r^{-\frac12\pm\nu}$ for a fermion, with
\begin{equation}\label{eq:uv-nu}
    \nu_m=|m-q\alpha|\quad\text{(scalars of charge~$q$)}~,\qquad \nu_j=|j-\alpha|\quad\text{(fermions)}~.
\end{equation}
The exponent~$\nu$ is the angular momentum of the mode measured relative to the holonomy, and the term $\nu^2/r^2$ in the free equation of motion of the mode in the background of the line repels the mode from the core for $\nu\neq 0$.

The regular behavior is often called the \emph{standard} boundary condition, and it is always consistent, while the \emph{alternate} singular behavior is subject to two requirements of the free theory near the line:
\begin{itemize}
    \item The field must be square integrable near the line. For a fermion $|\psi|^2\,r\,dr\sim r^{-2\nu}dr$, which requires $\nu<\frac12$. For a scalar $|\phi|^2\,r\,dr\sim r^{1-2\nu}dr$, which only requires $\nu<1$.
    \item For a scalar, the coefficient of $r^{-\nu}$ is a field on the line, and its correlation functions must be finite. Its two-point function at frequency~$\omega$ along the line is proportional to $\int_0^\infty dk\,k^{1-2\nu}/(\omega^2+k^2)\propto|\omega|^{-2\nu}$, where $k$ is the transverse momentum. For $\nu\geq\frac12$ its Fourier transform diverges at small~$\omega$, as for a massless scalar in two dimensions.
\end{itemize}
The alternate boundary condition is therefore allowed only if $\nu<\frac12$. We call the modes with $\nu<\frac12$ \emph{singular}, following~\cite{Bianchi:2021snj}. A line that is invariant under scale transformations can only mix the two behaviors when their exponents are equal.

For fields of unit charge and $0<\alpha<1$ the singular modes are listed in table~\ref{tab:uv-singular}. Away from $\pi$-flux the alternate boundary condition can be imposed on any subspace of the flavors.

\begin{table}[!tbp]
\centering
\renewcommand{\arraystretch}{1.25}
\begin{tabular}{>{\raggedright\arraybackslash}p{2.4cm}>{\raggedright\arraybackslash}p{6.9cm}>{\raggedright\arraybackslash}p{4.6cm}}
\toprule
matter & singular modes, $\nu<\frac12$ & at $\pi$-flux \\
\midrule
scalars & $m=0$, $\nu=\alpha$, for $\alpha<\frac12$; $m=1$, $\nu=1-\alpha$, for $\alpha>\frac12$; the modes $m\neq0,1$ have $\nu>1$ & none, so the line is unique \\
Dirac fermions & $j=\frac12$, $\nu=|\frac12-\alpha|$, at every~$\alpha$; all other modes have $\nu>\frac12$ & $\nu=0$: both behaviors scale as $r^{-1/2}$ and can mix \\
\bottomrule
\end{tabular}
\caption{The singular modes of fields of unit charge around~$V_\alpha$, $0<\alpha<1$.}
\label{tab:uv-singular}
\end{table}

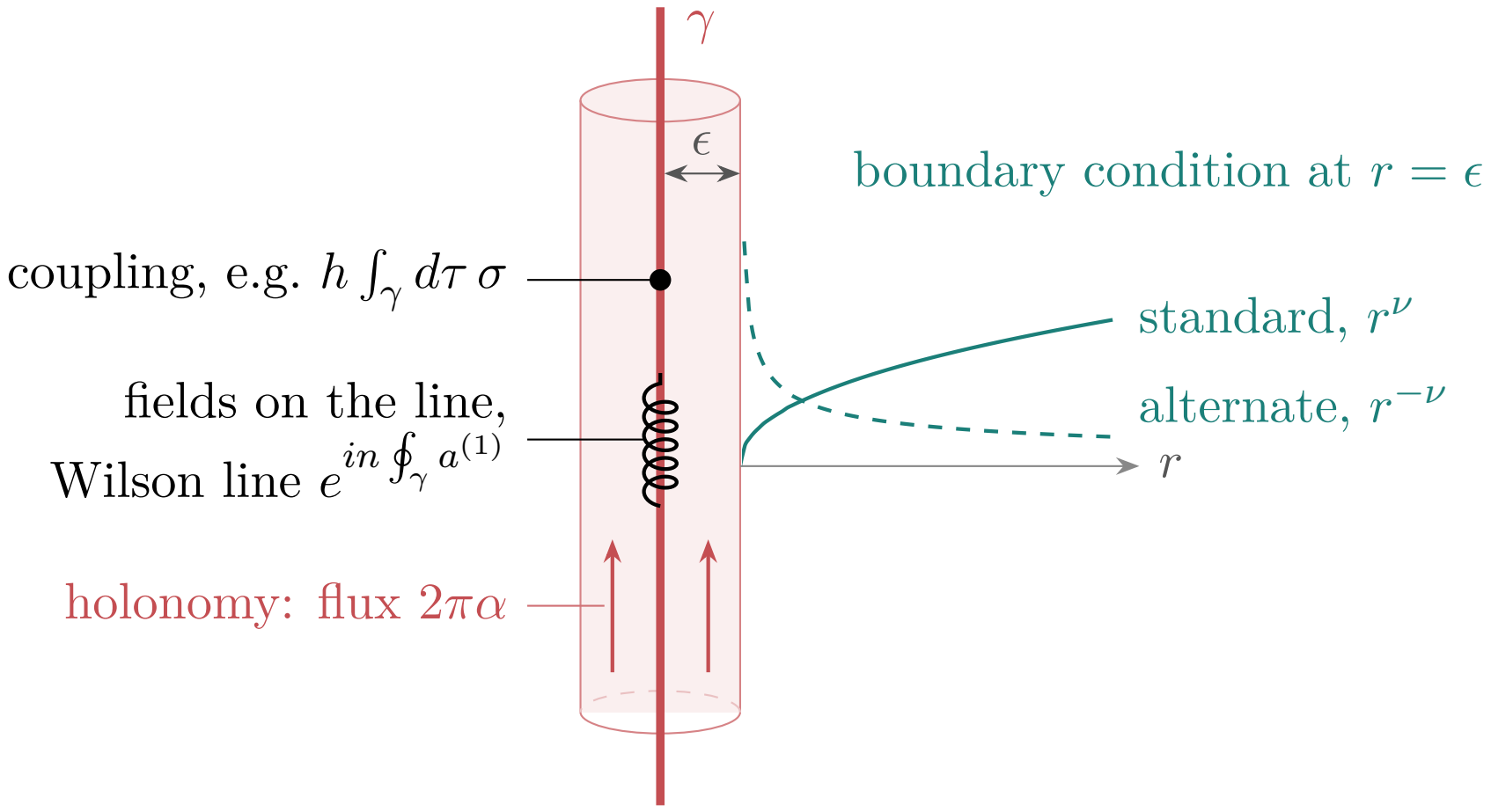
\begin{figure}[!tbp]
\centering
\begin{tikzpicture}[font=\small,>={Stealth[length=5pt]}]
\fill[phaseB!9] (-0.6,-2.3) rectangle (0.6,2.3);
\fill[phaseB!9] (0,2.3) ellipse (0.6 and 0.16);
\draw[phaseB!70] (0,2.3) ellipse (0.6 and 0.16);
\draw[phaseB!70] (-0.6,-2.3) -- (-0.6,2.3);
\draw[phaseB!70] (0.6,-2.3) -- (0.6,2.3);
\draw[phaseB!70] (-0.6,-2.3) arc[start angle=180,end angle=360,x radius=0.6,y radius=0.16];
\draw[phaseB!35,dashed] (0.6,-2.3) arc[start angle=0,end angle=180,x radius=0.6,y radius=0.16];
\draw[phaseB,line width=1.8pt] (0,-3.0) -- (0,3.0);
\node[phaseB,right] at (0.05,2.85) {$\gamma$};
\foreach \x in {-0.36,0.36} \draw[phaseB,->,thick] (\x,-2.0) -- (\x,-1.0);
\draw[neutral,<->] (0.03,1.75) -- (0.6,1.75);
\node[neutral,above] at (0.31,1.75) {$\epsilon$};
\fill (0,0.95) circle (2.3pt);
\draw[decorate,decoration={coil,aspect=0.6,segment length=4pt,amplitude=3.5pt},thick] (0,-0.75) -- (0,0.25);
\draw[neutral!70,->] (0.6,-0.45) -- (3.6,-0.45) node[right,neutral] {$r$};
\begin{scope}
\clip (0.62,-0.5) rectangle (3.5,1.45);
\draw[matter,thick,domain=0.0:2.8,smooth,samples=80] plot ({0.6+\x},{-0.45+1.1*(\x/2.8)^0.45});
\draw[matter,thick,dashed,domain=0.03:2.8,smooth,samples=80] plot ({0.6+\x},{-0.45+0.22*(\x/2.8)^(-0.45)});
\end{scope}
\node[matter,right] at (3.45,0.65) {standard, $r^{\nu}$};
\node[matter,right] at (3.45,0.0) {alternate, $r^{-\nu}$};
\node[matter,align=left,right] at (1.3,1.75) {boundary condition at $r=\epsilon$};
\node[phaseB,left] at (-1.0,-1.5) {holonomy: flux $2\pi\alpha$};
\draw[phaseB!80] (-1.0,-1.5) -- (-0.42,-1.5);
\node[left] at (-1.0,0.95) {coupling, e.g.\ $h\int_\gamma d\tau\,\sigma$};
\draw (-1.0,0.95) -- (-0.08,0.95);
\node[left,align=right] at (-1.0,-0.25) {fields on the line,\\ Wilson line $e^{in\oint_\gamma a^{(1)}}$};
\draw (-1.0,-0.25) -- (-0.12,-0.25);
\end{tikzpicture}
\caption{The UV data of a vortex line. The line (red) is replaced by a tube of radius~$\epsilon$, which carries the flux~$2\pi\alpha$. In each singular mode the matter obeys the standard or the alternate boundary condition at the wall of the tube (teal; the profiles are shown for a scalar mode). Couplings to the fields at the line (dot) and fields on the line, such as a Wilson line (coil), are localized in the tube.}
\label{fig:uv-data}
\end{figure}

Away from $\pi$-flux, the standard boundary condition is stable, while the alternate one requires tuning one coupling unless a symmetry forbids it, for instance an attractive potential in the tube. A vortex line is therefore specified by its holonomy~$\alpha$ mod~1, the boundary condition of each singular mode, and relevant or marginal couplings and fields on the line, such as a Wilson line $e^{in\oint_\gamma a^{(1)}}$ of integer charge, all of which can be realized by local couplings in a thin tube around the line (figure~\ref{fig:uv-data}).

\subsection{Kinematic Constraints}\label{ssec:kinematics}

The UV data determine how the symmetries act on a line, its worldline CS terms and its anomalies. These constraints hold along every RG flow of the line.

\subsubsection{Symmetries}\label{ssec:symmetries}

We study theories that are invariant under charge conjugation~$\mathsf C$, time reversal~$\mathsf T$, and the reflection~$\mathsf R$ of one spatial coordinate, possibly combined with flavor transformations. Charge conjugation reverses all charges and fluxes, while time reversal and reflection reverse the magnetic flux and preserve electric charges. In Euclidean signature, the symmetries act on the dynamical gauge field and the background field of~$U(1)_\CM$ as
\begin{equation}\label{eq:uv-CTR}
\mathsf C:\left\{\begin{aligned}
a_\mu&\to-a_\mu\\
A_{\CM,\mu}&\to-A_{\CM,\mu}
\end{aligned}\right.
\qquad
\mathsf T:\left\{\begin{aligned}
a_\tau&\to a_\tau\\
a_i&\to-a_i\\
A_{\CM,\tau}&\to-A_{\CM,\tau}\\
A_{\CM,i}&\to A_{\CM,i}
\end{aligned}\right.
\qquad
\mathsf R:\left\{\begin{aligned}
a_\tau&\to a_\tau\\
a_1&\to-a_1\\
a_2&\to a_2\\
A_{\CM,\tau}&\to-A_{\CM,\tau}\\
A_{\CM,1}&\to A_{\CM,1}\\
A_{\CM,2}&\to-A_{\CM,2}
\end{aligned}\right.
\end{equation}
where $i=1,2$, and the fields on the right-hand side of $\mathsf T$ are evaluated at $(-\tau,x_1,x_2)$ and those of $\mathsf R$ at $(\tau,-x_1,x_2)$.  For a straight line~$\gamma$ along~$\tau$, which is invariant under $\mathsf R$ and orientation-reversed by $\mathsf T$, all three symmetries reverse the holonomy around the line,
\begin{equation}\label{eq:uv-alpha-action}
    \mathsf C,\,\mathsf T,\,\mathsf R:\qquad \alpha\mapsto-\alpha~,\qquad \oint_\gamma A^{(1)}_\CM\mapsto-\oint_\gamma A^{(1)}_\CM~,
\end{equation}
while $\mathsf{CT}$ and $\mathsf{CR}$ preserve both.\footnote{The product $\mathsf{RT}$ also preserves them. It differs from~$\mathsf C$ by $\mathsf{CRT}$, which in Euclidean signature is a rotation by~$\pi$ in the $(\tau,x_1)$-plane. This rotation reverses the orientation of~$\gamma$, and since $V_\alpha(-\gamma)=V_{-\alpha}(\gamma)$ it reverses $\alpha$ and $\oint_\gamma A^{(1)}_\CM$, as $\mathsf C$ does.} Away from $\pi$-flux, $\mathsf C$, $\mathsf T$ and $\mathsf R$ therefore map $V_\alpha$ to the different line~$V_{-\alpha}$, and $\mathsf{CT}$ and $\mathsf{CR}$ can preserve it. At $\pi$-flux, $\mathsf C$, $\mathsf T$ and $\mathsf R$ map the $\pi$-flux line to $V_{-1/2}=V_{1/2}\,e^{-i\oint_\gamma A^{(1)}_\CM}$, by~\eqref{eq:uv-periodicity}. We can combine them with a large gauge transformation~$e^{i\varphi}$ to get candidate symmetries $\mathsf C_\pi$, $\mathsf T_\pi$ and~$\mathsf R_\pi$ of the $\pi$-flux line.

\subsubsection{Worldline Chern-Simons Terms}\label{ssec:classes}

Any line operator can be dressed by one-dimensional CS terms,
\begin{equation}\label{eq:uv-worldline}
    \exp\Big(i\sum_X\kappa_X\oint_\gamma A^{(1)}_X\Big)~,\qquad\kappa_X\in\R~,
\end{equation}
where $X$ runs over the abelian symmetries with background fields~$A^{(1)}_X$, such as $U(1)_\CM$, and the dynamical gauge field~$a^{(1)}$. For instance, the vortex line~$V_\alpha$ has $\kappa_\CM=\alpha$ for every real~$\alpha$ (section~\ref{ssec:monodromy}). Throughout this paper the bulk CS level of~$a^{(1)}$ is zero, as $\mathsf T$ requires in the theories we study.\footnote{A level~$k$ would shift~$\kappa_a$ on the worldline by $k\alpha$.} The meaning of~$\kappa_X$ is different for background and dynamical fields:
\begin{itemize}
    \item {\it Background fields:} An integer shift of~$\kappa_X$ is a local counterterm, so only $\kappa_X$ mod~1 is intrinsic to the definition of the line.
    
    \item {\it Dynamical field:} The CS level~$\kappa_a$ adds gauge charge in the UV and must necessarily be an integer. By Stokes' theorem, this Wilson line can be rewritten:
    \begin{equation}\label{eq:uv-surface}
        e^{i\kappa_a\oint_\gamma a^{(1)}}=e^{i\kappa_a\int_\Sigma f^{(2)}}=U^\CM_{2\pi\kappa_a}(\Sigma)~,\qquad\partial\Sigma=\gamma~,
    \end{equation}
    where $U^\CM_{2\pi\kappa_a}$ is a symmetry defect of $U(1)_\CM$. Its surface is detectable by local monopole operators, rendering lines with $\kappa_a\notin\Z$ non-genuine~\cite{Aharony:2013hda,Kapustin:2014gua}.
\end{itemize}
As in three-dimensional theories~\cite{Niemi:1983rq,Redlich:1983kn}, fermion determinants can induce a non-integer~$\kappa_a$ on the line. A line defined by local couplings in a tube is always genuine, since the tube binds the charge that makes the total level integral. We choose the UV Wilson line $e^{-i\kappa^{\rm UV}_a\oint_\gamma a^{(1)}}$ that cancels the induced charge, similar to the supersymmetric case~\cite{Hosomichi:2021gxe}.

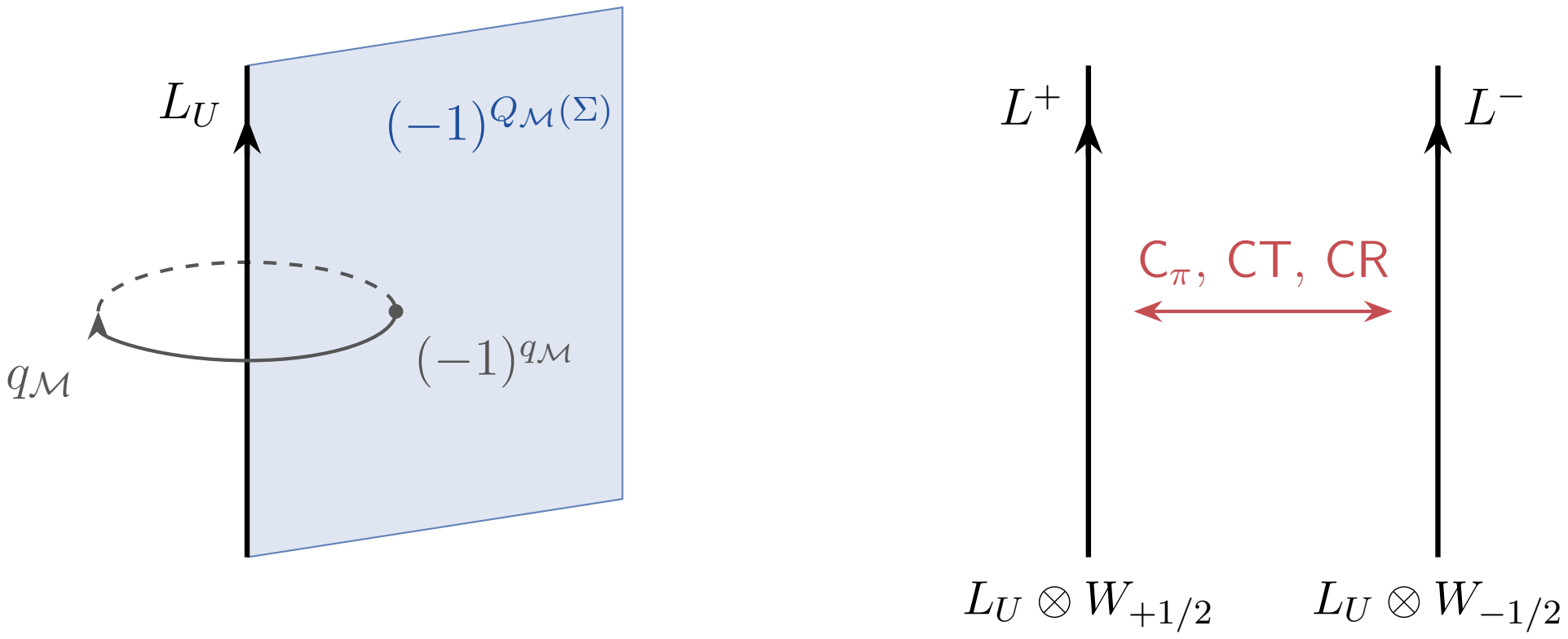
\begin{figure}[!htbp]
\centering
\begin{tikzpicture}[scale=1.05,>=Stealth]
\begin{scope}
\fill[phaseA!14] (0,-1.9) -- (0,1.9) -- (2.9,2.35) -- (2.9,-1.45) -- cycle;
\draw[phaseA!70,thin] (0,1.9) -- (2.9,2.35) -- (2.9,-1.45) -- (0,-1.9);
\node[phaseA] at (1.95,1.45) {$(-1)^{Q_\CM(\Sigma)}$};
\draw[neutral,thick,dashed] (-1.15,0) arc[start angle=180,end angle=0,x radius=1.15,y radius=0.38];
\draw[very thick] (0,-1.9) -- (0,1.9);
\draw[very thick,->] (0,1.2) -- (0,1.5);
\node[left] at (-0.05,1.6) {$L_U$};
\draw[neutral,thick,->] (1.15,0) arc[start angle=0,end angle=-180,x radius=1.15,y radius=0.38];
\fill[neutral] (1.15,0) circle (1.6pt);
\node[neutral,below right] at (1.15,-0.05) {$(-1)^{q_\CM}$};
\node[neutral] at (-1.6,-0.55) {$q_\CM$};
\node[align=center] at (1.25,-3.25) {(a) invariant, $\kappa_a=\frac12$,\\ not genuine};
\end{scope}
\begin{scope}[xshift=7.6cm]
\draw[very thick] (-1.1,-1.9) -- (-1.1,1.9);
\draw[very thick,->] (-1.1,1.2) -- (-1.1,1.5);
\node[left] at (-1.15,1.6) {$L^+$};
\node[below] at (-1.1,-1.95) {\small $L_U\otimes W_{+1/2}$};
\draw[very thick] (1.6,-1.9) -- (1.6,1.9);
\draw[very thick,->] (1.6,1.2) -- (1.6,1.5);
\node[right] at (1.65,1.6) {$L^-$};
\node[below] at (1.6,-1.95) {\small $L_U\otimes W_{-1/2}$};
\draw[phaseB,thick,<->] (-0.75,0) -- (1.25,0);
\node[phaseB,above] at (0.25,0.05) {$\mathsf C_\pi,\,\mathsf{CT},\,\mathsf{CR}$};
\node[align=center] at (0.25,-3.25) {(b) genuine,\\ exchanged by the symmetries};
\end{scope}
\end{tikzpicture}
\caption{Impact of a fractional $\kappa_a$. (a)~The line~$L_U$ is invariant under a symmetry~$\mathsf S$ that reverses~$\kappa_a$ ($\mathsf C_\pi$, $\mathsf{CT}$ or~$\mathsf{CR}$), but is a magnetic monodromy defect. (b)~Dressing $L_U$ by a Wilson line of charge~$\pm\frac12$ gives genuine lines~$L^\pm$, which break~$\mathsf{S}$.}
\label{fig:uv-genuine}
\end{figure}

\subsubsection{Anomalies}\label{ssec:anomaly}

Line operators may carry 't Hooft anomalies~\cite{Delmastro:2022pfo,Brennan:2022tyl,Antinucci:2024izg,Copetti:2026ncv,BoyleSmith:2026eac}. The anomalies we encounter involve a $U(1)$ and a symmetry~$\mathsf S$ that reverses the $U(1)$ charge and thus the worldline level~$\kappa_A$ of its background field~$A^{(1)}$. A line invariant under~$\mathsf S$ up to a local counterterm $e^{im\oint_\gamma A^{(1)}}$, $m\in\Z$, has $2\kappa_A\in\Z$ and
\begin{equation}\label{eq:uv-cnumber}
    Z_L\big[\mathsf S\cdot A^{(1)}\big]=e^{-2i\kappa_A\oint_\gamma A^{(1)}}Z_L\big[A^{(1)}\big]~.
\end{equation}
For $\kappa_A\in\frac12+\Z$ no counterterm removes this phase, and the line has a mixed 't Hooft anomaly between $\mathsf S$ and $U(1)$. Its endpoints carry half-integer charges exchanged by~$\mathsf S$, an instance of symmetry fractionalization~\cite{Essin:2013rca,Barkeshli:2014cna,Delmastro:2022pfo,Brennan:2025acl,Komargodski:2025jbu}. As usual, there is an important distinction between a global and a gauged $U(1)$ symmetry:
\begin{itemize}
    \item {\it Global symmetry:} At $\pi$-flux, the anomaly arises for $U(1)_\CM$ with level $\kappa_\CM=\frac12$. By~\eqref{eq:uv-periodicity}, for $\mathsf S=\mathsf C_\pi$, $\mathsf T_\pi$ or~$\mathsf R_\pi$,
    \begin{equation}\label{eq:uv-pi-cnumber}
        Z_{V_{1/2}}\big[\mathsf S\cdot A^{(1)}_\CM\big]=e^{-i\oint_\gamma A^{(1)}_\CM}Z_{V_{1/2}}\big[A^{(1)}_\CM\big]~.
    \end{equation}
    This is the defect anomaly of~\cite{Komargodski:2025jbu}: a $\pi$-flux line that preserves~$\mathsf S$ cannot flow to a single trivial line. Away from $\pi$-flux there is no anomaly of this type.
    
    \item {\it Gauged symmetry:} For $\kappa_a\in\frac12+\Z$ the phase~\eqref{eq:uv-cnumber} is a Wilson line of odd charge, so the line breaks~$\mathsf S$, unless it is attached to the surface~\eqref{eq:uv-surface}~\cite{Harder:2026csj,BoyleSmith:2026eac}. This is the analog of the parity anomaly of a Dirac fermion~\cite{Niemi:1983rq,Redlich:1983kn,Witten:2015aba}, where time reversal requires a CS counterterm at level~$\frac12$, and of the mixed anomaly between~$\mathsf C$ and $U(1)$ of a one-dimensional complex fermion~\cite{Elitzur:1985xj,Dumitrescu:2025vfp}. Since $\mathsf{CT}$ and $\mathsf{CR}$ preserve~$V_\alpha$ and flip $\kappa_a$, this can happen at any holonomy.
\end{itemize}

\subsection{Endpoints and Defect Operators}\label{ssec:endpoints}

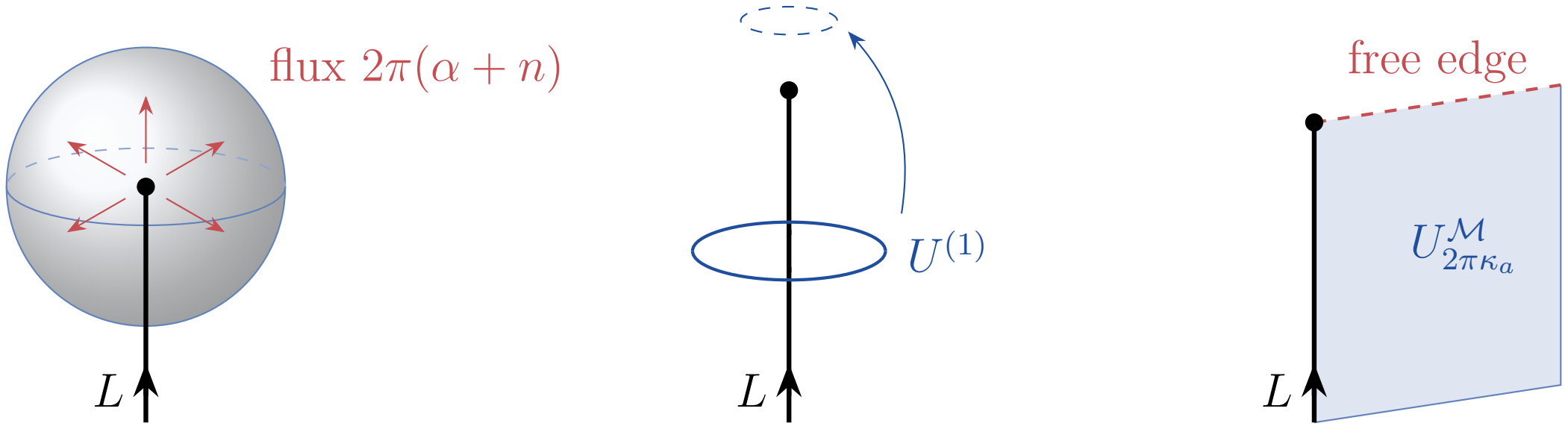
\begin{figure}[!tbp]
\centering
\begin{tikzpicture}[scale=0.95,>=Stealth]
\begin{scope}
\shade[ball color=phaseA!8,opacity=0.6] (0,0) circle (1.3);
\draw[phaseA!70,thin] (0,0) circle (1.3);
\draw[phaseA!50,thin,dashed] (1.3,0) arc[start angle=0,end angle=180,x radius=1.3,y radius=0.36];
\draw[phaseA!70,thin] (-1.3,0) arc[start angle=180,end angle=360,x radius=1.3,y radius=0.36];
\draw[very thick] (0,-2.2) -- (0,0);
\draw[very thick,->] (0,-1.95) -- (0,-1.65);
\fill (0,0) circle (2.4pt);
\foreach \a in {30,90,150,210,330} \draw[phaseB,->] (\a:0.22) -- (\a:0.85);
\node[left] at (-0.05,-1.9) {$L$};
\node[phaseB,right] at (1.0,1.1) {flux $2\pi(\alpha+n)$};
\node[align=center,anchor=north] at (0,-2.4) {(a) endpoint,\; $q_\CM\in\pm\alpha+\Z$};
\end{scope}
\begin{scope}[xshift=6.0cm]
\draw[very thick] (0,-2.2) -- (0,0.9);
\draw[very thick,->] (0,-1.95) -- (0,-1.65);
\fill (0,0.9) circle (2.4pt);
\node[left] at (-0.05,-1.9) {$L$};
\draw[phaseA,thick] (0.9,-0.6) arc[start angle=0,end angle=180,x radius=0.9,y radius=0.27];
\draw[white,line width=4pt] (0,-0.75) -- (0,-0.45);
\draw[very thick] (0,-0.8) -- (0,-0.4);
\draw[phaseA,thick] (-0.9,-0.6) arc[start angle=180,end angle=360,x radius=0.9,y radius=0.27];
\node[phaseA,right] at (0.95,-0.6) {$U^{(1)}$};
\draw[phaseA,dashed] (0,1.55) ellipse (0.45 and 0.13);
\draw[phaseA,->] (1.05,-0.25) to[bend right=25] (0.55,1.45);
\node[align=center,anchor=north] at (0,-2.4) {(b) charged under a\\ one-form symmetry: no endpoint};
\end{scope}
\begin{scope}[xshift=10.9cm]
\fill[phaseA!14] (0,-2.2) -- (0,0.6) -- (2.3,0.95) -- (2.3,-1.85) -- cycle;
\draw[phaseA!70,thin] (2.3,0.95) -- (2.3,-1.85) -- (0,-2.2);
\draw[phaseB,thick,dashed] (0,0.6) -- (2.3,0.95);
\draw[very thick] (0,-2.2) -- (0,0.6);
\draw[very thick,->] (0,-1.95) -- (0,-1.65);
\fill (0,0.6) circle (2.4pt);
\node[left] at (-0.05,-1.9) {$L$};
\node[phaseA] at (1.4,-0.55) {$U^\CM_{2\pi\kappa_a}$};
\node[phaseB,above] at (1.15,0.82) {free edge};
\node[align=center,anchor=north] at (0.9,-2.4) {(c) $\kappa_a\notin\Z$: no endpoint};
\end{scope}
\end{tikzpicture}
\caption{Endpoints. (a)~A line that can end. The sphere around the endpoint is pierced once by the line, and the flux of the line spreads out of the endpoint, which carries a magnetic charge in $\pm\alpha+\Z$. (b)~A line charged under a one-form symmetry cannot end: the topological line~$U^{(1)}$ that measures its charge could be slipped off the endpoint (dashed), so the charge would have to vanish. (c)~A line with $\kappa_a\notin\Z$ bounds the surface~\eqref{eq:uv-surface} (shaded) and cannot end, since the surface would be left with a free edge (red).}
\label{fig:uv-endpoints}
\end{figure}

Line operators usually end on a point-like operator, similar to an open Wilson line ending on an electron, although neither is gauge invariant on its own. There are two common obstructions to ending a line (figure~\ref{fig:uv-endpoints}):
\begin{itemize}
    \item {\it One-form symmetries:} A line charged under a global one-form symmetry, such as Wilson lines in free Maxwell theory, cannot end~\cite{Gaiotto:2014kfa}. Our theories have no one-form symmetry in the UV, due to fields of unit charge, but may have emergent ones.
    
    \item {\it Non-genuine lines:} Lines at the boundary of a topological surface, such as monodromy defects, cannot end on a point.
\end{itemize}
When a line can end, the one-dimensional CS terms determine the $U(1)_X$ charges $q_X\in\kappa_X+\Z$ of its endpoints, due to gauge invariance. Thus:
\begin{itemize}
    \item {\it Magnetic charge:} The endpoints of~$V_\alpha$ carry $q_\CM\in\pm\alpha+\Z$. The flux $2\pi\alpha$ carried by the line spreads out of the endpoint, so that any sphere around the endpoint carries the magnetic charge $\pm\alpha$ mod~1 (figure~\ref{fig:uv-endpoints}a). 
    
    \item {\it Flavor:} For a non-abelian flavor symmetry, the analog of $\kappa_X$ mod~1 is the projective class of the representation of the endpoints, which the abelian levels do not capture.

    \item {\it Gauge charge:} Gauss's law requires the total gauge charge of an endpoint to vanish. Our dressed vortex lines have total $\kappa_a=0$.\footnote{Local operators with integer charges, or in faithful representations of the flavor symmetry, can be fused with the endpoints freely. The endpoints of a line come in superselection sectors of different flavor quantum numbers. Gauge charges cannot be added, since they require the fusion with a Wilson line.}
\end{itemize}

A line can also change at a point. A defect-changing operator joins $V_\alpha$, oriented toward the point, to $V_{\alpha'}$, oriented away from it, and carries $q_\CM\in\alpha-\alpha'+\Z$. For $\alpha'=\alpha$ it is a local defect operator, with integer magnetic charge. 

\section{Large-\texorpdfstring{$N_f$}{Nf} Methods}\label{sec:methods}

All theories in this paper have the same structure: $N_f$ flavors of matter of unit gauge charge, complex scalars or Dirac fermions, coupled to a dynamical $U(1)$ gauge field~$a^{(1)}$ and, in some theories, to Hubbard-Stratonovich (HS) fields $\sigma$ or~$\Phi$. We call $a^{(1)}$, $\sigma$ and~$\Phi$ the \textit{collective fields}. Observables are computed in the $1/N_f$ expansion at fixed 't~Hooft coupling, where the saddle-point equations of the collective fields give the leading order at every scale, from the UV to the critical point.

\subsection{Large-\texorpdfstring{$N_f$}{Nf} Effective Action}\label{ssec:effective-action}

We denote the matter fields by $\phi_i$ or~$\psi_i$, $i=1,\ldots,N_f$, and use the 't Hooft coupling $\lambda=e^2N_f$, which has the dimension of mass. There are two kinds of HS fields that appear in this paper:
\begin{enumerate}
    \item A real gauge-neutral field~$\sigma$ that multiplies $\phi^\dagger\phi=\sum_i\phi_i^\dagger\phi_i$ for scalars, or the flavor-singlet mass $i\bar\psi\psi=i\sum_i\bar\psi_i\psi_i$ for fermions. At the critical point it has the dimension $\Delta_\sigma=2$ or~$1$, respectively, up to corrections of $\mathcal{O}(1/N_f)$.
    
    \item A complex field~$\Phi$ of gauge charge two, the Higgs field, whose conjugate multiplies the fermion bilinear $Y_{ij}\,\psi_i^TC\psi_j$, where $C$ is the charge-conjugation matrix and $Y$ is a symmetric matrix in flavor space. 
\end{enumerate}

Integrating out the matter gives
\begin{equation}\label{eq:methods-Seff}
S_{\rm eff}[a^{(1)},\sigma,\Phi]=N_f\bigg\{\int d^3x\,\Big[\frac{1}{4\lambda}\,f_{\mu\nu}f_{\mu\nu}+\mathscr U(\sigma,\Phi)\Big]+\Gamma[a^{(1)},\sigma,\Phi]\bigg\}~,
\end{equation}
where $\mathscr U$ contains the remaining terms of the collective fields divided by~$N_f$ (their kinetic terms, couplings and counterterms necessary to tune the bulk to its critical point). $\Gamma$ is of $\mathcal{O}(N_f^0)$ and is the contribution of a single matter flavor,
\begin{equation}\label{eq:methods-Gamma}
    \Gamma=\log{\rm Det}\big(-D_\mu D_\mu+\sigma\big)~,\qquad \Gamma=-\log{\rm Det}\big(\gamma^\mu D_\mu+\sigma\big)~,\qquad \Gamma=-\tfrac12\log{\rm Det}\,\mathcal D[a^{(1)},\Phi]~,
\end{equation}
for scalars, fermions with a neutral collective field ($\sigma=0$ in QED$_3$), and fermions paired by~$\Phi$. In the last case $\mathcal D$ is the fermion operator in the Nambu basis (appendix~\ref{app:dirac}). The gauge field and the HS fields of the fermionic theories are integrated over real configurations, while the field~$\sigma$ of scalar QED$_3$ is integrated along the imaginary direction through its saddle, so that a negative second variation in~$\sigma$ is not an instability (appendix~\ref{app:harmonic}). 

Three properties of~\eqref{eq:methods-Seff} organize what follows:
\begin{itemize}
    \item Since $N_f$ multiplies the entire action, the path integral is dominated by saddle points, and the collective fluctuations contribute at $\mathcal{O}(N_f^0)$. With a line along $\tau$, the saddle-point equations become a boundary-value problem, with the data of the line imposed at short distances.
    
    \item At the \textit{critical point} the local kinetic terms and interactions are subleading to the non-local terms, induced by the matter fields, which dominate at long distances~\cite{Moshe:2003xn}.
    
    \item The divergences are local. We regulate them with a proper-time cutoff~$\Lambda$ on the heat kernel of the matter operator, which preserves gauge invariance~\cite{Vassilevich:2003xt}. The divergent part of~$\Gamma$ is
    \begin{equation}\label{eq:methods-div}
        \Gamma_{\rm div}=c_0\,\Lambda^3\!\int d^3x\sqrt g+c_1\,\Lambda\!\int d^3x\sqrt g\,\mathcal R+c_2\,\Lambda\!\int d^3x\sqrt g\,\mathcal O_{\rm mass}(\sigma,\Phi)~,
    \end{equation}
    where $\mathcal R$ is the Ricci scalar of the background metric ($-2$ on $H^2\times S^1$ and $2$ on $\R\times S^2$), $\mathcal O_{\rm mass}(\sigma,\Phi)$ is the mass operator of the matter, $\sigma$ for scalars, $\sigma^2$ for fermions with a neutral collective field and $|\Phi|^2$ for paired fermions, and the coefficients $c_i$ are given in appendix~\ref{app:determinants}. The first two terms do not depend on the configuration and cancel in every quantity that we compute. The third is canceled by a term in~$\mathscr U$, which tunes the bulk to its critical point. 
\end{itemize}

\subsection{Renormalization Group Flow of Lines}\label{ssec:screened}

The gauge coupling~$\lambda$ and the couplings in~$\mathscr U$ are dimensionful, and a line defined at the tube of radius~$\epsilon$ (figure~\ref{fig:uv-data}) changes as the distance grows from~$\epsilon$ past $1/\lambda$ to the critical point. 

For straight lines along~$\tau$ we look for static saddles that are invariant, up to gauge transformations, under rotations around the line
\begin{equation}\label{eq:methods-radial}
    a^{(1)}=a_\varphi(r)\,d\varphi~,\qquad \sigma=\frac{\Sigma(r)}{r^{\Delta_\sigma}}~,\qquad \Phi=\frac{s(r)}{r}\,e^{iw\varphi}~,
\end{equation}
with $a_\varphi(\epsilon)=\alpha$ and the boundary conditions of the matter fields fixed by the line data. The profiles $a_\varphi(r)$, $\Sigma(r)$ and~$s(r)$ describe the line at the scale~$r$, and if they are constant, the saddle is scale invariant. With vanishing charge density, $a_\tau=0$ solves Gauss's law.

On the ansatz~\eqref{eq:methods-radial} the effective action is proportional to the length~$T$ of the line, and varying with respect to $a_\varphi(r)$, $\Sigma(r)$ and~$s(r)$ gives Amp\`ere's law and the gap equations, whose right-hand sides define the sources $F[r]$, $G[r]$ and~$P[r]$,
\begin{equation}\label{eq:methods-ampere}
\begin{aligned}
\frac{2\pi}{\lambda r}\Big[(r\partial_r)^2-2r\partial_r\Big]a_\varphi(r)&=\frac{r^2}{T}\,\frac{\delta\Gamma}{\delta a_\varphi(r)}\equiv F[r]~,\\
-\frac{r^2}{T}\,\frac{\delta}{\delta\Sigma(r)}\int d^3x\,\mathscr U&=\frac{r^2}{T}\,\frac{\delta\Gamma}{\delta\Sigma(r)}\equiv G[r]~,\\
-\frac{r^2}{T}\,\frac{\delta}{\delta s(r)}\int d^3x\,\mathscr U&=\frac{r^2}{T}\,\frac{\delta\Gamma}{\delta s(r)}\equiv P[r]~,
\end{aligned}
\end{equation}
where the last line is present only with~$\Phi$.\footnote{The Higgs field~$\Phi$ adds to Amp\`ere's law the current of its own kinetic term, proportional to $(w-2a_\varphi)\,s^2$.} The sources are the angular current $\langle J_{\hat\varphi}(r)\rangle=N_fF[r]/(2\pi r^2)$ and the bilinears $G[r]$ and~$P[r]$ that couple to~$\sigma$ and~$\Phi$, induced by the matter functional determinant.

The current~$F[r]$ does not depend on~$\lambda$, since it is a functional of the dimensionless profiles, while the Maxwell term carries the factor $1/\lambda r$. The holonomy therefore interpolates between two regimes:
\begin{itemize}
    \item Near the tube, at $\lambda r\ll1$, the Maxwell term dominates and the holonomy is nearly frozen,
    \begin{equation}\label{eq:methods-aO}
    a_\varphi(r)=\alpha-\frac{\lambda}{2\pi}\,F\,(r-\epsilon)+\mathcal{O}\big((\lambda r)^2\big)~,
    \end{equation}
    where $F$ is the current induced by the constant profile $a_\varphi\equiv\alpha$. A line with an angular current is therefore screened or antiscreened upon moving away from the line.
    
    \item Far from the tube, at $\lambda r\gg1$, the Maxwell term and~$\mathscr U$ drop out, and the equations become $F[r],G[r],P[r]=0$. The profile approaches a scale-invariant saddle, which is either a conformal line of section~\ref{ssec:weyl} or a trivial line whose flux has been screened. It approaches this saddle along the least irrelevant operator of dimension $\hat\Delta>1$ of that line, which gives a deviation of $\mathcal{O}\big((\lambda r)^{1-\hat\Delta}\big)$.
\end{itemize}
The stability of the saddle is determined by the second variation around the whole profile. When a symmetry such as $\mathsf C_\pi$ forbids the current at every radius, $a_\varphi\equiv\frac12$ solves Amp\`ere's law exactly, independent of the profiles of the neutral collective fields.

\subsection{Conformal Lines at Large \texorpdfstring{$N_f$}{Nf}}\label{ssec:weyl}

Conformal defects~\cite{Billo:2016cpy} of codimension two in $d$ dimensions are conveniently studied by mapping them to $H^{d-1}\times S^1$, whose isometries are the conformal symmetry of the defect~\cite{Kapustin:2005py,Casini:2011kv,Hung:2014npa,Giombi:2021uae}. We focus on lines in three dimensions, where $SL(2,\R)\times SO(2)$ acts on $H^2\times S^1$. The Weyl rescaling
\begin{equation}\label{eq:methods-weyl}
    d\tau^2+dr^2+r^2d\varphi^2=r^2\Big(\frac{d\tau^2+dr^2}{r^2}+d\varphi^2\Big)
\end{equation}
maps the straight line to the boundary at $r=0$ of $H^2\times S^1$. The fields corresponding to operators of dimension~$\Delta$ in flat space are rescaled by $r^{\Delta}$ on $H^2\times S^1$, and scalars are conformally coupled to the curvature of~$H^2$, which shifts $m^2$ by~$-\frac14$.

At leading order conformal lines correspond to saddle points invariant under these isometries up to gauge transformations. The most general such configuration is
\begin{equation}\label{eq:methods-ansatz}
    a^{(1)}=\alpha\,d\varphi+\mathcal E\,\frac{d\tau}{r}~,\qquad \sigma=\frac{\Sigma}{r^{\Delta_\sigma}}~,\qquad \Phi=\frac{s}{r}\,e^{iw\varphi}~,
\end{equation}
with constants $\alpha$, $\mathcal E$, $\Sigma$ and $s\ge0$ subject to $s\mathcal E=0$, and integer winding~$w$. On $H^2\times S^1$ these are a flat connection around the circle, a constant electric field on~$H^2$, and constant collective fields. We set $\mathcal E=0$, as in section~\ref{ssec:screened}. 

On this background the matter fields are free on~$H^2\times S^1$. By the standard AdS$_2$/CFT$_1$ dictionary~\cite{Klebanov:1999tb}, a scalar of dimension~$\Delta$ falling off near the line as $r^{\hat\Delta-\Delta}$ corresponds on~$H^2$ to a free field of mass $m^2=\hat\Delta(\hat\Delta-1)$ and describes a defect operator of dimension~$\hat\Delta$. For the matter fields $\hat\Delta=\frac12\pm\nu$, with
\begin{equation}\label{eq:methods-nu}
\nu_m=\sqrt{(m-\alpha)^2+\Sigma}~,\qquad \nu_j=\sqrt{(j-\alpha)^2+\Sigma^2}
\end{equation}
for a scalar mode $e^{im\varphi}$ with $m\in\Z$ and for a fermion mode of angular momentum $j\in\Z+\frac12$. For paired fermions the exponents are those of the Nambu operator (appendix~\ref{app:paired}). 

The effective action on~\eqref{eq:methods-ansatz} is proportional to the area of~$H^2$. We write
\begin{equation}\label{eq:methods-V}
    S_{\rm eff}=N_f\,{\rm vol}(H^2)\,V~,\qquad \log g=2\pi N_f\,(V-V_0)+\mathcal{O}(N_f^0)~,
\end{equation}
where $\log g$ is the defect entropy~\cite{Affleck:1991tk,Kobayashi:2018lil}, the finite part of $\log\langle L\rangle$ for a circular line, which decreases along RG flows of lines in a fixed bulk~\cite{Cuomo:2021rkm,Casini:2022bsu}, and $V_0$ is the value of~$V$ on the trivial line.\footnote{The second relation uses the regularized area ${\rm vol}(H^2)=-2\pi$, and the term proportional to the length of the line has been removed (appendix~\ref{app:harmonic}).} $V$ is the Coleman-Weinberg potential~\cite{Coleman:1973jx} of the constants $\alpha$, $\Sigma$, $s$ and of the boundary conditions (appendix~\ref{app:harmonic}). The sources of~\eqref{eq:methods-ampere} are its derivatives, $F=\partial V/\partial\alpha$, $G=\partial V/\partial\Sigma$ and $P=\partial V/\partial s$, and at the conformal point the saddle-point equations of section~\ref{ssec:screened} become
\begin{equation}\label{eq:methods-conformal}
    F=\frac{\partial V}{\partial\alpha}=0~,\qquad G=\frac{\partial V}{\partial\Sigma}=0~,\qquad P=\frac{\partial V}{\partial s}=0~.
\end{equation}

The fluctuations $\delta X=(\delta a^{(1)},\delta\sigma,\delta\Phi)$ around the conformal saddle describe defect operators of the collective fields. Their non-local action is induced by the matter at one loop:
\begin{equation}\label{eq:methods-S2}
S^{(2)}_{\rm eff}=\frac{N_f}{2}\int_{H^2\times S^1}d^3x\sqrt{g}\int_{H^2\times S^1}d^3y\sqrt{g}\;\delta X(x)\,K(x,y)\,\delta X(y)~.
\end{equation}
The propagator of the collective fields is $(N_fK)^{-1}$ and the zeros of~$K$ correspond to defect operators of dimension~$\hat\Delta$ and spin~$\ell$~(appendix~\ref{app:harmonic}). 
There are some useful facts for the following analysis:
\begin{itemize}
    \item {\it Holonomy:} The most important fluctuation is the change of the holonomy at $\ell=0$, $b=\oint\delta a_\varphi\,d\varphi/2\pi$, which is gauge invariant and changes the flux of the line. It corresponds to the lowest defect primary~$\hat f$ in the OPE of the flux density, $f_{12}\supset r^{\hat\Delta-2}\hat f$, which measures the flux through a small disk around the line.\footnote{Since $f_{12}=r^{-1}\partial_rb$, near the line $b\approx r^{\hat\Delta}\,\hat f(\tau)/\hat\Delta$.}
    \item {\it Hessian of~$V$:} For a homogeneous source ($\hat\Delta=1$), the kernel is the Hessian of the Coleman-Weinberg potential. A flat direction of~$V$ is a marginal operator at this order, and a direction in which $V$ curves downward is a relevant operator or an instability (below).
\end{itemize}
The saddle is perturbatively stable if $S^{(2)}_{\rm eff}$ is strictly positive. Normalizable fluctuations on~$H^2$ behave as $r^{\frac12\pm ip}$ with real~$p$, and the kernel is positive for large~$p$. An instability therefore shows up as a zero of the kernel at a real $p_0$, that is, as a defect operator with the complex dimension
\begin{equation}\label{eq:methods-complex}
\hat\Delta=\tfrac12\pm ip_0~.
\end{equation}
This is the analog of a field in AdS$_2$ below the Breitenlohner-Freedman bound $m^2\ge-\frac14$~\cite{Breitenlohner:1982jf,Kaplan:2009kr}. Its modes oscillate in $\log r$, and the action can be lowered at every scale, so the saddle is not a unitary conformal line, as for the Wilson lines of supercritical charge in~\cite{Aharony:2023amq}. A real dimension below one, by contrast, belongs to a relevant operator of a unitary line, which is multicritical if the symmetries allow that operator.

\subsection{Endpoint and Defect Operator Dimensions}\label{ssec:sphere}

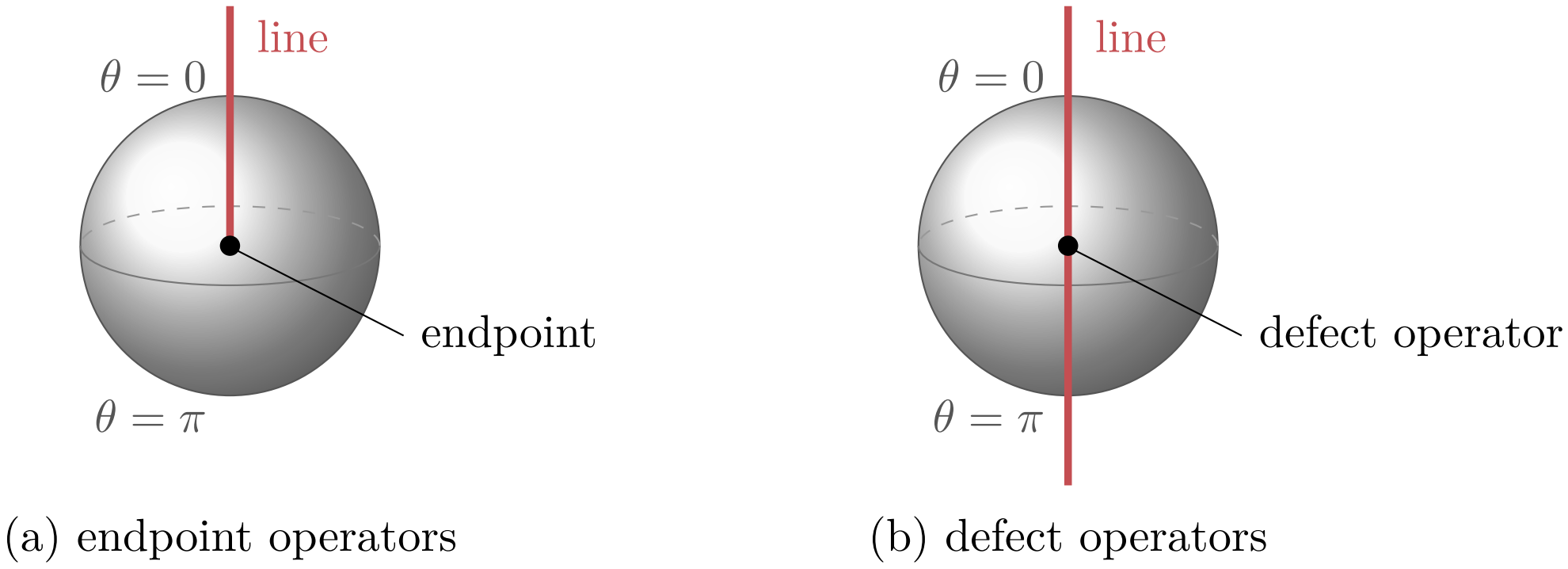
\begin{figure}[!tbp]
\centering
\begin{tikzpicture}[font=\small,>={Stealth[length=5pt]}]
\foreach \x/\twice/\lab/\op in {0/0/{(a) endpoint operators}/{endpoint}, 7/1/{(b) defect operators}/{defect operator}} {
\begin{scope}[xshift=\x cm]
  \shade[ball color=neutral!5] (0,0) circle (1.25);
  \draw[neutral] (0,0) circle (1.25);
  \draw[neutral!60,dashed] (1.25,0) arc[start angle=0,end angle=180,x radius=1.25,y radius=0.33];
  \draw[neutral!80] (-1.25,0) arc[start angle=180,end angle=360,x radius=1.25,y radius=0.33];
  \draw[phaseB,line width=1.8pt] (0,0) -- (0,2.0);
  \ifnum\twice=1 \draw[phaseB,line width=1.8pt] (0,0) -- (0,-2.0); \fi
  \fill (0,0) circle (2.4pt);
  \node[phaseB,right] at (0.08,1.75) {line};
  \draw (0.06,-0.04) -- (1.45,-0.75); \node[right] at (1.45,-0.75) {\op};
  \node[neutral,left] at (-0.05,1.42) {$\theta=0$};
  \node[neutral,left] at (-0.05,-1.42) {$\theta=\pi$};
  \node at (0,-2.45) {\lab};
\end{scope}}
\end{tikzpicture}
\caption{Radial quantization about a point of the line (black dot). (a)~For endpoints the sphere is pierced once, at $\theta=0$, and the south pole $\theta=\pi$ is smooth. (b)~For local defect operators, the sphere is pierced at both poles.}
\label{fig:methods-frames}
\end{figure}

We compute the dimensions of endpoint and defect operators using radial quantization around a point on the line. An endpoint operator is a state on the sphere pierced once by the line~\cite{Iqbal:2025yop,Lanzetta:2025xfw}, at the north pole ($\theta=0$), while a local defect operator lives on a sphere pierced at both poles (figure~\ref{fig:methods-frames}). At large~$N_f$ the ground state in a sector corresponds to a static saddle, and its energy is $N_f$ times the Casimir energy of one flavor, as for monopole operators~\cite{Borokhov:2002ib,Metlitski:2008dw,Pufu:2013vpa}.

The scaling dimensions of endpoint and defect operators, $\Delta_{\rm end}$ and~$\hat\Delta$, are computed, using the same regulator in every configuration~\cite{Cuomo:2024psk}, as
\begin{equation}\label{eq:methods-Dend}
\Delta_{\rm end}=N_f\Big(E_{D1}-\tfrac12E_{DD}-\tfrac12E_{11}\Big)+\mathcal{O}(N_f^0)~,\qquad \hat\Delta=N_f\big(E_{DD}'-E_{DD}\big)+\mathcal{O}(N_f^0)~,
\end{equation}
where $E_{D1}$, $E_{DD}$ and $E_{11}$ are the Casimir energies per flavor on the once-pierced sphere, on the twice-pierced sphere of the straight line, and on the empty sphere, and $E_{DD}'$ is the energy of the excited saddle on the twice-pierced sphere. The subtractions remove the volume and curvature divergences of~\eqref{eq:methods-div} and the self-energy of the punctures. The mass term cancels only if the configurations have the same integrated mass operator. Otherwise its divergence must be subtracted before the cutoff is removed. We evaluate the Casimir energies with a smooth cutoff ${\rm erfc}(|E|/\Lambda)$ on the single-particle levels, subtract the term quadratic in the electric potential that this cutoff induces, and extrapolate in~$1/\Lambda$ (appendix~\ref{app:sphere}).

Both cylinders admit translations in radial time~$t=\log\sqrt{\tau^2+r^2}$ and rotations around the line, combined with a gauge rotation when $\Phi$ winds, and the saddle depends on~$\theta$. When the line is invariant under a reflection that combines $\varphi\to-\varphi$ with charge conjugation, the components $a_\theta$ and $a_t$ and the variation of the phase of~$\Phi$ are odd, and the flat-space fields are
\begin{equation}\label{eq:methods-sphere}
    a^{(1)}=A(\theta)\,d\varphi~,\qquad \sigma=e^{-\Delta_\sigma t}\,\Sigma(\theta)~,\qquad \Phi=e^{-t}\,H(\theta)\,e^{iw\varphi}~,
\end{equation}
with real functions $A$, $\Sigma$ and~$H$. At a puncture the configuration approaches the straight line, with $r=\sin\theta$ on the unit sphere,
\begin{equation}\label{eq:methods-puncture}
A(\theta)\to\alpha~,\qquad \Sigma(\theta)\to\frac{\Sigma}{\sin^{\Delta_\sigma}\theta}~,\qquad H(\theta)\to\frac{s}{\sin\theta}\qquad(\theta\to0)~,
\end{equation}
and the matter modes obey the boundary conditions on the line. The saddle-point equations are the analogs of those of section~\ref{ssec:screened} for the profiles $A(\theta)$, $\Sigma(\theta)$ and~$H(\theta)$, without the Maxwell term and~$\mathscr U$, together with Gauss's law, which requires the total gauge charge on the sphere to vanish. When fermion zero modes are present, Gauss's law constrains their occupation. We extremize the energy over a finite family of profiles obeying~\eqref{eq:methods-puncture} (appendix~\ref{app:sphere}). The boundary conditions at the south pole depend on the operators we are studying.
\begin{itemize}
    \item {\it Endpoint operators:} The pole $\theta=\pi$ is smooth. A regular gauge there exists only if $A(\pi)\in\Z$, so the flux $A(\pi)-A(0)$ differs from $-\alpha$ by an integer which fixes the magnetic charge of the endpoint (section~\ref{ssec:endpoints}). In this gauge $\Phi\propto H\,e^{i(w-2A(\pi))\varphi}$, so $H$ has a zero of order $|w-2A(\pi)|$ at the smooth pole, that is $2|q_\CM|$ for $w=2\alpha$.
    \item {\it Defect operators:} Both poles are punctures, with holonomy $e^{2\pi i\alpha}$, so $A(0)$ and $A(\pi)$ both equal $\alpha$ up to integers, and their difference is the magnetic charge of the defect operator.
\end{itemize}

\section{Scalar QED\texorpdfstring{$_3$}{3}}\label{sec:sqed}

At large~$N_f$, the critical point of scalar QED$_3$ is the critical $\mathbb{CP}^{N_f-1}$ model~\cite{Halperin:1973jh}. At $N_f=1$ it is dual to the $O(2)$ Wilson-Fisher fixed point~\cite{Peskin:1977kp,Dasgupta:1981zz}. We show that at large~$N_f$ its $\pi$-flux line has an unstable conformal saddle, with defect operators of complex dimension, and the line flows to TQM$_2$, the topological quantum mechanics with two states. At small~$N_f$ we expect a stable conformal line, which is dual to the halon at $N_f=1$~\cite{Komargodski:2025jbu}.

\subsection{The Theory and Its Vortex Lines}\label{ssec:sqed-theory}

Scalar QED$_3$ is the theory of $N_f$ complex scalars~$\phi_i$ of charge one coupled to a dynamical $U(1)$ gauge field~$a^{(1)}$, with the Euclidean Lagrangian
\begin{equation}\label{eq:sqed-L}
    \mathscr L=\frac{N_f}{4\lambda}\,f_{\mu\nu}f_{\mu\nu}+\sum_{i=1}^{N_f}|D_\mu\phi_i|^2+m^2\,\phi^\dagger\phi+\frac{\lambda_4}{N_f}\,\big(\phi^\dagger\phi\big)^2~.
\end{equation}
It is also called the Abelian Higgs model. The quartic coupling~$\lambda_4$ has the dimension of mass and, like~$\lambda$, is held fixed as $N_f\to\infty$. For the large-$N_f$ analysis we write the quartic coupling using the HS field~$\sigma$ of section~\ref{ssec:effective-action},
\begin{equation}\label{eq:sqed-Lsigma}
    \mathscr L=\frac{N_f}{4\lambda}\,f_{\mu\nu}f_{\mu\nu}+\sum_{i=1}^{N_f}|D_\mu\phi_i|^2+\sigma\,\phi^\dagger\phi-\frac{N_f}{4\lambda_4}\,\sigma^2-\frac{N_f}{g_c}\,\sigma~.
\end{equation}
Integrating out~$\sigma$ gives~\eqref{eq:sqed-L} with $m^2=-2\lambda_4/g_c$, up to a constant. Integrating out the scalars instead gives the effective action~\eqref{eq:methods-Seff} with the scalar determinant~\eqref{eq:methods-Gamma} and $\mathscr U=-\sigma^2/4\lambda_4-\sigma/g_c$, whose last term is the counterterm that tunes the bulk to its critical point, the only coupling that requires tuning.

\subsubsection{Symmetries, Anomalies and Phases}\label{sssec:sqed-symmetries}

The global symmetry is $\big(PSU(N_f)\times U(1)_\CM\big)\rtimes\big(\Z_2^{\mathsf C}\times\Z_2^{\mathsf T}\big)$~\cite{Komargodski:2017dmc,Komargodski:2025jbu}, because the center of $SU(N_f)$ is a gauge transformation, and $\mathsf C$ and~$\mathsf T$ act as in section~\ref{ssec:symmetries}, with $\phi_i\to\phi_i^*$ under~$\mathsf C$. The scalars have no zero modes in a monopole background, so the monopole operator~$\CM$ of unit magnetic charge is a flavor-singlet scalar. For $N_f\ge2$, $PSU(N_f)$ and $U(1)_\CM$ have a mixed 't~Hooft anomaly~\cite{Komargodski:2017dmc}: in a $PSU(N_f)$ background that does not lift to $SU(N_f)$, the flux of~$a^{(1)}$, and with it the charge~$q_\CM$, is fractional. A phase that preserves both symmetries therefore cannot be trivially gapped.

A positive mass squared of the scalars leads to the Coulomb phase, and a negative one to the Higgs phase. For $N_f\ge2$ each breaks one of the two symmetries involved in the anomaly spontaneously: the Coulomb phase breaks $U(1)_\CM$ and the Higgs phase $PSU(N_f)$.

\subsubsection{Vortex Lines in the UV}\label{ssec:sqed-lines}

A vortex line of scalar QED$_3$ is specified by its holonomy~$\alpha$ mod~1 and, for $\alpha\neq\frac12$, by the subspace of the $k$ flavors with the alternate boundary condition (section~\ref{ssec:bc}). The $\pi$-flux line is unique. It preserves $\mathsf C_\pi$, $\mathsf T_\pi$ and~$\mathsf R_\pi$ and carries the defect anomaly of section~\ref{ssec:anomaly}: all states on a spatial slice pierced by the line carry fractional $q_\CM\in\Z+\frac12$, and therefore
\begin{equation}\label{eq:sqed-anomaly}
\mathsf C_\pi\,e^{i\pi Q_\CM}=-\,e^{i\pi Q_\CM}\,\mathsf C_\pi~.
\end{equation}

Away from $\pi$-flux, the symmetries act on the data as follows:
\begin{itemize}
    \item {\it Flavor:} $PSU(N_f)$ rotates the subspace of alternate flavors, and a line with $0<k<N_f$ breaks it to the subgroup that preserves this subspace.
    \item {\it $\mathsf C$, $\mathsf T$ and~$\mathsf R$:} They preserve the boundary condition of each flavor, but change the holonomy. The products $\mathsf{CT}$ and~$\mathsf{CR}$ are preserved.
\end{itemize}
Besides the $\pi$-flux line, the lines that preserve $PSU(N_f)$ are, at every other non-integer holonomy, the standard line, $k=0$, and the line with every flavor alternate, $k=N_f$, which requires tuning one flavor-singlet coupling.

\subsection{Flows from the UV: Screening and TQM\texorpdfstring{$_2$}{2}}\label{ssec:sqed-flows}

Scalar QED$_3$ has two scales, $1/\lambda$ and~$1/\lambda_4$. On the radial ansatz~\eqref{eq:methods-radial} the saddle-point equations~\eqref{eq:methods-ampere}, with the bulk value of~$G$ subtracted, become
\begin{equation}\label{eq:sqed-flow-eqs}
\frac{2\pi}{\lambda r}\Big[(r\partial_r)^2-2r\partial_r\Big]a_\varphi(r)=F[r]~,\qquad \frac{\pi}{\lambda_4 r}\,\Sigma(r)=G[r]~.
\end{equation}
\begin{figure}[!htbp]
\centering
\includegraphics[width=\textwidth]{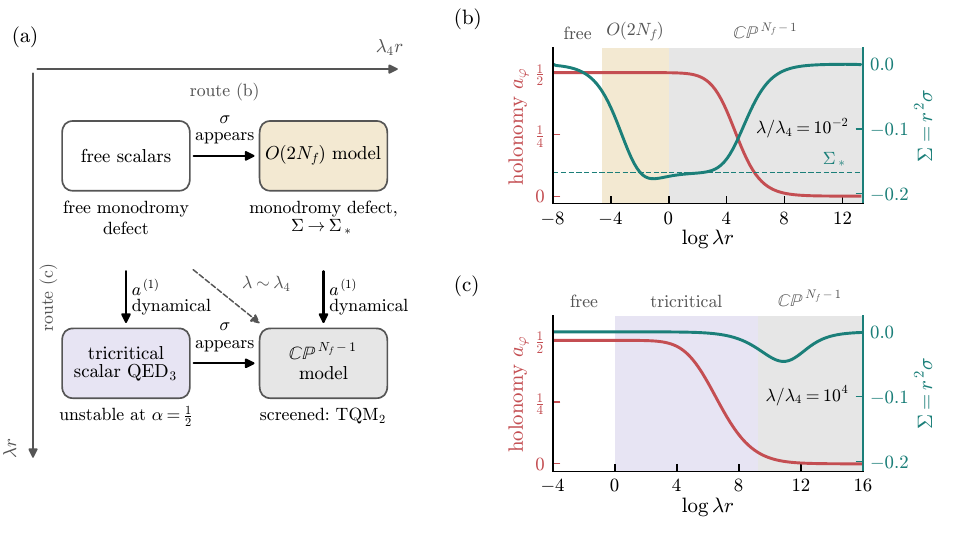}
\caption{Flows of the standard $\pi$-flux line of scalar QED$_3$ at leading order in $1/N_f$. (a)~The regimes of the bulk in the plane of $\lambda_4r$ and~$\lambda r$, with what the $\pi$-flux line is in each. (b,~c)~The holonomy and~$\Sigma$ of the screened saddle along the two routes, with the regime of the bulk shaded (appendix~\ref{app:sqed}). Along route~(b) the line first becomes the $O(2N_f)$ monodromy defect, and along route~(c) it screens near the tricritical point.}
\label{fig:sqed-flows}
\end{figure}

\begin{figure}[!htbp]
\centering
\includegraphics[width=\textwidth]{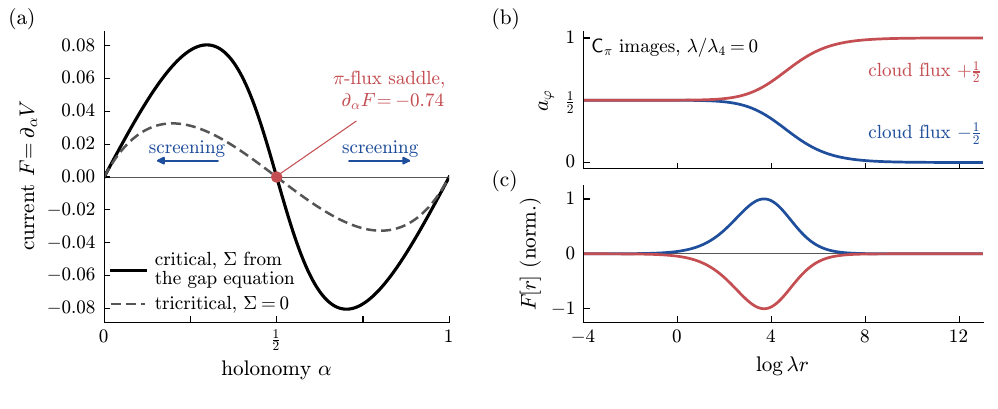}
\caption{Screening in scalar QED$_3$ at leading order in $1/N_f$. (a)~The current $F=\partial_\alpha V$ of the homogeneous configurations $a^{(1)}=\alpha\,d\varphi$, $\sigma=\Sigma/r^2$, at the critical point, with $\Sigma$ solving the gap equation, and at the tricritical point, $\Sigma=0$. It drives the holonomy toward the nearest integer and vanishes at $\pi$-flux, a maximum of~$V$. (b,~c)~The holonomy and the angular current of the two screened saddles of the $\pi$-flux line at $\lambda/\lambda_4=0$, which are exchanged by~$\mathsf C_\pi$.}
\label{fig:sqed-potential}
\end{figure}

A line defined at a tube of radius $\epsilon\ll1/\lambda,1/\lambda_4$ flows through the bulk regimes of figure~\ref{fig:sqed-flows}a. Depending on~$\lambda/\lambda_4$, it spends more RG time $\Delta\log r\approx|\log(\lambda/\lambda_4)|$ near one of two intermediate fixed points, where it can approach a line of that fixed point very closely:
\begin{itemize}
    \item {\it $\lambda\ll\lambda_4$, the $O(2N_f)$ fixed point:} For $1/\lambda_4\ll r\ll1/\lambda$ the bulk is close to the $O(2N_f)$ Wilson-Fisher fixed point. The holonomy is frozen, while $\Sigma$ relaxes to the solution of the gap equation at $r\sim1/\lambda_4$, where the quartic coupling becomes strong. The line becomes the monodromy defect of the $O(2N_f)$ model~\cite{Giombi:2021uae} (figure~\ref{fig:sqed-flows}b).

    \item {\it $\lambda\gg\lambda_4$, the tricritical point:} For $1/\lambda\ll r\ll1/\lambda_4$ the bulk is close to the tricritical point of scalar QED$_3$~\cite{Benvenuti:2018cwd,Chester:2023njo}. The gauge field is dynamical while $\sigma$ is frozen at zero. The scalars are diamagnetic\footnote{A gauge field can only raise the kinetic energy of a spinless boson, $|D_\mu\phi|\ge|\partial_\mu|\phi||$, and the energy of the scalars grows with the flux through the line, from $\alpha=0$ to its maximum at $\alpha=\frac12$ (figure~\ref{fig:sqed-potential}a). To decrease their energy, the scalars induce an opposing current. This is the universal diamagnetism of spinless bosons~\cite{Simon:1976un}, which also gives the monopole operators of scalar QED$_3$ their dimension at leading order~\cite{Dyer:2015zha}.} and induce a current that screens the flux away from $\alpha=\frac12$, as in~\eqref{eq:methods-aO}. At $\pi$-flux the $\mathsf C_\pi$-symmetric profile $a_\varphi=\frac12$ solves the saddle-point equations, but develops a tachyon for~$r\gg1/\lambda$ (section~\ref{ssec:sqed-conformal}). For $\lambda/\lambda_4\gtrsim10^4$ any vortex line is screened before the bulk leaves the tricritical regime (figure~\ref{fig:sqed-flows}c).
\end{itemize}
In every case that we have computed, with standard or alternate boundary conditions and at any holonomy, the flux is screened at long distances (appendix~\ref{app:sqed}). Away from $\pi$-flux the holonomy relaxes to the nearest integer, and the line flows to the trivial line. At $\pi$-flux the stable saddles break~$\mathsf C_\pi$ and the holonomy relaxes to 0 or to~1. The line flows to TQM$_2$, which is the sum of the two trivial lines with $\kappa_\CM\in\{0,1\}$. It has defect entropy $g=2$, and its partition function $1+e^{i\oint_\gamma A^{(1)}_\CM}$ matches the defect anomaly~\eqref{eq:uv-pi-cnumber}. This happens at the screening radius
\begin{equation}\label{eq:sqed-rs}
    \lambda r_s\approx1.1\times10^2~\ (\lambda/\lambda_4\to0)~,\qquad \lambda r_s\approx1.4\times10^3~\ (\lambda/\lambda_4\to\infty)~,
\end{equation}
where the holonomy passes~$\frac14$ or~$\frac34$. The two saddles are exchanged by~$\mathsf C_\pi$ and are exactly degenerate (figure~\ref{fig:sqed-potential}b,c). Their screening clouds consist of opposite currents which induce fluxes $\pm\frac12$. 

\subsection{Conformal Lines at Large \texorpdfstring{$N_f$}{Nf}}\label{ssec:sqed-conformal}\label{ssec:sqed-gapped}

At $\pi$-flux the conformal ansatz~\eqref{eq:methods-ansatz} is
\begin{equation}\label{eq:sqed-ansatz}
a^{(1)}=\tfrac12\,d\varphi~,\qquad \sigma=\frac{\Sigma}{r^2}~.
\end{equation}
The gap equation requires the coincident-point propagator of the scalars, $\langle\phi^\dagger\phi\rangle$, to take its standard bulk value. Using the expression for the propagator $\int_0^\Lambda dp\,\mu(p)/(p^2+\nu_m^2)=\frac{1}{2\pi}\big[\log\Lambda-\psi(\nu_m+\frac12)\big]$ of the modes (appendix~\ref{app:harmonic}), where $\psi$ is the digamma function, the gap equation reads
\begin{equation}\label{eq:sqed-gap}
G(\tfrac12,\Sigma)=\frac{1}{2\pi}\sum_{m\in\Z}\Big[\psi\big(|m|+\tfrac12\big)-\psi\Big(\sqrt{(m-\tfrac12)^2+\Sigma}+\tfrac12\Big)\Big]=0~,
\end{equation}
where both sums are cut off by the same smooth function of $(m-\alpha)^2$. Its solution and the defect entropy are found to be
\begin{equation}\label{eq:sqed-saddle}
\Sigma_*=-0.1684~,\qquad \log g_*=0.1617\,N_f~.
\end{equation}
At this order the gauge field enters only through its holonomy, so the saddle coincides with the $\Z_2$ monodromy defect of the $O(2N_f)$ model~\cite{Metlitski:2007mss,Giombi:2021uae}.

The saddle is a maximum of the Coleman-Weinberg potential in the holonomy, with $\partial_\alpha^2V=-0.74$ (figure~\ref{fig:sqed-potential}a). Following section~\ref{ssec:weyl}, this direction belongs to the lowest defect primary~$\hat f$ in the expansion of the flux density, which is odd under~$\mathsf C_\pi$ and has dimension~$\hat\Delta_f$.\footnote{In the bulk $f_{12}$ is a conserved current with protected dimension~2, but $\hat f$ is not protected. Conservation fixes the total flux, but not how it is distributed around the line: the flux through a small disk, $\int_{|x_\perp|<r}f^{(2)}-2\pi\alpha\sim r^{\hat\Delta_f}\hat f$, can scale with any power of~$r$. Conservation would fix $\hat\Delta_f$ only if it were a tilt operator with $\hat\Delta=1$.}
The kernel of the holonomy fluctuation~$b$ is negative for normalizable fluctuations near $p=0$, $\tilde K_{bb}(0)=-0.436$, and vanishes at $p_0=0.828$, so
\begin{equation}\label{eq:sqed-complex}
\hat\Delta_f=\tfrac12\pm0.828\,i~.
\end{equation}
The $\pi$-flux saddle is therefore not a unitary conformal line. The holonomy rolls away from~$\frac12$ at every scale, with one unstable mode each time $\log r$ grows by $\pi/p_0\approx3.8$. These are the negative modes of the symmetric radial saddle of section~\ref{ssec:sqed-flows}, and since $\hat f$ is odd under~$\mathsf C_\pi$, they break~$\mathsf C_\pi$. The instability also occurs at the tricritical point with $\Sigma=0$, where the same operator has $\hat\Delta_f=\frac12\pm0.565\,i$.

Away from $\pi$-flux the current does not vanish (section~\ref{ssec:sqed-flows}), and Amp\`ere's law is not fulfilled. Alternate boundary conditions do not rescue the vortex lines either. At the saddle the modes $m=0,1$ have $\nu=\sqrt{\frac14+\Sigma_*}=0.286<\frac12$, so, unlike in the UV, we may impose an alternate boundary condition for a fraction of the flavors, but all such saddles with nonzero holonomy that we examined are unstable (appendix~\ref{app:sqed}). We therefore find no conformal vortex line in scalar QED$_3$ at large~$N_f$.

\begin{figure}[!tbp]
\centering
\includegraphics[width=\textwidth]{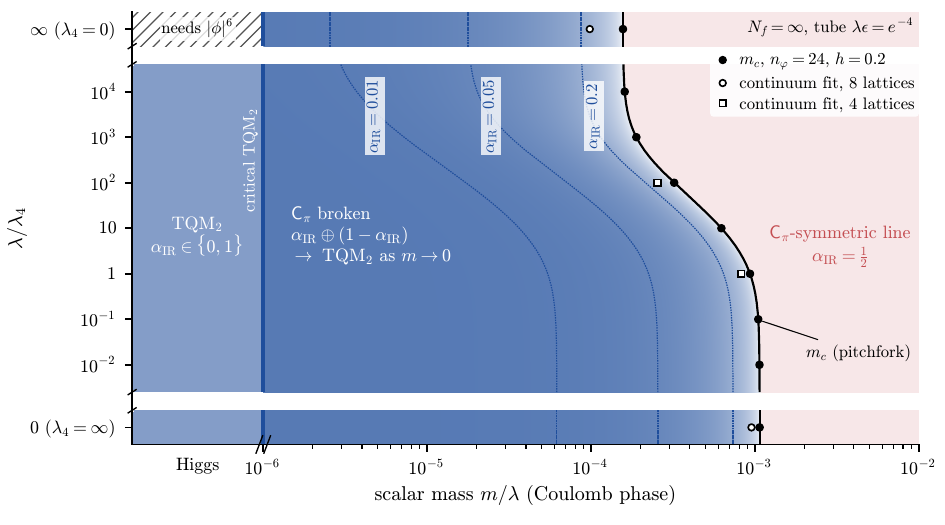}
\caption{Phase diagram of the $\pi$-flux line in scalar QED$_3$. The IR holonomy $\alpha_{\rm IR}$ at $N_f=\infty$ in the Coulomb phase, as a function of the scalar mass~$m$ and $\lambda/\lambda_4$: the line keeps $\alpha_{\rm IR}=\frac12$ for $m>m_c$ (red) and breaks $\mathsf C_\pi$ for $m<m_c$ (blue, shaded by $1-2\alpha_{\rm IR}$); filled symbols mark~$m_c$ on the lattice of the shading, open symbols its continuum limit (appendix~\ref{app:sqed}). In the Higgs phase and at the critical point the line flows to TQM$_2$.}
\label{fig:sqed-phases}
\end{figure}

We now discuss what happens to the vortex lines as we vary the scalar mass. At large~$N_f$ the lines become topological in both phases (figure~\ref{fig:sqed-phases}):
\begin{itemize}
    \item {\it Higgs phase:} The scalars condense, $U(1)_\CM$ is unbroken, and the flux is screened to the nearest integer. The $\pi$-flux line flows to TQM$_2$, as at the critical point, and the other lines flow to the trivial line.

    \item {\it Coulomb phase:} The scalars have mass~$m$ and the photon is the Goldstone boson of $U(1)_\CM$. Beyond $r\sim1/m$ nothing screens the flux, and a line becomes the symmetry line of the emergent electric one-form symmetry with the holonomy~$\alpha_{\rm IR}$ that it has reached at $r\sim1/m$. For $m$ above a critical mass $m_c\approx(0.10$--$0.13)/r_s$, the line keeps $\alpha_{\rm IR}=\frac12$ and~$\mathsf C_\pi$. For $m<m_c$ it breaks~$\mathsf C_\pi$ and becomes the sum of the lines with holonomies $\alpha_{\rm IR}$ and $1-\alpha_{\rm IR}$, which approaches TQM$_2$ as $m\to0$.
\end{itemize}

\subsection{Small \texorpdfstring{$N_f$}{Nf}: The Halon and a Transition in \texorpdfstring{$N_f$}{Nf}}\label{ssec:sqed-small}

At large~$N_f$ the $\pi$-flux line flows to TQM$_2$, which corresponds to a qubit. Any operator that connects the states must carry $q_\CM=\pm1$ due to the different CS levels. The operators of TQM$_2$ are the $2\times2$ matrices acting on its two states. The off-diagonal ones, $S^\pm$, map one state to the other and carry $q_\CM=\pm1$, so they can couple to the bulk monopole operator~$\CM$,
\begin{equation}\label{eq:sqed-switch}
\delta S=y\int d\tau\,\big(S^-\CM+S^+\CM^\dagger\big)~,
\end{equation}
and since TQM$_2$ is topological, $S^\pm$ have dimension zero and $y$ has dimension $1-\Delta_\CM$. The monopole operator has dimension~\cite{Murthy:1989ps,Metlitski:2008dw,Dyer:2015zha}
\begin{equation}\label{eq:sqed-DeltaM}
\Delta_\CM=0.1245922\,N_f+0.3815+\mathcal{O}(1/N_f)~,
\end{equation}
so $y$ is irrelevant at large~$N_f$. Other deformations are irrelevant or forbidden: the operator~$S^z$, which splits the two states, is odd under~$\mathsf C_\pi$, the flavor singlets restricted to the line, the lightest of which is $\sigma$ with dimension $2+\mathcal{O}(1/N_f)$, are irrelevant, and the adjoints are forbidden by $PSU(N_f)$.

In~\cite{Komargodski:2025jbu} it was argued that the $\pi$-flux line is mapped under particle-vortex duality~\cite{Peskin:1977kp,Dasgupta:1981zz} to the halon defect~\cite{Huang:2016qtc,Whitsitt:2017pmf,Chen:2018xqa}, a spin-$\frac12$ impurity in the $O(2)$ model that couples to the order parameter. The two states of the spin carry the $U(1)_\CM$ charges $\pm\frac12$, and the spin realizes the projective action~\eqref{eq:sqed-anomaly}. They argued that the halon flows to a nontrivial conformal line with $g<2$. If the proposal holds, the $\pi$-flux line of the Abelian Higgs model with one flavor should therefore be conformal.

At $N_f=1$ the coupling in~\eqref{eq:sqed-switch} is relevant, and TQM$_2$ could flow to the halon. Therefore, we expect a conformal $\pi$-flux line to appear at small~$N_f$. We call the number of flavors at which the $\pi$-flux line changes from TQM$_2$ to a conformal line the \emph{critical~$N_f$}, $N_f^\star$. Two heuristic estimates place $N_f^\star$ between four and five:
\begin{itemize}
    \item {\it Monopole operator:} The coupling~$y$ in~\eqref{eq:sqed-switch} is relevant for $\Delta_\CM<1$. By~\eqref{eq:sqed-DeltaM}, $\Delta_\CM=1$ at
    \begin{equation}\label{eq:sqed-Nstar}
    N_f^\star\approx\frac{1-0.3815}{0.1245922}=4.96~.
    \end{equation}
    The formula is believed to be accurate even at small~$N_f$, since it matches onto the particle-vortex dual operator at $N_f=1$ well~\cite{Chester:2019ifh,Chester:2022wur}.
    
    \item {\it Defect entropy:} A line defined at short distances passes near the saddle of section~\ref{ssec:sqed-conformal}, with $\log g_*=0.1617\,N_f$, before it screens. A flow to TQM$_2$, with $g=2$, lowers~$g$ only if $g_*>2$. The two are equal at
    \begin{equation}\label{eq:sqed-Nstar-g}
    N_f^\star\approx\frac{\log2}{0.1617}=4.29~.
    \end{equation}
    At the IR fixed point the $\mathcal{O}(N_f^0)$ term is not defined, because the saddle point has complex scaling dimensions. Furthermore, the flow from the weakly gauged $O(2N_f)$ point is driven by a bulk coupling, while the $g$-theorem (section~\ref{ssec:weyl}) concerns defect flows in a fixed bulk CFT, which makes this a simple heuristic.
\end{itemize}
\begin{table}[!tbp]
\centering
\begin{tabular}{lccc}
\toprule
quantity & fuzzy sphere, $N_f=1$ & from large $N_f$ & Monte Carlo \\
\midrule
bulk monopole operator, $\Delta_\CM$ & $0.515$ & $0.506$ & -- \\
defect entropy, $g$ & $1.46(3)$ & -- & -- \\
endpoint, $\Delta_{\rm end}$ & $0.068(4)$ & -- & -- \\
defect operator $S^\pm$, $\hat\Delta(S^\pm)$ & $0.138(12)$ & -- & $0.130(23)$ \\
defect operator $S^z$, $\hat\Delta(S^z)$ & $0.52(5)$ & -- & $0.571(9)$ \\
\bottomrule
\end{tabular}
\caption{The halon at $N_f=1$ on the fuzzy sphere (appendix~\ref{app:fuzzy}), compared with large~$N_f$ and with the quantum Monte Carlo exponents $\nu_\perp=1.15(3)$ and $\nu_z=2.33(5)$ of~\cite{Huang:2016qtc,Chen:2018xqa}, through $\hat\Delta=1-1/\nu$.}
\label{tab:sqed-halon}
\end{table}

We test this numerically by placing the $O(2)$ model with the halon impurity on the fuzzy sphere~\cite{Zhu:2022gjc,Guo:2025odn} (table~\ref{tab:sqed-halon} and appendix~\ref{app:fuzzy}). As a check of the bulk, the order parameter, which is dual to~$\CM$, has dimension $0.515$ with $N_{\rm orb}=11$ orbitals, against $0.519$ from the bootstrap~\cite{Chester:2019ifh}. The defect entropy of the halon extrapolates to $g=1.46(3)$ and lies between 1 and~2 at every size, so a flow from TQM$_2$, with $g=2$, to the halon lowers~$g$, as the $g$-theorem requires. The endpoint of the halon, with $q_\CM=\pm\frac12$, has $\Delta_{\rm end}=0.068(4)$. The dimensions of $S^\pm$ and~$S^z$ agree with those obtained from quantum Monte Carlo~\cite{Huang:2016qtc,Chen:2018xqa}. An earlier fuzzy-sphere study of this defect appeared in~\cite{Sarma:2026lte}; we compare with it in appendix~\ref{app:fuzzy}.

\section{QED\texorpdfstring{$_3$}{3}}\label{sec:qed}

In this section we study the vortex lines of QED$_3$. Unlike in scalar QED$_3$, the $\pi$-flux lines are not unique, but labeled by a unitary matrix $W\in U(N_f)$, the boundary condition of the fermions. Also unlike in scalar QED$_3$, we find stable conformal $\pi$-flux lines at large~$N_f$.

\subsection{The Theory and Its Vortex Lines}\label{ssec:qed-theory}

We focus on QED$_3$ with an even number $N_f = 2N$ of two-component Dirac fermions~$\psi_i$ of charge one coupled to a dynamical $U(1)$ gauge field~$a^{(1)}$, with the Euclidean Lagrangian
\begin{equation}\label{eq:qed-L}
\mathscr L=\frac{N_f}{4\lambda}\,f_{\mu\nu}f_{\mu\nu}+\sum_{i=1}^{N_f}i\bar\psi_i\gamma^\mu D_\mu\psi_i~.
\end{equation}
At distances $r\gg1/\lambda$ the theory is expected to flow to a CFT for $N_f>2$~\cite{Pisarski:1984dj,Appelquist:1988sr,Karthik:2015sgq,Dumitrescu:2024jko}.

\subsubsection{Symmetries, Anomalies and Phases}\label{sssec:qed-symmetries}

The internal symmetry consists of the flavor rotations $SU(N_f)$ and the magnetic symmetry $U(1)_\CM$. Unit monopole operators have one fermion zero mode per flavor and Gauss's law forces half of the zero modes to be filled, such that $\mathcal{M}$ transforms in the rank-$\frac{N_f}2$ antisymmetric representation of $SU(N_f)$~\cite{Borokhov:2002ib,Dyer:2013fja}. The center element $e^{2\pi i/N_f}\mathbf 1$ of $SU(N_f)$ acts on the fermions as a gauge rotation, and on an operator of magnetic charge~$q_\CM$, whose $SU(N_f)$ representation has $N_f$-ality $\frac{N_f}2q_\CM$, as $(-1)^{q_\CM}$, the same as the $U(1)_\CM$ rotation by~$\pi$. The $\Z_{N_f}$ generated by $e^{2\pi i/N_f}\mathbf 1$ together with the $U(1)_\CM$ rotation by~$\pi$ therefore acts trivially on gauge-invariant operators, and the faithful internal symmetry is~\cite{Benini:2017dus,Cordova:2017kue}
\begin{equation}\label{eq:qed-symmetry}
\frac{SU(N_f)\times U(1)_\CM}{\Z_{N_f}}\cong\frac{U(N_f)}{\Z_{N_f/2}}~.
\end{equation}
The theory is also invariant under $\mathsf C$, $\mathsf T$ and~$\mathsf R$, which act on the gauge fields as in~\eqref{eq:uv-CTR} and on the fermions as in~\eqref{eq:qed-CTR-fermions}. On the mass term $i\bar\psi_iM_{ij}\psi_j$, with $M$ Hermitian, they act as
\begin{equation}\label{eq:qed-mass-action}
\mathsf C:\ M\mapsto M^T~,\qquad \mathsf T:\ M\mapsto-M^T~,\qquad \mathsf R:\ M\mapsto-M~,
\end{equation}
so $\mathsf{CT}$ forbids every mass term, and no coupling has to be tuned~\cite{Dumitrescu:2024jko}.

These symmetries have 't~Hooft anomalies~\cite{Benini:2017dus,Dumitrescu:2024jko}. $N_f=2$ has a mixed anomaly between $U(2)$ and time reversal~$\mathsf T$, with anomaly-inflow action $\pi\int_{\mathcal M_4}c_2\big(U(2)\big)$. It cannot be matched by a trivially gapped phase, nor by a topological field theory~\cite{Dumitrescu:2024jko}. For $N_f\ge4$ the quotient in~\eqref{eq:qed-symmetry} gives an additional self-anomaly of $U(N_f)/\Z_{N_f/2}$~\cite{Dumitrescu:2024jko}.

\subsubsection{Vortex Lines in the UV}\label{sssec:qed-lines}

At $\pi$-flux the singular mode of each flavor has $\nu=0$. Writing it as $r^{-\frac12}\chi_i(\tau,r)$, the field $\chi_i=(\chi_{i,+},\chi_{i,-})$ is a massless two-dimensional Dirac fermion on the half-plane $r>0$. Its two components scale in the same way, so the boundary condition at $r=0$ can mix them~\cite{deSousaGerbert:1988kpn,Sitenko:1996np,Barkeshli:2025cjs}, and the boundary conditions are the unitary matrices
\begin{equation}\label{eq:uv-W}
    \chi_+=W\chi_-~,\qquad W\in U(N_f)~,
\end{equation}
with eigenphases $\theta_1,\ldots,\theta_{N_f}$. We specify the lines by writing $L[W]$ or $L[\theta_1,\ldots,\theta_{N_f}]$ or $L[\theta]$ when all phases are equal, and $L[(\theta)^p,(\theta')^q]$ for $p$ phases~$\theta$ and $q$ phases~$\theta'$.  A flux tube without further couplings gives the line $L[\pi]$ with $W=-\mathbf 1$, and every other~$W$ is realized by a flavor background or flavor-dependent masses inside the tube (appendix~\ref{app:dirac}).

The matrix~$W$ induces a worldline level~$\kappa_a$ (section~\ref{ssec:classes}). An axial rotation $\chi_{i,\pm}\to e^{\pm i\beta_i}\chi_{i,\pm}$ of the singular modes rotates $\theta_i\to\theta_i+2\beta_i$ and, through the two-dimensional chiral anomaly, induces a theta term on the half-plane, which is a Wilson line,
\begin{equation}\label{eq:qed-theta}
\frac{\Delta\arg\det W}{2\pi}\int_{r>0}f^{(2)}=\frac{\Delta\arg\det W}{2\pi}\oint_\gamma a^{(1)}~.
\end{equation}
Since we define $L[\pi]$ to carry no Wilson line, the line $L[W]$ has
\begin{equation}\label{eq:qed-index}
\kappa_a=\sum_{i=1}^{N_f}\frac{\theta_i-\pi}{2\pi}=\frac1{2\pi}\arg\det W\mod1~,
\end{equation}
which also follows from the $\eta$-invariant~\cite{Atiyah:1975jf} of the singular modes. As in section~\ref{ssec:classes}, we cancel this level by a Wilson line in the definition of the line.

The symmetries act on the data as
\begin{equation}\label{eq:qed-actions}
\begin{alignedat}{3}
    SU(N_f)&:\quad & W&\mapsto UWU^\dagger~, &\qquad &\\
    \mathsf C_\pi&:\quad & W&\mapsto-W^*~, &\qquad \theta_i&\mapsto\pi-\theta_i~,\\
    \mathsf T_\pi&:\quad & W&\mapsto-W^T~, &\qquad \theta_i&\mapsto\theta_i+\pi~,\\
    \mathsf R_\pi&:\quad & W&\mapsto-W~, &\qquad \theta_i&\mapsto\theta_i+\pi~,\\
    \mathsf{CT}&:\quad & W&\mapsto W^\dagger~, &\qquad \theta_i&\mapsto-\theta_i~.
\end{alignedat}
\end{equation} 
The phases fix the one-point functions of the angular current and of the mass of each flavor. Near the tube, at $\lambda r\ll1$, the fermions are free, and in the normalization of~\eqref{eq:methods-ampere}
\begin{equation}\label{eq:qed-onepoint}
F=-\frac{1}{2\pi N_f}\sum_{i=1}^{N_f}\cos\theta_i~,\qquad 4\pi^2r^2\langle i\bar\psi_i\psi_i\rangle=\sin\theta_i\quad(\text{no sum over }i)~.
\end{equation}
For a single free Dirac fermion with general self-adjoint boundary conditions these one-point functions were computed in~\cite{Sitenko:1999jw,Sitenko:2000zt}. The simplest lines singled out by symmetry, up to flavor rotations, are:
\begin{itemize}
    \item {\it Flavor-symmetric lines:} $SU(N_f)$ forces $W=e^{i\theta}\mathbf 1$, which gives the lines~$L[\theta]$. Since $\mathsf T_\pi$ and $\mathsf R_\pi$ shift $\theta$ by~$\pi$, no simple line preserves $SU(N_f)$ and $\mathsf T_\pi$ or~$\mathsf R_\pi$.
    \item {\it $\mathsf T$-family:} the lines $L[(\theta)^{N_f/2},(\theta+\pi)^{N_f/2}]$, which are invariant under $\mathsf T_\pi$ and $\mathsf R_\pi$. It runs from $L[(0)^{N_f/2},(\pi)^{N_f/2}]$ at $\theta=0$ to $L[(\frac\pi2)^{N_f/2},(-\frac\pi2)^{N_f/2}]$ at $\theta=\frac\pi2$.
    \item {\it $\mathsf C$-family:} the lines $L[(\theta)^{N_f/2},(\pi-\theta)^{N_f/2}]$, which are invariant under $\mathsf C_\pi$. It runs from $L[(0)^{N_f/2},(\pi)^{N_f/2}]$ at $\theta=0$ to $L[\frac\pi2]$ at $\theta=\frac\pi2$.
\end{itemize}
Every $\mathsf C_\pi$- or $\mathsf T_\pi$-invariant line is current-free,
\begin{equation}\label{eq:qed-ampere}
\sum_{i=1}^{N_f}\cos\theta_i=0~.
\end{equation}

The anomalies of section~\ref{ssec:anomaly} are:
\begin{itemize}
    \item {\it Charge conjugation:} For $\kappa_a=\frac12$ the dressing breaks $\mathsf C_\pi$, $\mathsf{CT}$ and~$\mathsf{CR}$ (figure~\ref{fig:uv-genuine}). For instance, $L[(\frac\pi2)^{N_f-q},(-\frac\pi2)^q]$ has $\kappa_a=\frac{N_f}4-\frac q2$ and $L[(0)^{N_f/2},(\pi)^{N_f/2}]$ has $\kappa_a=\frac{N_f}4$ mod~1, so for $N_f=2$ mod~4 the lines $L[\pm\frac\pi2]$ and $L[(0)^{N_f/2},(\pi)^{N_f/2}]$ carry this anomaly. $\mathsf T_\pi$ and $\mathsf R_\pi$ preserve $\kappa_a$ mod~1. At leading order in~$1/N_f$ the dressed lines are neutral: each flavor of $L[(0)^{N_f/2},(\pi)^{N_f/2}]$ has $\theta_i=0$ or~$\pi$, fixed by $\mathsf{CT}$, and each flavor of $L[\pm\frac\pi2]$ has $\theta_i=\pm\frac\pi2$, fixed by~$\mathsf C_\pi$, so the fermions induce no charge away from the line, the Wilson line cancels the charge on it, and $\mathcal E=0$. Since the dressing breaks $\mathsf C_\pi$, $\mathsf{CT}$ and~$\mathsf{CR}$, no symmetry forbids an electric field at higher orders, which at $\pi$-flux the fermions would screen~\cite{Aharony:2023amq}.
    
    \item {\it Magnetic symmetry:} Every $\pi$-flux line that preserves $\mathsf C_\pi$, $\mathsf T_\pi$ or~$\mathsf R_\pi$, possibly combined with a flavor rotation, carries the defect anomaly~\eqref{eq:uv-pi-cnumber}, for instance the $\mathsf T$-family and, for $N_f=0$ mod~4, $L[\pm\frac\pi2]$. A line that breaks all three, such as $L[\pi]$, can flow to a single trivial line.

    \item {\it Reflection:} For $N_f=2$ mod~4 the square of the reflection, like that of~$\mathsf{CT}$~\cite{Cordova:2017kue}, is the $U(1)_\CM$ rotation by~$\pi$ up to~$(-1)^F$, which acts as~$\pm i$ on the endpoints with $q_\CM=\pm\frac12$, while $\mathsf R_\pi$ exchanges them. A simple $\pi$-flux line therefore preserves $\mathsf R_\pi$ only together with a flavor rotation, as the $\mathsf T$-family does. For every even~$N_f$ the generator of the center of $SU(N_f)$ commutes with~$\mathsf R_\pi$ but acts with opposite signs on these endpoints, so no simple line preserves both $SU(N_f)$ and~$\mathsf R_\pi$. This is the gauged version of an anomaly in~\cite{BoyleSmith:2026eac}.\footnote{We are grateful to Gabriel Cuomo for this observation.}
\end{itemize}

For general holonomies, $\alpha\neq\frac12$, there are alternate and standard boundary conditions as in scalar QED$_3$. The lines with $k$ alternate flavors break $SU(N_f)$ to $S\big(U(k)\times U(N_f-k)\big)$. The alternate bilinears are relevant but odd under $\mathsf{CT}$ and~$\mathsf{CR}$, so flavors can stay alternate without tuning.

\subsection{Flows from the UV}\label{ssec:qed-flows}

 We solve Amp\`ere's law~\eqref{eq:methods-ampere} on the radial ansatz~\eqref{eq:methods-radial}, with $\Gamma$ the fermion determinant~\eqref{eq:methods-Gamma} of one flavor, which we evaluate mode by mode on a lattice in $\log r$, and find the profile by Newton's method (appendix~\ref{app:sqed}). All results below are at leading order in $1/N_f$.

At $\pi$-flux, $L[\pi]$ has the standard boundary condition in every flavor and carries the current $\frac1{2\pi}$ per flavor. It screens and flows to the trivial line, with the holonomy passing~$\frac14$ at $\lambda r_s\approx21.8$. Its $\mathsf C_\pi$ image $L[0]$ antiscreens and flows to holonomy one.

\begin{figure}[!tbp]
\centering
\includegraphics[width=0.72\textwidth]{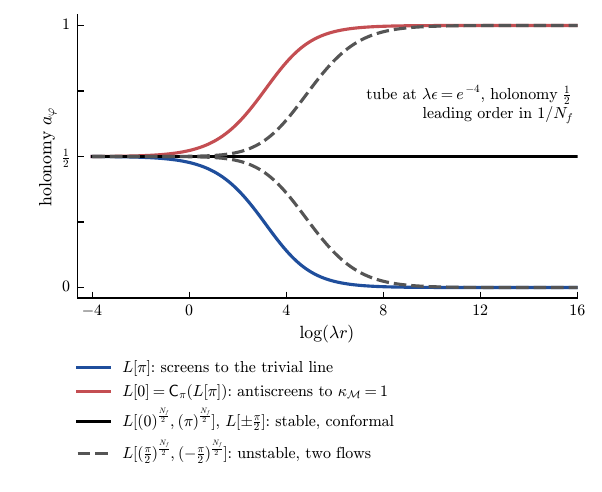}
\caption{Holonomy profiles of lines at $\pi$-flux, at leading order in $1/N_f$ with the tube at $\lambda\epsilon=e^{-4}$, for the three realizations of the defect anomaly. $L[\pi]$ screens to the trivial line and its $\mathsf C_\pi$ image $L[0]$ antiscreens to holonomy one. The stable current-free lines $L[(0)^{N_f/2},(\pi)^{N_f/2}]$ and $L[\pm\frac\pi2]$ stay at holonomy~$\frac12$. The unstable line $L[(\frac\pi2)^{N_f/2},(-\frac\pi2)^{N_f/2}]$ flows to one of two degenerate screened saddles, which are $\mathsf C_\pi$ images.}
\label{fig:qed-flows-std}
\end{figure}

The current-free lines (section~\ref{ssec:qed-conformal}), such as $L[(0)^{N_f/2},(\pi)^{N_f/2}]$, $L[\pm\frac\pi2]$ and the $\mathsf T$-family near $\theta=0$, trivially fulfill Amp\`ere's law and keep the holonomy~$\frac12$ at every scale. Beyond $r\sim1/\lambda$ unstable lines, such as $L[(\frac\pi2)^{N_f/2},(-\frac\pi2)^{N_f/2}]$, develop negative modes and flow to one of two degenerate screened saddles, at $\alpha_{\rm IR}\in\{0,1\}$ as in scalar QED$_3$. Depending on their boundary condition, these lines end in one of three ways, consistent with the defect anomaly of $U(1)_\CM$ (figure~\ref{fig:qed-flows-std}):
\begin{itemize}
    \item {\it Trivial line:} the boundary condition breaks $\mathsf C_\pi$, $\mathsf T_\pi$ and~$\mathsf R_\pi$, as for $L[\pi]$ and~$L[0]$.
    \item {\it Conformal line:} the line preserves one of them and is stable, as for $L[\pm\frac\pi2]$.
    \item {\it TQM$_2$:} the line preserves one of them and is unstable, and the flow breaks the symmetry spontaneously, as for $L[(\frac\pi2)^{N_f/2},(-\frac\pi2)^{N_f/2}]$.
\end{itemize}

\begin{figure}[!tbp]
\centering
\includegraphics[width=\textwidth]{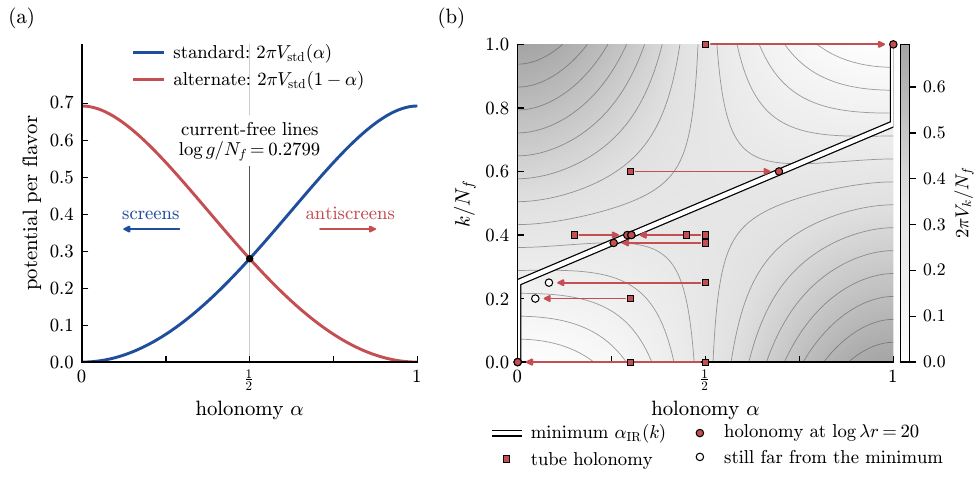}
\caption{The holonomy potential~\eqref{eq:qed-Vk} at leading order in $1/N_f$. (a)~The potential of one standard flavor, which screens the flux, and of one alternate flavor, which antiscreens it; their minimum has a cusp at $\pi$-flux. (b)~The potential $2\pi V_k/N_f$ against the holonomy~$\alpha$ and the number~$k$ of flavors that pass through $\theta=0$, with its minimum~\eqref{eq:qed-flow-endpoint} (white) and computed flows of lines that preserve $\mathsf{CT}$, from the tube (squares) to $\log\lambda r=20$ (circles), where the flows marked by open circles are still far from the minimum.}
\label{fig:qed-flow-overview}
\end{figure}

Away from $\pi$-flux, angular currents are induced by the boundary conditions:
\begin{equation}\label{eq:qed-CJ}
F_{\rm std}(\alpha)=\frac{(1-4\alpha^2)\tan\pi\alpha}{8}~,\qquad F_{\rm alt}(\alpha)=-F_{\rm std}(1-\alpha)~.
\end{equation}
The standard current agrees with the free-fermion results of~\cite{Jackiw:2009bw,Milstein:2010mt,Barkeshli:2025cjs}. It is positive for $0<\alpha<\frac12$ and screens the flux, while the alternate current is negative and antiscreens it (figure~\ref{fig:qed-flow-overview}a). A line with $k$ alternate flavors therefore carries
\begin{equation}\label{eq:qed-F-split}
N_fF=(N_f-k)\,F_{\rm std}(\alpha)+k\,F_{\rm alt}(\alpha)=\frac{(1-2\alpha)\tan\pi\alpha}{8}\,\big[(1+2\alpha)N_f-4k\big]~,
\end{equation}
which vanishes at
\begin{equation}\label{eq:qed-alphak}
\alpha_k=\frac{2k}{N_f}-\frac12~.
\end{equation}
Here we let $k$ count the flavors that pass through $\theta=0$ at $\pi$-flux, so that~\eqref{eq:qed-F-split} holds for all $0<\alpha<1$, and $\mathsf C_\pi$ maps $k$ to $N_f-k$. Since $F=\partial_\alpha V$~\cite{Barkeshli:2025cjs}, the current is the slope of the holonomy potential
\begin{equation}\label{eq:qed-Vk}
N_fV=V_k(\alpha)=(N_f-k)\,V_{\rm std}(\alpha)+k\,V_{\rm std}(1-\alpha)~,\qquad \partial_\alpha V_{\rm std}=F_{\rm std}~,
\end{equation}
with $V_{\rm std}$ continued past $\pi$-flux (figure~\ref{fig:qed-flow-overview}b). At $\pi$-flux the potential $\min(V_0,V_{N_f})$ of $L[\pi]$ and~$L[0]$ has a cusp (figure~\ref{fig:qed-flow-overview}a), because only there $\nu=0$ and the whole circle of lines~$L[\theta]$ opens up. 

A line that preserves $\mathsf{CT}$ or~$\mathsf{CR}$ has fixed~$k$, and the flow descends the potential~\eqref{eq:qed-Vk} toward~$\alpha_k$ from either side. The radial saddles confirm this: every saddle that preserves $\mathsf{CT}$ ends at the holonomy
\begin{equation}\label{eq:qed-flow-endpoint}
    \alpha_{\rm IR}=\begin{cases}0~, & k\le\frac{N_f}4~,\\[2pt] \alpha_k~, & \frac{N_f}4<k<\frac{3N_f}4~,\\[2pt] 1~, & k\ge\frac{3N_f}4~,\end{cases}
\end{equation}
independent of $\alpha_{\rm UV}$ (figure~\ref{fig:qed-flow-overview}b). The approach to the IR line is set by its leading irrelevant deformation:
\begin{itemize}
    \item {\it $\frac{N_f}4<k<\frac{3N_f}4$:} The holonomy approaches $\alpha_k$ as $(\lambda r)^{1-\hat\Delta}$, where $\hat\Delta$ is the lowest holonomy operator of~$L_k$, the first zero of its holonomy kernel (section~\ref{ssec:weyl}) above $\hat\Delta=1$. It grows from~$1$ as $\alpha_k\to0$ to $1.307$ at $\pi$-flux. At $\alpha_k=0.3$ it is $\hat\Delta=1.205$, in agreement with the computed flows.
    
    \item {\it $0<k\le\frac{N_f}4$:} The holonomy approaches zero only logarithmically, $da_\varphi/d\log r\propto-a_\varphi^3$. At $a_\varphi=0$ the alternate modes become $k$ zero modes decoupled from the bulk, and the holonomy is a marginally irrelevant coupling to them.
    
    \item {\it $k=0$:} The line flows to the trivial line, whose leading irrelevant deformation is the field strength~$f_{12}$ of dimension two, so that $a_\varphi\propto1/\lambda r$.
\end{itemize}
A line that breaks $\mathsf{CT}$ and $\mathsf{CR}$ can turn on the relevant bilinears of its alternate flavors, which switch them to the standard boundary condition. Each switch removes the level~$\frac12$ that the alternate mode induces relative to the standard one and leaves a Wilson line of charge~$\pm\frac12$ in its place, with the sign of the bilinear, as at $\pi$-flux, where it rotates~$\theta_i$ by~$\pm\pi$ in~\eqref{eq:qed-theta}. The total level stays an integer, so the flavors need not switch in pairs, and the dressed line flows to a Wilson line of integer charge, which vanishes for suitable signs.

\subsection{Conformal Lines at Large \texorpdfstring{$N_f$}{Nf}}\label{ssec:qed-conformal}\label{ssec:qed-gapped}

At $\pi$-flux, all current-free lines~\eqref{eq:qed-ampere} are saddles, and their defect entropy does not depend on~$W$ at leading order in $N_f$:
\begin{equation}\label{eq:qed-logg}
\log g=N_f\Big[\frac14\log2+\frac{7\zeta(3)}{8\pi^2}\Big]=0.279856\,N_f~,
\end{equation}
which is $2\pi V_k(\frac12)$ of~\eqref{eq:qed-Vk} for every~$k$. As a check, adding a scalar with regular boundary conditions, whose current is $\frac18(1-2\alpha)^2\tan\pi\alpha$, turns the currents~\eqref{eq:qed-CJ} into $\pm\frac14(1-2\alpha)\tan\pi\alpha$ and the bracket into $\frac12\log2$, in agreement with supersymmetric localization for a free chiral multiplet~\cite{Kapustin:2012iw,Drukker:2012sr,Hosomichi:2021gxe}. At leading order in $N_f$, there is a conformal manifold of lines with the same~$g$. Its stability depends on~$W$ only through the averages (appendix~\ref{app:dirac})
\begin{equation}\label{eq:qed-s}
s_1\equiv\frac1{N_f}\sum_{i=1}^{N_f}\sin\theta_i~,\qquad s_2\equiv\frac1{N_f}\sum_{i=1}^{N_f}\sin^2\theta_i~,\qquad s_1^2\le s_2\le1~.
\end{equation}

\begin{figure}[!tbp]
\centering
\includegraphics[width=\textwidth]{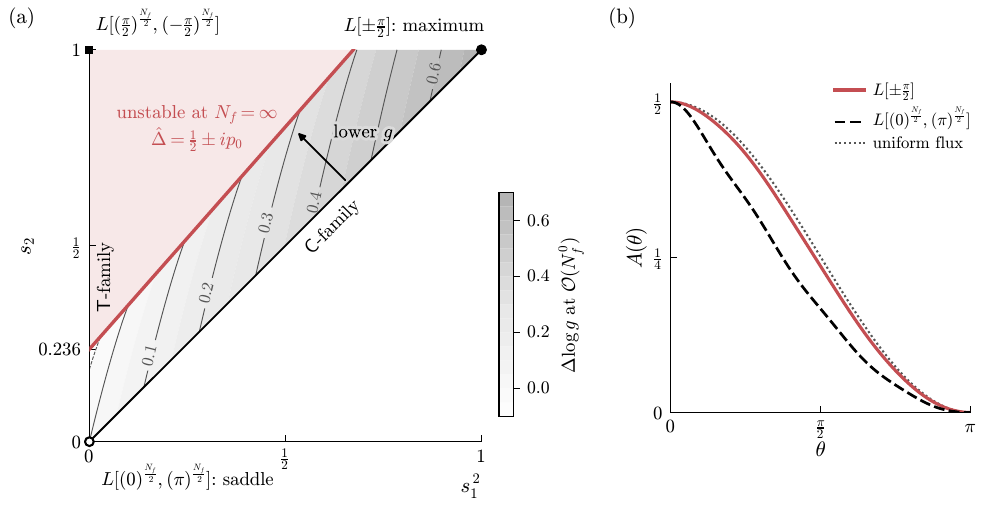}
\caption{(a)~Stability of the current-free lines at $\pi$-flux in the plane of the averages~\eqref{eq:qed-s}. Above the red line~\eqref{eq:qed-stable} the holonomy has a complex dimension and the lines are unstable. Below it the lines are stable and degenerate at leading order, and the shading shows how the photon determinant lifts this conformal manifold at $\mathcal{O}(N_f^0)$, as $\Delta\log g=2\pi\big[V_1-V_1(L[(0)^{N_f/2},(\pi)^{N_f/2}])\big]$; unprotected lines drift toward lower~$g$ at fixed $\det W$. The $\mathsf T$-family runs along the vertical axis, with $s_2=\sin^2\theta$, and is stable for $|\theta|<29.06^\circ$, while the $\mathsf C$-family along the diagonal is always stable. (b)~The gauge field $a^{(1)}=A(\theta)\,d\varphi$ on the sphere pierced once at $\theta=0$, for the lowest-dimension endpoints of the two corners $L[\pm\frac\pi2]$ and $L[(0)^{N_f/2},(\pi)^{N_f/2}]$, with $|q_\CM|=\frac12$; the dotted curve is a uniform flux. The flux of the endpoint of $L[\pm\frac\pi2]$ is close to uniform, while that of $L[(0)^{N_f/2},(\pi)^{N_f/2}]$ is drawn toward the puncture.}
\label{fig:qed-stability}
\end{figure}

Integrating out the electric potential at zero momentum around the circle gives the effective holonomy kernel
\begin{equation}\label{eq:qed-Keff}
K_{\rm eff}(p)=K_{\rm std}(p)-\frac{s_2}{\cosh\pi p}+\frac{s_1^2}{\pi^2\big(\frac14+p^2\big)\,K_{\mathcal E}(p)}
\end{equation}
on the fluctuations of dimension $\frac12+ip$. Here $K_{\rm std}$ is the kernel of the standard boundary condition and $K_{\mathcal E}$ that of the electric potential (appendix~\ref{app:dirac}). Each term has a simple interpretation and impact:
\begin{itemize}
    \item $K_{\rm std}>0$, with $K_{\rm std}(0)=0.23596$: the current of a standard flavor opposes a change of the flux.
    
    \item $-s_2/\cosh\pi p$: the holonomy mixes with the rotations of the phases~$\theta_i$, which change the current by $\partial_\theta\cos\theta_i=-\sin\theta_i$ and destabilize the flux.
    
    \item The last term: for $s_1\neq0$ the line breaks $\mathsf{CT}$, and a change of the holonomy induces electric charge, which costs energy.
\end{itemize}
The minimum over~$p$ is at $p=0$, which gives the stability criterion
\begin{equation}\label{eq:qed-stable}
s_2<0.23596+1.13491\,s_1^2~,\qquad 1.13491=\frac{4}{\pi^2K_{\mathcal E}(0)}~,
\end{equation}
shown in figure~\ref{fig:qed-stability}. 

The lines $L[\pm\frac\pi2]$ and $L[(0)^{N_f/2},(\pi)^{N_f/2}]$ are stable with positive kernels, while the $\mathsf T$-family has $s_1=0$ and $s_2=\sin^2\theta$, so by~\eqref{eq:qed-stable} it is stable only for $\sin^2\theta<0.23596$, that is $|\theta|<29.06^\circ$. Beyond this angle the holonomy fluctuation has growing complex dimension~\eqref{eq:methods-complex}.  Away from the diagonal $s_1^2=s_2$, the deformations of~$W$ that change the current are relevant holonomy operators, with dimensions between $\frac12$ at the stability line and~$1$ at the diagonal. They are odd under $\mathsf C_\pi$, $\mathsf T_\pi$ and~$\mathsf R_\pi$.

At $\mathcal{O}(N_f^0)$ the Gaussian integral over the photon contributes to the defect entropy,
\begin{equation}\label{eq:methods-logg1}
    \log g=2\pi N_f\,(V-V_0)+2\pi\,(V_1-V_{1,0})+\mathcal{O}(1/N_f)~,
\end{equation}
where $V_1$ is $\frac12\log\det K$ per unit area of~$H^2$ and $V_{1,0}$ its value on the trivial line (appendix~\ref{app:harmonic}). $V_1(s_1, s_2)$ lifts the conformal manifold (figure~\ref{fig:qed-stability}) and has no local minimum in the stable region. For $N_f=4,6,8$ its only critical points are the saddle point $L[(0)^{N_f/2},(\pi)^{N_f/2}]$ and the two maxima $L[\pm\frac\pi2]$, where $W$ is fixed by $\mathsf{CT}$ or by $SU(N_f)$. Along a flow, however, $\det W$ stays fixed, since it determines the level~\eqref{eq:qed-index}, and at fixed $\det W$ the stable members of the $\mathsf T$-family are critical points as well.

A conformal line is reached without tuning if symmetry forbids all its relevant deformations. Besides the current-changing operators, these are the flavor-adjoint deformations of~$W$, whose dimensions follow from the curvature of~$V_1$:
\begin{itemize}
    \item $L[\pm\frac\pi2]$: the adjoint of $SU(N_f)$ has dimension $1-2.61/N_f$, so these lines need $SU(N_f)$ and no other symmetry.

    \item $L[(0)^{N_f/2},(\pi)^{N_f/2}]$: the block adjoints have dimension $1-0.91/N_f$ and are forbidden by $S\big(U(\frac{N_f}2)\times U(\frac{N_f}2)\big)$, or by $\mathsf{CT}$, which allows only flavor rotations of~$W$. The remaining $\mathsf C$-family direction has dimension $1+2.90/N_f$.

    \item The $\mathsf T$-family with $|\theta|<29.06^\circ$: $\mathsf T_\pi$ or $\mathsf R_\pi$, together with $S\big(U(\frac{N_f}2)\times U(\frac{N_f}2)\big)$.

    \item $L[(\frac\pi2)^p,(-\frac\pi2)^q]$ with $|p-q|>0.8205\,N_f$: $\mathsf C_\pi$ together with $S\big(U(p)\times U(q)\big)$.
\end{itemize}
For $N_f=2$ mod~4 the lines $L[\pm\frac\pi2]$ break $\mathsf{C}_{\pi}$, are not protected further by an anomaly and thus may be screened trivially.

With the Wilson line that cancels the level~\eqref{eq:qed-index}, every $\pi$-flux line is genuine and ends on \textit{half-monopoles}, operators with magnetic charge $q_\CM\in\Z+\frac12$. On the once-pierced sphere Gauss's law is met by filling single-particle levels, $\frac{N_f}4$ of them for $L[\pm\frac\pi2]$. The Wilson line changes this number by an amount of $\mathcal{O}(1)$, which does not enter at leading order, where~\eqref{eq:methods-Dend} gives
\begin{equation}\label{eq:qed-Dend}
\begin{array}{l|l}
\text{line} & \Delta_{\rm end}/N_f\\ \hline
L[\pm\frac\pi2] & 0.1345(1)\\
\mathsf C\text{-family},\ \theta=70^\circ,\,45^\circ,\,20^\circ & 0.1158(2),\ 0.0981(1),\ 0.0876(3)\\
L[(0)^{N_f/2},(\pi)^{N_f/2}] & 0.0849(4)\\
\mathsf T\text{-family},\ \theta=10^\circ,\,15^\circ,\,25^\circ & 0.084,\ 0.083,\ 0.079
\end{array}
\end{equation}
At $\mathcal{O}(N_f^0)$ the photon determinant at the leading filling adds $-0.186(9)$ for $L[\pm\frac\pi2]$ and $-0.027(2)$ for $L[(0)^{N_f/2},(\pi)^{N_f/2}]$ (appendix~\ref{app:sphere}). The endpoints of the $\mathsf T$-family become lighter toward the instability at $29.06^\circ$; their values still decrease as the saddle is resolved further and are upper bounds at fixed cutoff. As a check, the same method gives $0.2651\,N_f$ and $0.6732\,N_f$ for the monopole operators of flux one and two~\cite{Pufu:2013vpa,Dumitrescu:2026vre}. All these endpoints are lighter than the lightest monopole operator. Figure~\ref{fig:qed-stability}b shows the gauge field of the endpoints of $L[\pm\frac\pi2]$ and $L[(0)^{N_f/2},(\pi)^{N_f/2}]$.

Moving to general holonomies, the previously discussed zeros~\eqref{eq:qed-alphak} with $\frac{N_f}4<k<\frac{3N_f}4$ correspond to conformal lines~$L_k$, where screening and antiscreening cancel. Then $L_{N_f/2}=L[(0)^{N_f/2},(\pi)^{N_f/2}]$. The line $L_k$ sits at the minimum of the potential~\eqref{eq:qed-Vk}, and its defect entropy is $\log g=2\pi V_k(\alpha_k)$. The lower end has a simple interpretation: as $\alpha_k\to0$ the alternate modes have dimension $\frac12-\nu=\alpha_k\to0$, and they become $\frac{N_f}4$ zero modes decoupled from the bulk, each of which contributes $\log2$. The lines~$L_k$ are stable, since the lowest eigenvalue of their holonomy kernel (section~\ref{ssec:weyl}) stays positive. Their relevant deformations are:
\begin{itemize}
    \item {\it Bilinears of the alternate modes,} of dimension $1-2\nu=2\alpha_k$ for $\alpha_k<\frac12$. They are odd under $\mathsf{CT}$ and~$\mathsf{CR}$ and drive the flows of section~\ref{ssec:qed-flows}, which lower~$g$.
    \item {\it The quartic coupling of the alternate modes,} of dimension $2-4\nu=4\alpha_k$ for $\alpha_k<\frac12$, which preserves all symmetries of~$L_k$ and is relevant for $\alpha_k<\frac14$.
\end{itemize}
At $\mathcal{O}(1/N_f)$ the lines $L_k$ with even~$k$, $\frac14<\alpha_k<\frac12$, and their $\mathsf C_\pi$ images persist, since they are protected by $S\big(U(k)\times U(N_f-k)\big)$ together with $\mathsf{CT}$ or~$\mathsf{CR}$. The first example is $N_f=10$ and $k=4$, at $\alpha_k=0.3$. Unlike the $\pi$-flux lines, they carry no anomaly, so at small~$N_f$ nothing prevents them from flowing to the trivial line. The endpoints of~$L_k$ carry $q_\CM\in\alpha_k+\Z$. For $q_\CM=\alpha_k$ each alternate flavor has one zero mode on the once-pierced sphere, Gauss's law fills half of them (for even~$k$), and no electric field is needed. The endpoint dimension rises from $0.0365\,N_f$ at $\alpha_k=\frac14$ through $0.0449\,N_f$ at $\alpha_k=0.3$ to $0.0849\,N_f$ at $\pi$-flux.

We now discuss what happens to the $\pi$-flux lines as we deform to a gapped phase. The flavor-singlet mass gaps the fermions and leaves $U(1)_k$ with $k=\pm\frac{N_f}2$. It preserves $\mathsf{C}$ and breaks the other discrete symmetries. For even~$k$, by Gauss's law an unscreened $\pi$-flux in $U(1)_k$ carries the gauge charge~$\frac k2$, and $\mathsf C$ maps it to the anyon of charge~$-\frac k2$, which differs from it only by $e^{-i\oint_\gamma A^{(1)}_\CM}$ in the IR, as the anomaly requires. Lines that break $\mathsf C_\pi$ carry no anomaly. For a mass small compared with~$1/r_s$ they screen before the fermions decouple, so $L[\pi]$ flows to the trivial line and $L[0]$ to $e^{i\oint_\gamma A^{(1)}_\CM}$. The $\mathsf C_\pi$-invariant lines flow as follows:
\begin{itemize}
    \item {\it $N_f=0$ mod 4:} $L[\pm\frac\pi2]$ and $L[(0)^{N_f/2},(\pi)^{N_f/2}]$ flow to the anyon of charge~$\frac{N_f}4$, with topological spin $\pm\frac{N_f}{16}$.

    \item {\it $N_f=2$ mod 4:} Since $k$ is odd, no single anyon matches the anomaly, and the lines flow to a pair of anyons exchanged by~$\mathsf C_\pi$, such as those of charges $\frac{k\mp1}2$. At $N_f=2$, where $U(1)_{\pm1}$ is invertible, this pair is TQM$_2$, as for $L[\frac\pi2,-\frac\pi2]$. The flavor-symmetric lines break $\mathsf C_\pi$ and flow at $N_f=2$ to the trivial line.
\end{itemize}

\subsection{Small \texorpdfstring{$N_f$}{Nf}}\label{ssec:qed-small}

So far we focused on large~$N_f$. At $N_f=2$, QED$_3$ is expected to break $U(2)$ to~$U(1)$ spontaneously due to monopole condensation~\cite{Dumitrescu:2024jko,Chester:2024sym}. The Goldstone bosons are $\vec n\in\mathbb{CP}^1$, with $\CM^i\propto\zeta^i(\vec n)\,e^{i\tilde\phi}$ and $\zeta^\dagger\vec\sigma\,\zeta=\vec n$, and the dual photon $\tilde\phi\sim\tilde\phi+2\pi$, which is shifted by~$U(1)_\CM$. The $\pi$-flux lines $L[\theta,\theta+\pi]$ preserve $\mathsf T_\pi$ and $\mathsf R_\pi$ up to an $SU(2)$ rotation and carry the defect anomaly~\eqref{eq:uv-pi-cnumber}. They flow to the $\pi$-flux line $\exp\big(\frac i2\oint_\gamma d\tilde\phi\big)$ of the free Maxwell theory of~$\tilde\phi$~\eqref{eq:uv-solenoid} at fixed~$\vec n$, whose endpoints $e^{\pm\frac i2\tilde\phi}$ carry $q_\CM=\pm\frac12$. Since $U(1)_\CM$ is spontaneously broken, the Goldstone boson matches the anomaly, with nothing localized on~$\gamma$. In the weakly coupled model of~\cite{Dumitrescu:2024jko} the line also induces a potential $h\,(1-n_3)$ on~$\gamma$, which pins $\vec n$ to $(0,0,1)$. It is quadratic in the Goldstone bosons of~$\vec n$ and therefore marginally irrelevant, so the pinning dies off logarithmically. Other lines flow to $\exp\big(i\alpha_{\rm IR}\oint_\gamma d\tilde\phi\big)$ with a non-universal~$\alpha_{\rm IR}$, which can vanish.

\section{Gross-Neveu-QED\texorpdfstring{$_3$}{3}}\label{sec:qedgn}

GNQED$_3$ is QED$_3$ with a real scalar~$\sigma$ that couples to the flavor-singlet mass~\cite{Gross:1974jv}. It describes the transition from QED$_3$ to the phases in which $\sigma$ condenses and breaks time reversal~\cite{Janssen:2017eeu}. At $N_f=2$ it is proposed to be dual to the $\mathbb{CP}^1$ model of the deconfined critical point, with an emergent $SO(5)$ under which $\sigma$ and the unit monopole operators form a vector~\cite{Nahum:2015vka,Wang:2017txt}. The new feature of its vortex lines is a condensate of~$\sigma$, $\sigma=\Sigma/r$ near the line, which the singular modes source or which grows spontaneously. It destabilizes every $\pi$-flux line without one, while $L[\pm\frac\pi2]$ with their condensate pass our stability checks. We discuss only the lines at $\pi$-flux. Lines with other holonomies carry no defect anomaly, but their IR fate is open.

\subsection{The Theory and Its Vortex Lines}\label{ssec:qedgn-theory}

GNQED$_3$ contains $N_f=2N$ two-component Dirac fermions~$\psi_i$ of charge one, a real scalar~$\sigma$, and the dynamical gauge field~$a^{(1)}$, with the Euclidean Lagrangian
\begin{equation}\label{eq:qedgn-L}
\mathscr L=\frac{N_f}{4\lambda}\,f_{\mu\nu}f_{\mu\nu}+\sum_{i=1}^{N_f}i\bar\psi_i\big(\gamma^\mu D_\mu+\sigma\big)\psi_i+\frac{N_f}{2y^2}\Big(\partial_\mu\sigma\,\partial_\mu\sigma+m_\sigma^2\,\sigma^2+\frac{\lambda_4}{y^2}\,\sigma^4\Big)~.
\end{equation}
The couplings $y^2$ and~$\lambda_4$ have the dimension of mass and are held fixed as $N_f\to\infty$, so the kinetic and potential terms of~$\sigma$ are subleading at $r\gg1/y^2,\,\lambda_4/y^4$ (section~\ref{ssec:effective-action}). The mass~$m_\sigma^2$ is tuned to its critical value~$m_c^2$. This is the only tuning, since the symmetries below forbid every fermion mass and every odd power of~$\sigma$.

\subsubsection{Symmetries, Anomalies and Phases}\label{sssec:qedgn-symmetries}

The internal symmetry~\eqref{eq:qed-symmetry} and the monopole operators are those of QED$_3$ (section~\ref{sssec:qed-symmetries}). The dimensions of the monopole operators at large~$N_f$ were computed in~\cite{Dupuis:2021flq}. The scalar transforms as the flavor-singlet mass~\eqref{eq:qed-mass-action},
\begin{equation}\label{eq:qedgn-CTR}
\begin{alignedat}{2}
    \mathsf C&:\quad & \sigma(\tau,x_1,x_2)&\mapsto\sigma(\tau,x_1,x_2)~,\\
    \mathsf T&:\quad & \sigma(\tau,x_1,x_2)&\mapsto-\sigma(-\tau,x_1,x_2)~,\\
    \mathsf R&:\quad & \sigma(\tau,x_1,x_2)&\mapsto-\sigma(\tau,-x_1,x_2)~,
\end{alignedat}
\end{equation}
so $\mathsf{CT}$ and~$\mathsf{CR}$ reverse it as well. Since $\sigma$ is a flavor singlet and its coupling preserves all symmetries, the theory has the 't~Hooft anomalies of QED$_3$ (section~\ref{sssec:qed-symmetries}).

At large~$N_f$ the phase diagram has a single parameter,
\begin{equation}\label{eq:qedgn-phases}
\text{QED}_3\ \xleftarrow{\ m_\sigma^2>m_c^2\ }\ \text{GNQED}_3\ \xrightarrow{\ m_\sigma^2<m_c^2\ }\ U(1)_{N_f/2}\ \text{or}\ U(1)_{-N_f/2}~.
\end{equation}
For $m_\sigma^2>m_c^2$ the scalar is gapped, and at long distances the theory is QED$_3$ with $N_f$ flavors (section~\ref{sec:qed}). For $m_\sigma^2<m_c^2$ the scalar condenses and breaks $\mathsf T$, $\mathsf R$, $\mathsf{CT}$ and~$\mathsf{CR}$ spontaneously. Its expectation value is a flavor-singlet mass, which gaps the fermions and leaves the topological theory $U(1)_{N_f/2}$ or $U(1)_{-N_f/2}$, depending on the sign of~$\langle\sigma\rangle$.

\subsubsection{Vortex Lines in the UV}\label{ssec:qedgn-lines}

A vortex line of GNQED$_3$ has the data of QED$_3$ (section~\ref{sssec:qed-lines}), together with the couplings $h\int_\gamma d\tau\,\sigma$, of dimension~$\frac12$, and $\int_\gamma d\tau\,\sigma^2$, which is marginal. The scalar sees no holonomy, and its only scale-invariant boundary condition is the regular one. At the critical point $\sigma$ has dimension one, so $h$ becomes marginal at $N_f=\infty$ and $\int_\gamma d\tau\,\sigma^2$ irrelevant.

The symmetries act on~$h$ as on~$\sigma$~\eqref{eq:qedgn-CTR}. By~\eqref{eq:qed-onepoint}, the singular modes give the flavor-singlet condensate
\begin{equation}\label{eq:qedgn-source}
4\pi^2r^2\,\langle i\bar\psi\psi\rangle=\sum_{i=1}^{N_f}\sin\theta_i=N_fs_1
\end{equation}
near the tube, with $s_1$ of~\eqref{eq:qed-s}. A line with $s_1\neq0$ therefore sources~$\sigma$ even at $h=0$, while every line that preserves $\mathsf{CT}$, $\mathsf{CR}$, $\mathsf T_\pi$ or~$\mathsf R_\pi$ has $s_1=0$. Since $\sigma$ is even under~$\mathsf C$, neither~$h$ nor the condensate breaks~$\mathsf C_\pi$, so the $\pi$-flux lines that preserve~$\mathsf C_\pi$ carry the defect anomaly~\eqref{eq:uv-pi-cnumber} and the level~$\kappa_a$ of QED$_3$. Among the lines of section~\ref{sssec:qed-lines}, $L[\pi]$ and the current-free lines with $\sum_ie^{i\theta_i}=0$, such as $L[(0)^{N_f/2},(\pi)^{N_f/2}]$ and $L[(\frac\pi2)^{N_f/2},(-\frac\pi2)^{N_f/2}]$, have no condensate, while $L[\pm\frac\pi2]$, which preserve~$\mathsf C_\pi$ for $4\mid N_f$ and are exchanged by~$\mathsf T_\pi$, have the largest, $s_1=\pm1$.

\subsection{Flows from the UV}\label{ssec:qedgn-flows}

\begin{figure}[!tbp]
\centering
\includegraphics[width=\textwidth]{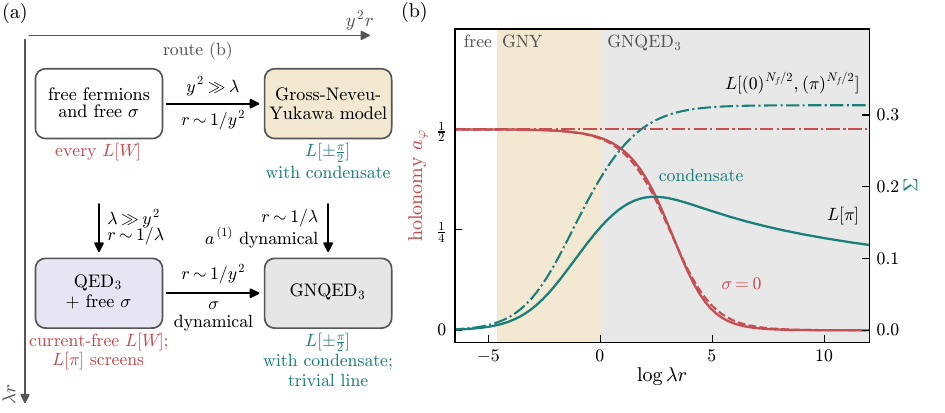}
\caption{Flows of the $\pi$-flux lines of GNQED$_3$ at leading order in $1/N_f$. (a)~The regimes of the bulk and the conformal lines that survive in each. (b)~The holonomy (red) and the condensate (teal) of $L[\pi]$ for $\lambda/y^2=10^{-2}$, which screens, and of $L[(0)^{N_f/2},(\pi)^{N_f/2}]$ (dash-dotted), which keeps its holonomy and ends on $L[\pm\frac\pi2]$ with its condensate (one sign shown); dashed, $L[\pi]$ with $\sigma=0$, which it follows for $\lambda\gtrsim y^2$.}
\label{fig:qedgn-flows}
\end{figure}

GNQED$_3$ has three scales, $1/\lambda$, $1/y^2$ and~$\lambda_4/y^4$. On the radial ansatz~\eqref{eq:methods-radial}, with $\sigma=\Sigma(r)/r$, we have to fulfill the gap equation~\eqref{eq:methods-ampere}:
\begin{equation}\label{eq:qedgn-gap}
\frac{2\pi}{y^2r}\Big[\big((r\partial_r)^2-2r\partial_r+1\big)\Sigma(r)-\frac{2\lambda_4}{y^2}\,\Sigma(r)^3\Big]=G[r]~,
\end{equation}
on top of Amp\`ere's law. Here $G$ includes the counterterm $2\pi r m_c^2\Sigma/y^2$. Near the tube $G=s_1/(2\pi)$ by~\eqref{eq:qedgn-source}, so a line with $s_1\neq0$ sources a condensate of~$\sigma$ without any tuning. If a symmetry forbids the source, $\Sigma\equiv0$ solves~\eqref{eq:qedgn-gap} at every radius, but it can be unstable. A line defined at a tube of radius $\epsilon\ll1/\lambda,1/y^2$ passes through the regimes of figure~\ref{fig:qedgn-flows}a, depending on~$\lambda/y^2$:
\begin{itemize}
    \item {\it $y^2\gg\lambda$, the Gross-Neveu-Yukawa model:} For $1/y^2\ll r\ll1/\lambda$ the bulk is close to the Gross-Neveu-Yukawa fixed point~\cite{Zinn-Justin:1991ksq,Hasenfratz:1991it} with a weakly coupled gauge field. The holonomy is frozen and the line is a monodromy defect. $\Sigma$ grows to a solution of its gap equation at $r\sim1/y^2$, or at $r\sim\lambda_4/y^4$ for a large quartic coupling.

    \item {\it $\lambda\gg y^2$, QED$_3$:} For $1/\lambda\ll r\ll1/y^2$ the bulk is close to QED$_3$, and $\sigma$ is a free field whose source is suppressed by~$y^2r$. Lines with a current screen as in section~\ref{ssec:qed-flows}, and $\sigma$ turns on only at $r\sim1/y^2$.
\end{itemize}

We follow the $\pi$-flux lines at leading order in $1/N_f$ by solving Amp\`ere's law and the gap equation~\eqref{eq:qedgn-gap}. We give four examples:
\begin{itemize}
    \item {\it $L[\pm\frac\pi2]$ ($s_1=\pm1$)}: A condensate forms at the Yukawa scale and settles at its conformal value~\eqref{eq:qedgn-cloud}. Since the boundary condition preserves~$\mathsf C_\pi$, the holonomy stays~$\frac12$ and the gauge coupling drops out of the flow.

    \item {\it Lines destabilized by~$\sigma$,} such as $L[(0)^{N_f/2},(\pi)^{N_f/2}]$, which are stable in QED$_3$: The line has no initial condensate and stays at holonomy~$\frac12$. Around the Yukawa scale a condensate of either sign grows and the boundary condition seen at the scale~$r$ rotates to $\theta_i=\pm\frac\pi2$ for every flavor. The line ends on $L[\frac\pi2]$ or $L[-\frac\pi2]$ with its condensate (figure~\ref{fig:qedgn-conformal}). Spontaneous breaking of~$\mathsf T_\pi$ and~$\mathsf R_\pi$ gives the direct sum of these two lines. Since $\mathsf C_\pi$ pairs the phases as $\theta_i$ and $\pi-\theta_i$, the two halves rotate in opposite directions, so the level~\eqref{eq:qed-index} does not change and no charge is induced. 

    \item {\it Lines destabilized by the holonomy,} such as $L[(\frac\pi2)^{N_f/2},(-\frac\pi2)^{N_f/2}]$: These lines keep $\Sigma\equiv0$, since their screening flows preserve~$\mathsf{CT}$, and are screened as in QED$_3$.

    \item {\it $L[\pi]$ and~$L[0]$:} Since $L[\pi]$ has $s_1=0$, we expect it to screen to the trivial line as in QED$_3$. However, close to $\alpha=\frac{1}{2}$, $\sigma$ has an instability, and for $\lambda\ll y^2$ a condensate of either sign develops during screening and breaks~$\mathsf{CT}$ spontaneously (figure~\ref{fig:qedgn-flows}b). Beyond the screening radius the condensate decays slowly and we expect it to vanish at $N_f=\infty$, where the coupling~$h$ of the trivial line is marginally irrelevant, and the line to end on the pinning-field line~\eqref{eq:qedgn-pinned} at $\mathcal{O}(1/N_f)$. For $\lambda\gtrsim y^2$, in contrast, the line screens with $\Sigma\equiv0$. 
\end{itemize}
These flows can reach trivial or interacting conformal lines and their direct sums, including TQM$_2$. Every stable conformal $\pi$-flux line carries a $\sigma$ condensate (section~\ref{ssec:qedgn-conformal}).

\subsection{Conformal Lines at Large \texorpdfstring{$N_f$}{Nf}}\label{ssec:qedgn-conformal}\label{ssec:qedgn-gapped}\label{ssec:qedgn-endpoints}

\begin{figure}[!tbp]
\centering
\includegraphics[width=\textwidth]{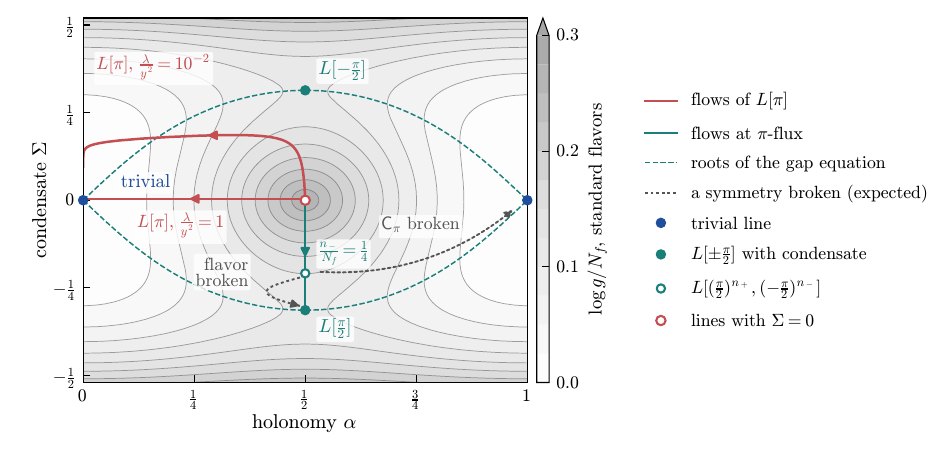}
\caption{Conformal lines of GNQED$_3$ at leading order in $1/N_f$, in the plane of the holonomy and the condensate. The shading is the defect entropy of the lines with only standard flavors. The solid curves are radial flows of section~\ref{ssec:qedgn-flows}: at $\pi$-flux, $L[(0)^{N_f/2},(\pi)^{N_f/2}]$ and $L[(\frac\pi2)^{n_+},(-\frac\pi2)^{n_-}]$ flow along $\alpha=\frac12$ to their roots~$\Sigma_*$. The dotted arrows are the flows we expect for a line with alternate flavors when its flavor symmetry or~$\mathsf C_\pi$ is broken.}
\label{fig:qedgn-conformal}
\end{figure}

The conformal lines are the critical points~\eqref{eq:methods-conformal} of the potential~$V$ of the holonomy~$\alpha$ and the condensate~$\Sigma$ in~\eqref{eq:methods-ansatz}. Away from $(\alpha,\Sigma)=(\frac12,0)$ the singular mode of each flavor has $\nu=|\frac12-\alpha+i\Sigma|>0$ by~\eqref{eq:methods-nu}, so the boundary conditions~\eqref{eq:uv-W} reduce to standard and alternate ones, and for given numbers of standard and alternate flavors $V$ is a function of $\alpha$ and~$\Sigma$ alone (figure~\ref{fig:qedgn-conformal}). At $(\frac12,0)$ the boundary conditions~$W$ are the moduli of the current-free lines of QED$_3$, and a condensate lifts them at linear order. By~\eqref{eq:qedgn-source},
\begin{equation}\label{eq:qedgn-cone}
\log g=N_f\Big[0.2799+s_1\,\Sigma+\mathcal{O}(\Sigma^2)\Big]
\end{equation}
at $\pi$-flux, so every line with $s_1\neq0$ lowers its defect entropy by growing a condensate (figure~\ref{fig:qedgn-conformal}). There are two types of saddle points at $\pi$-flux:
\begin{itemize}
    \item $(\alpha=\frac{1}{2}, \Sigma=0)$: The gap equation requires $s_1=0$ and Amp\`ere's law requires~\eqref{eq:qed-ampere}, so
    \begin{equation}\label{eq:qedgn-nocloud}
    \sum_{i=1}^{N_f}e^{i\theta_i}=0~.
    \end{equation}

    \item $(\alpha=\frac{1}{2}, \Sigma\neq0)$: For the lines $L[(\frac\pi2)^{n_+},(-\frac\pi2)^{n_-}]$ with $n_+\ne n_-$, the gap equation has one root~$\Sigma_*$. The flavors are standard for $\theta_i\Sigma<0$ and alternate otherwise. These boundary conditions preserve~$\mathsf C_\pi$, but the condensate breaks~$\mathsf{CT}$. The lines with only standard flavors have the smallest defect entropy:
    \begin{equation}\label{eq:qedgn-cloud}
    \Sigma_*=\mp0.3136\quad\text{on}\quad L[\pm\tfrac\pi2]~,\qquad \log g=0.1022\,N_f+\mathcal{O}(N_f^0)~. 
    \end{equation}
\end{itemize}

On lines without a condensate, the holonomy and~$\sigma$ mix, and the kernel on fluctuations of dimension $\frac12+ip$ is the matrix
\begin{equation}\label{eq:qedgn-K}
K(p)=\begin{pmatrix}K_{\rm std}(p)&0\\0&K_\sigma(p)\end{pmatrix}-\frac{1}{\cosh\pi p}\begin{pmatrix}s_2&s_{12}\\ s_{12}&1-s_2\end{pmatrix}~,\qquad s_{12}\equiv\frac1{N_f}\sum_{i=1}^{N_f}\sin\theta_i\cos\theta_i~,
\end{equation}
where $K_{\rm std}$ is the holonomy kernel of~\eqref{eq:qed-Keff} and $K_\sigma$ is the kernel of~$\sigma$ for $\theta=\pm\frac\pi2$ (appendix~\ref{app:dirac}), both normalized as $2\pi$ times the polarization of one flavor. At $p=0$ the diagonal entries add up to $K_{\rm std}(0)+K_\sigma(0)-1<0$, so every line~\eqref{eq:qedgn-nocloud} is unstable: $L[(0)^{N_f/2},(\pi)^{N_f/2}]$ through~$\sigma$, with the complex dimension $\frac12\pm0.41\,i$, and $L[(\frac\pi2)^{N_f/2},(-\frac\pi2)^{N_f/2}]$ through the holonomy, as in QED$_3$. These instabilities drive the flows of section~\ref{ssec:qedgn-flows}.

On lines with a condensate and only standard flavors the holonomy is at a maximum of~$V$ (figure~\ref{fig:qedgn-conformal}), but since the condensate breaks~$\mathsf{CT}$, a change of the holonomy induces charge, and Gauss's law stabilizes it, as the last term of~\eqref{eq:qed-Keff} does for $L[\pm\frac\pi2]$ in QED$_3$. The standard singular modes have dimension $\frac12+|\Sigma_*|$, such that the flavor-adjoint deformations of~$W$, which are marginal at leading order in QED$_3$, become irrelevant, and we find no instability in the sectors tested. The lines with alternate flavors are unstable through the holonomy unless $\min(n_+,n_-)/N_f<0.023$, and even then they are stable only if $\mathsf C_\pi$ and their flavor symmetry $S\big(U(n_+)\times U(n_-)\big)$ are imposed. Breaking either symmetry starts a flow (figure~\ref{fig:qedgn-conformal}):
\begin{itemize}
    \item {\it Breaking~$\mathsf C_\pi$:} A $\mathsf C_\pi$-odd deformation of the holonomy is relevant and moves the line off $\pi$-flux, where we expect it to screen to the trivial line.
    \item {\it Breaking the flavor symmetry:} The flavor-adjoint bilinears of the alternate flavors, of dimension $1-2|\Sigma_*|$, are relevant and turn alternate flavors into standard ones, so the line flows to $L[\pm\frac\pi2]$ and lowers~$\log g$.
\end{itemize}

The screened lines end on the trivial line, whose coupling~$h$ generates $\sigma=\Sigma/r$. At $N_f=\infty$ the defect entropy is $\log g=\frac{\pi^2\log2}{2}N_f\Sigma^4$, which is smallest at $\Sigma=0$, so $h$ is marginally irrelevant. At $\mathcal{O}(1/N_f)$, $\sigma$ has the dimension $\Delta_\sigma=1-48/(\pi^2N_f)$~\cite{Boyack:2018zfx,Benvenuti:2018cwd}, and conformal perturbation theory in~$h$ adds $-\frac{\pi^2}{4}(1-\Delta_\sigma)N_f\Sigma^2=-12\,\Sigma^2$. The coupling is then weakly relevant, and the line flows to the pinning-field line~\cite{Assaad:2013xua,ParisenToldin:2016szc,Cuomo:2021kfm}
\begin{equation}\label{eq:qedgn-pinned}
\Sigma_*^2=\frac{1-\Delta_\sigma}{4\log2}=\frac{12}{\pi^2\log2\,N_f}~,\qquad \log g_*=-\frac{\pi^2(1-\Delta_\sigma)^2N_f}{32\log2}=-\frac{72}{\pi^2\log2\,N_f}\approx-\frac{10.5}{N_f}~.
\end{equation}
In the Gross-Neveu model, where $\Delta_\sigma=1-16/(3\pi^2N_f)$, the same formula gives its pinning-field fixed point~\cite{Giombi:2022vnz}. The photon corrects the quartic coefficient only at $\mathcal{O}(1/N_f)$, which changes $\log g_*$ at $\mathcal{O}(1/N_f^2)$.

At large~$N_f$ the stable conformal lines of GNQED$_3$ are therefore the trivial line, pinned by~$h$ at $\mathcal{O}(1/N_f)$~\eqref{eq:qedgn-pinned}, and at $\pi$-flux the pair $L[\pm\frac\pi2]$ with their condensate, together with lines with $\min(n_+,n_-)/N_f<0.023$ if their symmetries are imposed.

As in QED$_3$, the lines $L[\pm\frac\pi2]$ with their condensate end on half-monopoles, with the same dressing. Through $\mathcal{O}(N_f^0)$ we find (appendix~\ref{app:sphere})
\begin{equation}\label{eq:qedgn-Dend}
\Delta_{\rm end}=0.1789\,N_f+0.44(3)+\mathcal{O}(1/N_f)~,
\end{equation}
at large~$N_f$ above the value~\eqref{eq:qed-Dend} in QED$_3$ and below the unit monopole operator, whose dimension at leading order, $0.2651\,N_f$, is that of QED$_3$~\cite{Dupuis:2021flq}. The defect operators of $L[\pm\frac\pi2]$ that change the magnetic charge by one and two units (section~\ref{ssec:sphere}) have $\hat\Delta=0.420\,N_f$ and $0.621\,N_f$.

We now discuss what happens to these lines as we deform away from the critical point, by $m_\sigma^2-m_c^2$. The lines $L[\pm\frac\pi2]$ with their condensate flow as follows:
\begin{itemize}
    \item {\it $m_\sigma^2>m_c^2$:} The scalar is gapped and the bulk flows to QED$_3$. The singular modes still source~$\sigma$, but beyond $r\sim y^2/(m_\sigma^2-m_c^2)$ the mass term balances the source in~\eqref{eq:qedgn-gap}, and the condensate decays as
    \begin{equation}\label{eq:qedgn-cloud-decay}
    \Sigma(r)\simeq\mp\frac{y^2}{4\pi^2\,(m_\sigma^2-m_c^2)\,r}~.
    \end{equation}
    The boundary condition stays at $\theta=\pm\frac\pi2$ and the holonomy at~$\frac12$, so the line becomes the line $L[\pm\frac\pi2]$ of QED$_3$ (section~\ref{ssec:qed-conformal}).

    \item {\it $m_\sigma^2<m_c^2$:} The scalar condenses, $\langle\sigma\rangle$ gaps the fermions, and the bulk flows to $U(1)_{N_f/2}$ or $U(1)_{-N_f/2}$. For $4\mid N_f$ the line flows to the same anyon as in QED$_3$ (section~\ref{ssec:qed-gapped}).
\end{itemize}
We expect the lines that end on TQM$_2$ or on the trivial line at the critical point to flow as in QED$_3$.

\section{Higgs-Yukawa-QED\texorpdfstring{$_3$}{3}}\label{sec:hyqed}

HYQED$_3$ is QED$_3$ with $N_f=2N$ flavors coupled to a Higgs field~$\Phi$ of gauge charge two. At~$\alpha = \frac12$, $\Phi$ can wind once around the line at no cost and the configuration resembles the minimal vortex in the Higgs phase. We focus on the $\pi$-flux lines and find stable conformal lines, including two new lines $L_e$ and~$L_m$ around which $\Phi$ winds once. Their endpoints carry the same fractional charges under the global symmetry as the anyons $e$ and~$m$ of the $\Z_2$ gauge theory, so we expect the lines to become these anyons when~$\Phi$ condenses.

\subsection{The Theory and Its Vortex Lines}\label{ssec:hyqed-theory}

HYQED$_3$ contains $2N$ two-component Dirac fermions~$\psi_i$ of charge one, a complex scalar~$\Phi$ of charge two, and the dynamical gauge field~$a^{(1)}$, with the Euclidean Lagrangian~\cite{Boyack:2018urb,Dumitrescu:2026vre}
\begin{equation}\label{eq:hyqed-L}
\begin{split}
\mathscr L={}&\frac{N}{2\lambda}\,f_{\mu\nu}f_{\mu\nu}+\sum_{i=1}^{2N}i\bar\psi_i\gamma^\mu D_\mu\psi_i+\frac{N}{y^2}\Big(|D_\mu\Phi|^2+m_\Phi^2|\Phi|^2+\frac{\lambda_4}{y^2}\,|\Phi|^4\Big)\\
&+\frac12\Big(\Phi^*\,Y_{ij}\,\psi_i^TC\psi_j+\Phi\,Y_{ij}\,\bar\psi_iC\bar\psi_j^T\Big)~,
\end{split}
\end{equation}
where $C=\gamma^2$ is the charge-conjugation matrix (appendix~\ref{app:conventions}), and the symmetric matrix $Y=\sigma_x\otimes\mathbf 1_N$ pairs $\psi_j$ with $\psi_{N+j}$ for $j=1,\ldots,N$. The couplings $y^2$ and~$\lambda_4$ have mass dimension one and are held fixed as $N\to\infty$, such that the kinetic and potential terms of~$\Phi$ are subleading at $r\gg1/y^2,\,\lambda_4/y^4$.\footnote{This is the Lagrangian~(10.1) of~\cite{Dumitrescu:2026vre}, written in terms of $\Phi=y\phi/\sqrt N$, where $\phi$ is their canonically normalized Higgs field; their 't~Hooft coupling is $e^2N=\lambda/2$. The phase of~$\Phi$ relative to~$\phi$ is a convention: a rephasing of $\Phi$ alone absorbs the phase by which their Yukawa term, written with their gamma matrices, differs from ours. In this normalization $\Phi$ is the pairing mass: for constant~$\Phi$ each pair $(\psi_j,\psi_{N+j})$ has the spectrum $p^2+|\Phi|^2$.%
}

\subsubsection{Symmetries, Anomalies and Phases}\label{sssec:hyqed-symmetries}

The Yukawa coupling preserves the flavor rotations $U$ with $U^TYU=Y$, which form $O(2N)$. The maximal torus of $SO(2N)$ is $U(1)_1\times\cdots\times U(1)_N$, where $U(1)_j$ rotates $\psi_j$ and $\psi_{N+j}$ with the charges $q_j=+1$ and~$-1$. The other component of $O(2N)$ contains the duality~$\mathsf D$, which exchanges $\psi_1$ and~$\psi_{N+1}$ and reverses~$q_1$. Part of the flavor group acts as a gauge rotation, which restricts the charges of local operators:
\begin{itemize}
    \item {\it Gauge rotation by~$\pi$:} Since $\Phi$ has charge two, the gauge rotation by~$\pi$ acts as the flavor rotation by~$\pi$ in all $N$ planes,
\begin{equation}\label{eq:hyqed-gaugepi}
e^{i\pi q_a}=e^{i\pi(q_1+\cdots+q_N)}:\qquad\psi_i\mapsto-\psi_i~,\qquad\Phi\mapsto\Phi~,
\end{equation}
where $q_a$ is the gauge charge.
    \item {\it Monopole sectors:} In a sector of magnetic charge~$q_\CM$, with its $2N|q_\CM|$ fermion zero modes, Gauss's law restricts local operators to
\begin{equation}\label{eq:hyqed-selection}
q_1+\cdots+q_N=Nq_\CM\mod2~.
\end{equation}
\end{itemize}
The faithful internal symmetry is therefore $\big(U(1)_\CM\times O(2N)\big)/\Z_2$, where $\Z_2$ is generated by $e^{i\pi(Nq_\CM+q_1+\cdots+q_N)}$, and the charges
\begin{equation}\label{eq:hyqed-qeqm}
q_e=\tfrac12\big(Nq_\CM+q_1+q_2+\cdots+q_N\big)~,\qquad q_m=\tfrac12\big(Nq_\CM-q_1+q_2+\cdots+q_N\big)
\end{equation}
are integers on local operators and are exchanged by~$\mathsf D$.

The theory is also invariant under $\mathsf C$, $\mathsf T$ and~$\mathsf R$, which act as in QED$_3$~\eqref{eq:qed-CTR-fermions} and on the Higgs field as
\begin{equation}\label{eq:hyqed-CTR}
\begin{alignedat}{2}
    \mathsf C&:\quad & \Phi(\tau,x_1,x_2)&\mapsto-\Phi^*(\tau,x_1,x_2)~,\\
    \mathsf T&:\quad & \Phi(\tau,x_1,x_2)&\mapsto-\Phi^*(-\tau,x_1,x_2)~,\\
    \mathsf R&:\quad & \Phi(\tau,x_1,x_2)&\mapsto-\Phi(\tau,-x_1,x_2)~.
\end{alignedat}
\end{equation}
As in QED$_3$, $\mathsf{CT}$ reverses every fermion mass~\eqref{eq:qed-mass-action} and preserves $|\Phi|^2$, so the critical point only requires tuning~$m_\Phi^2$. The mass $i\,m_3\,\bar\psi(\sigma_z\otimes\mathbf 1_N)\psi$ breaks $SO(2N)$ for $N\ge2$ to the $U(N)$ that rotates $\psi_j$ and~$\psi_{N+j}$ in conjugate representations.

The theory inherits the anomalies of QED$_3$ with $2N$ flavors, restricted to the symmetries that the Yukawa coupling preserves.

\begin{figure}[!tbp]
\centering
\includegraphics[width=0.5\textwidth]{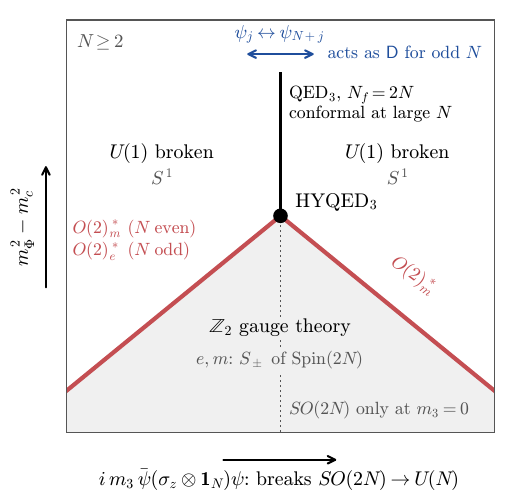}
\caption{Phase diagram of HYQED$_3$ for $N\ge2$ (schematic), in the Higgs mass~$m_\Phi^2$ and the mass~$m_3$, which breaks $SO(2N)$ to~$U(N)$; only the line $m_3=0$ preserves $SO(2N)$.}
\label{fig:hyqed-phases}
\end{figure}

Figure~\ref{fig:hyqed-phases} shows the phase diagram for $N\ge2$ in~$m_\Phi^2$ and~$m_3$. Away from the critical value~$m_c^2$ of~$m_\Phi^2$ it contains the following phases:\label{eq:hyqed-phases}
\begin{itemize}
    \item {\it QED$_3$:} For $m_\Phi^2>m_c^2$ and $m_3=0$ the Higgs field is gapped and the theory flows to QED$_3$ with $2N$ flavors (section~\ref{sec:qed}), which is conformal at large~$N$.
    \item {\it Broken $U(1)$:} For $m_\Phi^2>m_c^2$ and $m_3\neq0$ the fermions are gapped with opposite masses in each pair, and the photon is the Goldstone boson of a spontaneously broken $U(1)$.
    \item {\it $\Z_2$ gauge theory:} For $m_\Phi^2<m_c^2$ the Higgs field condenses, higgses the gauge group to~$\Z_2$~\cite{Fradkin:1978dv,Krauss:1988zc,Preskill:1990bm}, and gaps the fermions through the Yukawa coupling. The anyons are $1$, $e$, $m$ and $f=e\times m$~\cite{Kitaev:1997wr,Dumitrescu:2026vre}: $f$ is the fermion~$\psi_i$, on which the Wilson line $W_1=e^{i\oint_\gamma a^{(1)}}$ ends, and $e$ and~$m$ are the worldlines of Abrikosov-Nielsen-Olesen vortices~\cite{Abrikosov:1956sx,Nielsen:1973cs} with flux~$\pi$. For $N>1$ we assume, as at $N=1$, that the condensed phase is this $\Z_2$ gauge theory.
    \item {\it Transitions at $m_3\neq0$:} The $\Z_2$ gauge theory and the phases with a broken $U(1)$ are separated by the condensation of a vortex, through the $O(2)^*$ transitions~\cite{Senthil:2002ada,Isakov:2011bb} of figure~\ref{fig:hyqed-phases}. For $m_3>0$ the vortex is in the class~$m$; for $m_3<0$ it is in the class~$e$ for odd~$N$ and~$m$ for even~$N$.
\end{itemize}

\subsubsection{Vortex Lines in the UV}\label{ssec:hyqed-lines}

At $\pi$-flux, the singular mode $m=1$ of $\Phi$ has $\nu=0$, and its only scale-invariant boundary condition is the regular one. The Yukawa coupling allows boundary conditions of the singular modes of the fermions that mix particles and antiparticles. In terms of the components $\chi_{i,\pm}$ of section~\ref{sssec:qed-lines} they are
\begin{equation}\label{eq:hyqed-R}
\begin{pmatrix}\chi_+\\ \chi_+^*\end{pmatrix}=\begin{pmatrix}W&V\\ V^*&W^*\end{pmatrix}\begin{pmatrix}\chi_-\\ \chi_-^*\end{pmatrix}~,
\end{equation}
where the $2N\times2N$ blocks $W$ and~$V$ make the matrix unitary. The block~$W$ reflects a particle into a particle, as in the previous sections, and $V$ reflects it into an antiparticle. The \emph{normal} boundary conditions, with $V=0$, are denoted as $L[W]$ as in QED$_3$. Since they deposit no charge, $\Phi=0$ solves the saddle-point equations on them (section~\ref{ssec:hyqed-flows}). A boundary condition with $V\neq0$ reflects a particle of charge one into an antiparticle of charge~$-1$, so the charge two has to go somewhere. It goes into the Higgs field: $V\neq0$ is possible only where $\Phi$ is nonzero at the tube, and the phase of~$V$ is the phase of~$\Phi$ there, which we call~$\vartheta$. For $N\ge2$ the boundary conditions that preserve $SO(2N)$ are the normal and the \emph{paired} ones,
\begin{equation}\label{eq:hyqed-normal-paired}
\text{Normal:}\quad\chi_{i,+}=e^{i\theta}\chi_{i,-}~,\qquad\qquad\text{Paired:}\quad\chi_{i,+}=e^{i\vartheta}\,Y_{ij}\,\chi_{j,-}^*~,
\end{equation}
that is, $V=0$ and $W=e^{i\theta}$, or $W=0$ and $V=e^{i\vartheta}Y$.\footnote{For $N=1$ the symmetry $SO(2)$ also allows different phases $\theta_1$ and~$\theta_2$ of the two flavors, and a continuous family of boundary conditions, $W=\cos\eta\,e^{i\theta}\sigma_z$ and $V=\sin\eta\,Y$ at $\vartheta=0$, which connects $L[\theta,\theta+\pi]$ to the paired boundary condition.} Here $\theta$ is a parameter of the line, while $\vartheta$ shifts under gauge transformations and can be set to zero.

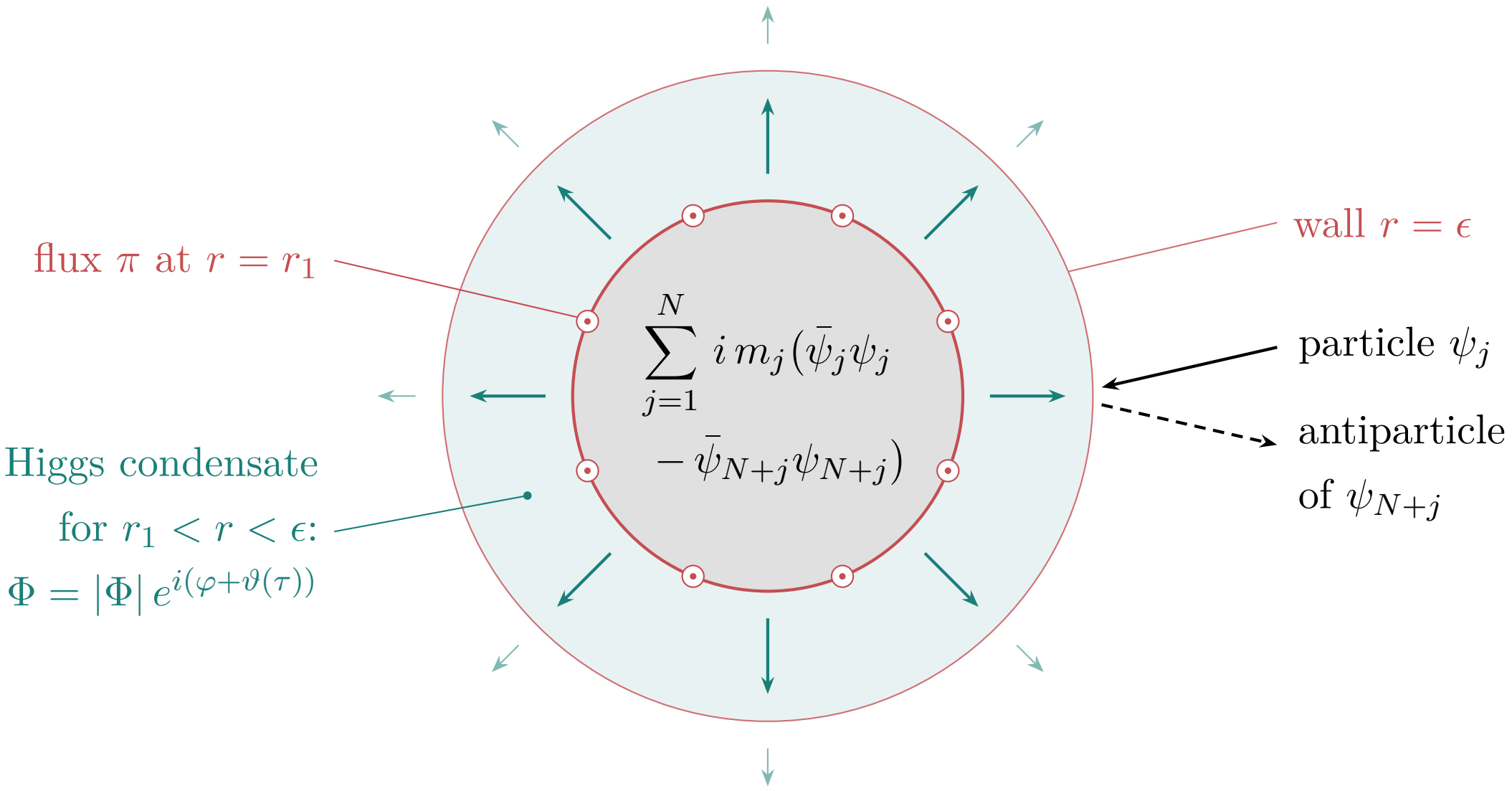
\begin{figure}[!tbp]
\centering
\begin{tikzpicture}[font=\small,>={Stealth[length=4.5pt]}]
\fill[matter!10] (0,0) circle (3.0);
\fill[neutral!18] (0,0) circle (1.8);
\draw[phaseB!80] (0,0) circle (3.0);
\draw[phaseB,thick] (0,0) circle (1.8);
\foreach \t in {22.5,67.5,...,337.5} {
  \draw[phaseB,fill=white] (\t:1.8) circle (0.1); \fill[phaseB] (\t:1.8) circle (0.03);
}
\node at (0,0.38) {$\displaystyle\sum_{j=1}^N\,i\,m_j\big(\bar\psi_j\psi_j$};
\node at (0.12,-0.6) {$-\,\bar\psi_{N+j}\psi_{N+j}\big)$};
\foreach \t in {0,45,...,315} {\draw[matter,->,thick] (\t:2.05) -- (\t:2.75);}
\foreach \t in {45,90,135,180,225,270,315} {\draw[matter!55,->] (\t:3.25) -- (\t:3.6);}
\draw[phaseB] (157.5:1.9) -- (-4.0,1.25);
\node[phaseB,anchor=east] at (-4.0,1.25) {flux $\pi$ at $r=r_1$};
\fill[matter] (202.5:2.4) circle (1.1pt);
\draw[matter] (202.5:2.4) -- (-4.0,-1.25);
\node[matter,align=right,anchor=east] at (-4.0,-1.25) {Higgs condensate\\ for $r_1<r<\epsilon$:\\ $\Phi=|\Phi|\,e^{i(\varphi+\vartheta(\tau))}$};
\draw[->,thick] (4.7,0.45) -- (3.08,0.08);
\draw[->,thick,densely dashed] (3.08,-0.08) -- (4.7,-0.45);
\node[anchor=west] at (4.75,0.45) {particle $\psi_j$};
\node[anchor=west,align=left] at (4.75,-0.66) {antiparticle\\ of $\psi_{N+j}$};
\draw[phaseB!80] (22.5:3.0) -- (4.7,1.6);
\node[phaseB,anchor=west] at (4.7,1.6) {wall $r=\epsilon$};
\end{tikzpicture}
\caption{The tube that defines the paired lines, in cross-section. At the center (gray) the Yukawa partners $\psi_j$ and~$\psi_{N+j}$ have opposite masses, the flux~$\pi$ sits on its surface (red), and the Higgs field condenses around it (teal). Its phase (arrows, at $\vartheta=0$) winds once, and the wall reflects a particle~$\psi_j$ into an antiparticle of its Yukawa partner.}
\label{fig:hyqed-tube}
\end{figure}

We define a paired line by a tube with two ingredients (figure~\ref{fig:hyqed-tube}, appendix~\ref{app:paired-tube}). In its outer part a potential well makes $\Phi$ condense with winding one, which imposes the paired boundary condition at the wall up to exponentially small corrections. At its center, the masses $M=\sigma_z\otimes{\rm diag}(m_1,\ldots,m_N)$, opposite for $\psi_j$ and~$\psi_{N+j}$, lift the zero modes that this vortex binds~\cite{Jackiw:1981ee,Weinberg:1981eu}. For $N\ge2$ the masses break $SO(2N)$ inside the tube, which is irrelevant at long distances. Up to $SO(2N)$ rotations only the sign of their product is remembered, leading to two paired lines, exchanged by~$\mathsf D$:
\begin{equation}\label{eq:app-tube-class}
{\rm sgn}(m_1\cdots m_N)=\begin{cases}+1:&L_m~,\\-1:&L_e~.\end{cases}
\end{equation}
The path integral over~$\Phi$ includes its phase~$\vartheta(\tau)$. A gauge transformation sets $\vartheta=0$ up to the gauge rotation by~$\pi$~\eqref{eq:hyqed-gaugepi}, which remains when $\vartheta$ winds once along the line. The integral over~$\vartheta$ therefore only imposes Gauss's law for the unbroken~$\Z_2$ on the states, which the tube enters with the sign~\eqref{eq:app-tube-class}.

On the sphere around an endpoint the Higgs field winds once, so it also vanishes somewhere outside the tube, and this zero comes with one complex zero mode~$c_j$ for each Yukawa pair, with $q_j=c_j^\dagger c_j-\frac12$. The $2^N$ endpoint states form a spinor of~$\mathrm{Spin}(2N)$.\footnote{For $N\ge2$ no coupling that preserves $SO(2N)$ splits either of its two chiral halves, which are irreducible, and the defect anomaly~\eqref{eq:hyqed-w2} requires a projective representation on the endpoint in any case.} Each~$c_j$ has odd gauge charge, so the gauge rotation by~$\pi$~\eqref{eq:hyqed-gaugepi} flips its sign, and on the endpoint states it is
\begin{equation}\label{eq:hyqed-gauss-endpoint}
e^{i\pi q_a}=\pm(-1)^F~,\qquad F=\sum_{j=1}^Nc_j^\dagger c_j~,
\end{equation}
where the sign, its value with all zero modes empty, is the \emph{$\Z_2$ gauge charge} of the line, equal to~\eqref{eq:app-tube-class}. Gauss's law keeps the states with $e^{i\pi q_a}=1$, so the $\Z_2$ gauge charge selects one chirality of the spinor. By~\eqref{eq:hyqed-qeqm} at $q_\CM=\frac12$, odd~$F$ gives $(q_e,q_m)=(\frac12,0)$ and even~$F$ gives $(0,\frac12)$ mod~$\Z^2$. Local operators have integer $q_e$ and~$q_m$~\eqref{eq:hyqed-selection}, so no local operator removes these half-integer charges: they characterize the line, as its worldline levels $(\kappa_e,\kappa_m)$ mod~1 (section~\ref{ssec:classes}), and the endpoints of a paired line carry charges in one of four classes, modulo the charges of local operators,
\begin{equation}\label{eq:hyqed-classes}
1=(0,0)~,\qquad e=\big(\tfrac12,0\big)~,\qquad m=\big(0,\tfrac12\big)~,\qquad f=\big(\tfrac12,\tfrac12\big)\qquad\text{mod }\Z^2~.
\end{equation}
The paired lines $L_e$ and~$L_m$ have the $\Z_2$ gauge charges $-1$ and~$+1$, and together with the Wilson line they carry the three nontrivial classes,
\begin{equation}\label{eq:hyqed-line-classes}
L_e\in e~,\qquad L_m\in m~,\qquad W_1\in f~.
\end{equation}
For $N\ge2$ the normal lines that preserve $SO(2N)$ lie in neither~$e$ nor~$m$: they have the levels $\kappa_j=0$ of~\eqref{eq:hyqed-kappa-normal} below, and the levels of $L[\pi]$ and~$L[0]$ are not pinned, since these lines screen their holonomy as in QED$_3$ (section~\ref{ssec:hyqed-flows}).

Outside the tube the paired lines have the following symmetries and anomalies:
\begin{itemize}
    \item {\it Duality:} $\mathsf D$ reverses~$q_1$ and therefore $(-1)^F$, so it exchanges $L_e$ and~$L_m$. Since $\mathsf D$ is a symmetry, the two lines have the same defect entropy and the same spectrum of defect operators at every~$N$.
    \item {\it Charge conjugation:} $\mathsf C_\pi$ preserves each line and reverses $q_e$ and~$q_m$. Since $\kappa_e=\frac12$ on~$L_e$, $\mathsf C_\pi$ maps $L_e$ to itself only up to the phase $e^{-i\oint A^{(1)}_e}$, and likewise $L_m$ up to $e^{-i\oint A^{(1)}_m}$: the defect anomaly~\eqref{eq:uv-cnumber}.
    \item {\it Flavor:} For $N\ge2$ the endpoints transform as a chiral spinor of $\mathrm{Spin}(2N)$, on which a rotation by~$2\pi$ acts as~$-1$. The line therefore has an 't~Hooft anomaly of $SO(2N)$ alone, as a spin-$\frac12$ impurity has for $SO(3)$, with the inflow~\cite{Callan:1984sa}
    \begin{equation}\label{eq:hyqed-w2}
    \exp\Big(i\pi\int_\Sigma w_2\big(A_{SO(2N)}\big)\Big)~,
    \end{equation}
 where $w_2$ is the second Stiefel-Whitney class. For $N=1$ the group $SO(2)$ has no such anomaly by itself, and the half-integer level is protected by~$\mathsf C_\pi$, which reverses~$q_1$, as in~\eqref{eq:uv-cnumber}. The anomaly is detected by the levels~$\kappa_j$, the fractional parts of the~$q_j$ on the endpoint states. For $N\ge2$, $SO(2N)$ reverses any two of the~$q_j$ together, so a line that preserves it has
    \begin{equation}\label{eq:hyqed-kappa-quantized}
    \kappa_1=\kappa_2=\cdots=\kappa_N\in\big\{0,\tfrac12\big\}\mod1~,
    \end{equation}
    and $\frac12$, the value on the paired lines, is the class of~\eqref{eq:hyqed-w2}. A normal line with the phase~$\theta_i$ for~$\psi_i$ has, as in~\eqref{eq:qed-index},
    \begin{equation}\label{eq:hyqed-kappa-normal}
    \kappa_j=\frac{\theta_j-\theta_{N+j}}{2\pi}\mod1~,
    \end{equation}
    which for $N\ge2$ vanishes if it preserves $SO(2N)$. The levels~\eqref{eq:hyqed-kappa-quantized} cannot change along a flow that preserves $SO(2N)$, so a normal line reaches the classes $e$ and~$m$ only if $SO(2N)$ is broken.
\end{itemize}

\subsection{Flows from the UV}\label{ssec:hyqed-flows}

\begin{figure}[!tbp]
\centering
\includegraphics[width=\textwidth]{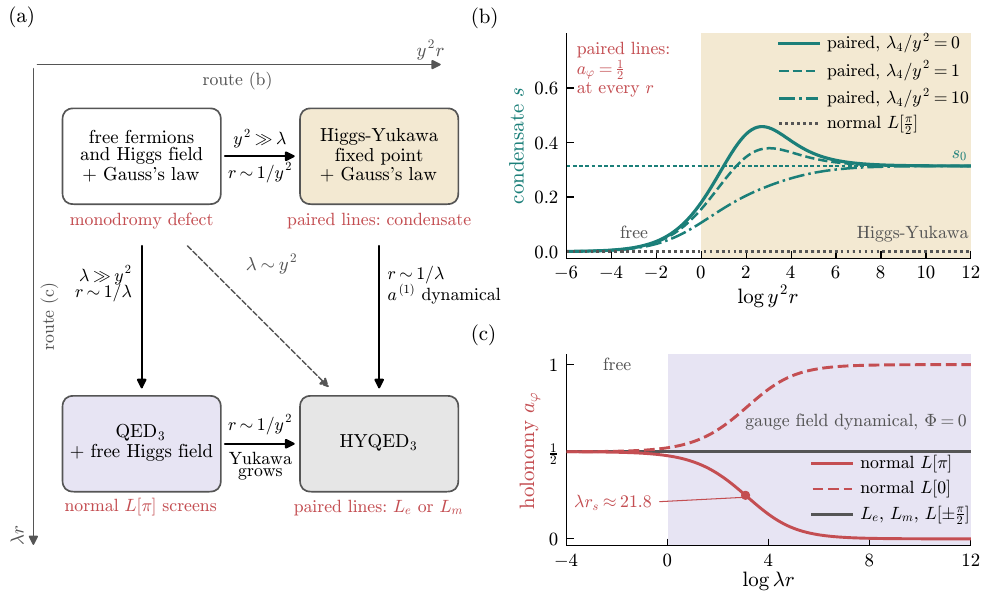}
\caption{Flows of the $\pi$-flux lines of HYQED$_3$ at the critical point. (a)~The regimes of the bulk theory as a function of the radius, for $y^2\gg\lambda$ and for $\lambda\gg y^2$, and what happens to the lines in each regime. (b)~The condensate~$s$ of a paired line against $\log y^2r$ for $\lambda_4/y^2=0$, $1$ and~$10$, with $s=0$ at the tube, $y^2\epsilon=e^{-8}$; it does not depend on~$\lambda$ at leading order. (c)~The holonomy of the normal lines against $\log\lambda r$, with the tube at $\lambda\epsilon=e^{-4}$. These are the flows of QED$_3$: $L[\pi]$ and $L[0]$ screen to $0$ and~$1$, and the stable current-free lines stay at~$\frac12$.}
\label{fig:hyqed-flowchart}
\end{figure}

We follow the lines at the critical point, $m_\Phi^2=m_c^2$, from a tube of radius $\epsilon\ll1/\lambda,1/y^2$. For a paired line the radial ansatz~\eqref{eq:methods-radial} reads
\begin{equation}\label{eq:hyqed-radial}
a^{(1)}=\tfrac12\,d\varphi~,\qquad \Phi=\frac{s(r)}{r}\,e^{i\varphi}~,\qquad s(r)\in\R~.
\end{equation}
$\mathsf C_\pi$, combined with a constant gauge rotation, maps~\eqref{eq:hyqed-radial} to itself, so the holonomy stays~$\frac12$ at every radius (section~\ref{ssec:screened}), the gauge coupling drops out of the saddle at leading order, and only the condensate~$s(r)$ flows. It obeys the gap equation
\begin{equation}\label{eq:hyqed-gap}
\frac{1}{y^2r}\Big[-\big((r\partial_r)^2-2r\partial_r+1\big)s(r)+\frac{2\lambda_4}{y^2}\,s(r)^3\Big]=-\frac{P[r]}{2\pi}~,
\end{equation}
where $P[r]$ is the source~\eqref{eq:methods-ampere}, the variation of the fermion effective action per flavor with respect to~$|\Phi|$. It is the one-point function $P[r]=2\pi r^2\big\langle\tfrac{\Phi^*}{|\Phi|}\,\psi_j^TC\psi_{N+j}\big\rangle$ (no sum over~$j$), with its value at the critical point subtracted. It is gauge invariant, since the pair bilinear enters together with the phase of~$\Phi^*$. Figure~\ref{fig:hyqed-flowchart}a shows the regimes that the lines pass through.

As in the other sections, the boundary condition at the radius~$r$ is the one that the singular modes see at~$r$. Its block~$V$ can be nonzero only if a field of charge two pairs the singular modes inside~$r$: the condensate in the tube, or one outside it that winds once. The paired boundary condition is a fixed point of the radial equation of the singular modes for every~$s(r)$, and nearby boundary conditions approach it as~$r^{-2s}$ for constant~$s$ (appendix~\ref{app:paired}).

Table~\ref{tab:hyqed-flows} lists the flows, which depend on whether a condensate forms. On $L_e$ and~$L_m$ the condensate in the tube gives the pair bilinear a one-point function, which sources~$s(r)$ through~\eqref{eq:hyqed-gap} (figure~\ref{fig:hyqed-flowchart}b). The $\Z_2$ gauge charge does not change along the flow, so each line stays in its class. A normal boundary condition gives the pair bilinear no one-point function, so $\Phi=0$ solves~\eqref{eq:hyqed-gap}. For diagonal~$W$ with the phase~$\theta_i$ of~$\psi_i$, this solution is stable against~$\Phi$ if and only if
\begin{equation}\label{eq:hyqed-phi-unstable}
\frac1N\sum_{j=1}^N\cos\big(\theta_j-\theta_{N+j}\big)>0.118~,
\end{equation}
which holds for $N\ge2$ on every line that preserves $SO(2N)$. Since the fluctuations of~$\Phi$ do not mix with the gauge field at quadratic order, the holonomy then flows as in QED$_3$ (figure~\ref{fig:hyqed-flowchart}c).

On the lines that violate~\eqref{eq:hyqed-phi-unstable} a condensate that winds once forms by itself, since only such a condensate pairs the singular modes, and it turns the boundary condition of every split pair into the paired one. The line $L[(0)^N,(\pi)^N]$ has every pair at opposite phases, so it has the levels~\eqref{eq:hyqed-kappa-normal} $\kappa_j=\frac12$ of the paired lines from the start, and its holonomy stays~$\frac12$. At leading order it reaches the condensate and the boundary condition of $L_e$ or~$L_m$, and $\mathsf D$, which exchanges $\theta_1$ and~$\theta_{N+1}$, maps it to a line that flows to the other.
On the other lines the condensate competes with screening: for $\lambda\ll y^2$ it forms first, while for $\lambda\gg y^2$ the holonomy screens as in QED$_3$ unless the pairs are split by nearly~$\pi$. Beyond the radius where it forms, their levels are $\kappa_j=\frac12$ as well.

The second variation of the effective action around the condensates of the paired lines and of $L[(0)^N,(\pi)^N]$ is positive, including the fluctuations of the gauge field, at $\lambda/y^2=10^{-2},\,1,\,10^2$ and~$\infty$.

\begin{table}[!tbp]
\centering
\small
\renewcommand{\arraystretch}{1.2}
\begin{tabular}{@{}>{\raggedright\arraybackslash}p{3.6cm}>{\raggedright\arraybackslash}p{2.6cm}>{\raggedright\arraybackslash}p{1.9cm}>{\raggedright\arraybackslash}p{6.2cm}@{}}
\toprule
UV line & preserves & $\kappa_j$ & flow at leading order \\
\midrule
$L_e$, $L_m$: condensate in the tube winding once, with a $\Z_2$ gauge charge & $SO(2N)$ outside the tube & $\frac12$ & the condensate forms near $y^2r\sim1$ and settles to~$s_0$ \\
\addlinespace
normal lines with partners at equal phases, such as $L[\theta]$ & e.g.\ $SO(2N)$ or $O(N)\times O(N)$ & $0$ & $\Phi=0$; as in QED$_3$: $L[\pi]$ and $L[0]$ screen, the stable current-free lines stay at holonomy~$\frac12$ \\
\addlinespace
$L[(0)^N,(\pi)^N]$ & $U(N)$ & $\frac12$ & a condensate winding once forms at $y^2r \sim \mathcal{O}(10)$ and the line reaches the paired boundary condition of $L_e$ or~$L_m$ \\
\addlinespace
other lines that obey~\eqref{eq:hyqed-phi-unstable} & $U(N)$ or smaller & $\frac{\theta_j-\theta_{N+j}}{2\pi}$ & $\Phi=0$; as in QED$_3$ \\
\addlinespace
other lines that violate~\eqref{eq:hyqed-phi-unstable} & $U(N)$ or smaller & $\frac{\theta_j-\theta_{N+j}}{2\pi}$ & the condensate forms and competes with screening, depending on $\lambda/y^2$ \\
\bottomrule
\end{tabular}
\caption{Flows of the $\pi$-flux lines of HYQED$_3$ at the critical point, at leading order in~$1/N$, by their boundary condition at the tube. The levels~$\kappa_j$ are those of~\eqref{eq:hyqed-kappa-quantized} and~\eqref{eq:hyqed-kappa-normal}.}
\label{tab:hyqed-flows}
\end{table}

\subsection{Conformal Lines at Large \texorpdfstring{$N$}{N}}\label{ssec:hyqed-conformal}

The conformal $\pi$-flux saddles~\eqref{eq:methods-ansatz} have $a^{(1)}=\frac12\,d\varphi$ and $\Phi=\frac sr\,e^{iw\varphi}$, with constant $s\ge0$. A winding $w\neq1$ has gradient energy along the angle, but it is suppressed by~$1/y^2r$ and does not fix~$w$. However, for $|w-1|\le2$ we find a root of the gap equation only for $w=1$ (appendix~\ref{app:paired}). The conformal $\pi$-flux lines are therefore the paired lines, with $s>0$, and the normal lines, with $\Phi=0$.

First we discuss $L_e$ and~$L_m$, the paired lines that preserve $SO(2N)$. They have
\begin{equation}\label{eq:hyqed-LeLm}
s_0=0.3136~,\qquad \log g=0.2044\,N+\mathcal{O}(N^0)~,
\end{equation}
well below the value $0.5597\,N$ of the current-free lines of QED$_3$. We find positive kernels in all sectors tested on $H^2\times S^1$ (appendix~\ref{app:paired}), and their lightest defect operators are
\begin{equation}\label{eq:hyqed-spectrum}
\begin{alignedat}{2}
&\text{Amplitude of $\Phi$:}\quad&&\hat\Delta=1.909~,\\
&\text{Fermion bilinears:}\quad&&\hat\Delta\ge1+2s_0=1.627~.
\end{alignedat}
\end{equation}
Therefore, they have no relevant or marginal couplings. In particular no relevant coupling breaks $SO(2N)$, so the lines that split the Yukawa pairs and reach $L_e$ or~$L_m$ (section~\ref{ssec:hyqed-flows}) have an emergent $SO(2N)$. The values of~$s_0$, $\log g$ and the fermion dimensions agree with those of the lines $L[\pm\frac\pi2]$ with their $\sigma$ condensate in GNQED$_3$~\eqref{eq:qedgn-cloud}, while the photon sectors differ: on $L_e$ and~$L_m$ the holonomy does not mix with~$a_\tau$. The phase of the condensate, which would be an exactly marginal tilt in the ungauged Higgs-Yukawa theory~\cite{Drukker:2022pxk}, is here a gauge rotation.

The normal lines are the lines of QED$_3$ (section~\ref{ssec:qed-conformal}), and $\Phi=0$ is stable on them under the condition~\eqref{eq:hyqed-phi-unstable} of section~\ref{ssec:hyqed-flows}. On $L[\pm\frac\pi2]$ the lightest operator of charge two has $\hat\Delta=1.373$, and on the lines that violate~\eqref{eq:hyqed-phi-unstable} it has a complex dimension. One feature is new: in QED$_3$ the orientation of~$W$ relative to the Yukawa pairs is a symmetry orbit, while here only $O(2N)$ acts, and the orientation becomes a modulus, whose dimension differs from one at $\mathcal{O}(1/N)$.
The protected lines of QED$_3$ are therefore protected here only in their versions that preserve $O(N)\times O(N)$.

Finally, the paired boundary condition can also be imposed on only some of the fermions, with the others normal and current-free. These lines are conformal too, with a defect entropy between that of $L_e$ and~$L_m$ and that of the normal lines, but they break $SO(2N)$ and their endpoints do not carry the classes $e$ or~$m$. We expect the corrections in~$1/N$ to lift them, as they lift the current-free lines of QED$_3$ that symmetry does not protect.

\subsubsection{Endpoints}\label{ssec:hyqed-endpoints}

\begin{figure}[!tbp]
\centering
\includegraphics[width=0.95\textwidth]{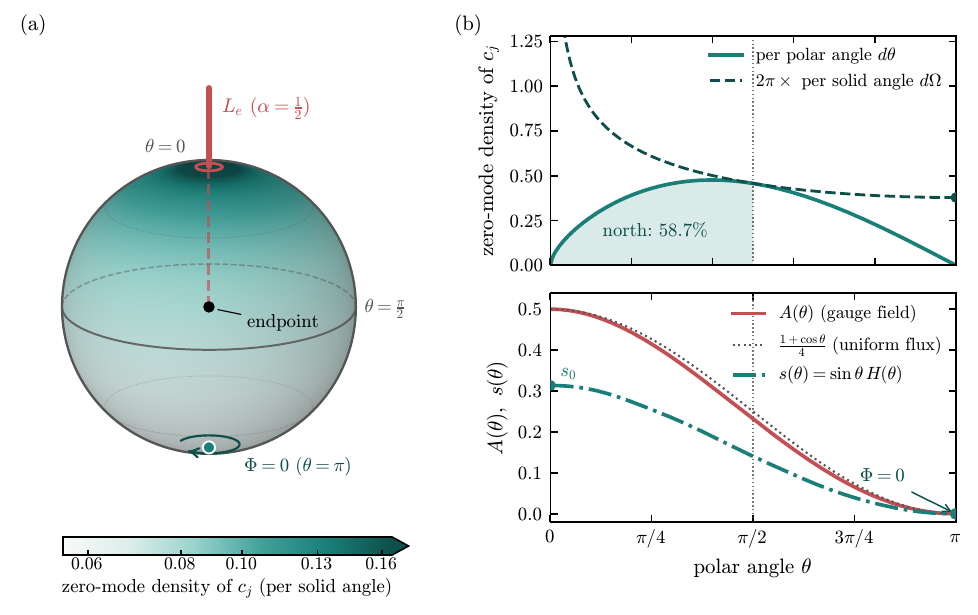}
\caption{The lowest-dimension endpoint of~$L_e$, with $|q_\CM|=\frac12$, at leading order in~$1/N$. (a)~The sphere around the endpoint, pierced by the line at $\theta=0$ and shaded by the density of each zero mode~$c_j$; $\Phi$ vanishes at $\theta=\pi$. (b)~The density of~$c_j$ and the functions $A(\theta)$ and $s(\theta)=\sin\theta\,H(\theta)$ of~\eqref{eq:methods-sphere}.}
\label{fig:hyqed-endpoint}
\end{figure}

Since $L_e$ and~$L_m$ are conformal, we can compute the scaling dimensions of their endpoints. On the sphere around an endpoint of magnetic charge~$q_\CM$ the Higgs field has a zero of order $2|q_\CM|$, which comes with $2|q_\CM|$ complex zero modes for each Yukawa pair (section~\ref{ssec:hyqed-lines}), and Gauss's law keeps opposite chiralities on $L_e$ and~$L_m$. Through $\mathcal{O}(N^0)$ the endpoint dimensions are
\begin{equation}\label{eq:hyqed-endpoints}
\begin{aligned}
\Delta_{1/2}&=0.24376\,N-0.039(7)+\mathcal{O}(1/N)~,\\
\Delta_{3/2}&=0.92330(30)\,N-0.051(10)+\mathcal{O}(1/N)~,
\end{aligned}
\end{equation}
for $|q_\CM|=\frac12$ and~$\frac32$. Their $\mathcal{O}(N)$ terms lie $10\%$ and $2\%$ above the rotationally symmetric monopole saddles continued to these charges. Figure~\ref{fig:hyqed-endpoint} shows the saddle point corresponding to $\Delta_{1/2}$. The zero of~$\Phi$ sits at the pole opposite to the puncture, and the fermion zero modes~$c_j$ are densest near the puncture.

The endpoints of the stable normal lines are those of QED$_3$~\eqref{eq:qed-Dend}, since we find $\Phi=0$ stable on the pierced sphere. The Wilson line~$W_1$ ends on a single fermion, and its endpoint has $\Delta=1-14/(3\pi^2N)+\mathcal{O}(1/N^2)$.

\subsubsection{Away from Criticality}\label{ssec:hyqed-gapped}\label{sec:hyqed-to-qed}

We now discuss what happens to $L_e$ and~$L_m$ as we deform away from the critical point, by $m_\Phi^2-m_c^2$:
\begin{itemize}
    \item {\it $m_\Phi^2>m_c^2$:} The Higgs field is gapped and the bulk flows to QED$_3$. The gap equation~\eqref{eq:hyqed-gap} acquires the term $Mr\,s(r)$ on its left-hand side, with $M=(m_\Phi^2-m_c^2)/y^2$, and beyond $Mr\approx0.12$ the condensate decays as
    \begin{equation}\label{eq:hyqed-tail}
    s(r)\to\frac{1}{4\pi^2Mr}~.
    \end{equation}
 The paired boundary condition stays frozen as the condensate decays, since it is a fixed point of the radial equation for every~$s(r)$ (section~\ref{ssec:hyqed-flows}), and the holonomy stays~$\frac12$. Beyond~$1/M$ the line is therefore a line of QED$_3$ with the paired boundary condition~\eqref{eq:hyqed-normal-paired}. In the gauge $\vartheta=0$ it reads $\chi_{i,+}=Y_{ij}\,\chi_{j,-}^*$, and only the gauge transformations with $e^{i\omega}=\pm1$ on the line remain. The modes $a^{(1)}=d\omega$ with other values of~$\omega$ on the line are thus physical: they are the phase~$\vartheta$ that the Higgs field leaves behind. The integral over them restores the conservation of charge, and the currents~$J_i$ of the singular modes into and out of the line obey
    \begin{equation}\label{eq:hyqed-kondo}
    J_i^{\rm out}=\sum_{j=1}^{2N}\Big(\frac1N-Y_{ij}\Big)J_j^{\rm in}~.
    \end{equation}
 This is the fixed point of the topological Kondo effect~\cite{Beri:2012tr,Altland:2012bkh,Beri:2012pe}, and we call the line the topological Kondo line. For $N=2$ it is the boundary condition of~\cite{Maldacena:1995pq}, realized on a fermion-parity defect in~\cite{BoyleSmith:2026eac}. Its endpoints carry the zero modes~$c_j$, so the class and, for $N\ge2$, the anomaly~\eqref{eq:hyqed-w2} of the line are kept, and its line operators that preserve $SO(2N)$ are irrelevant. For even~$N$ we expect at large~$N$ that it is also reached within QED$_3$, from $L[\frac\pi2]$ with a chiral spinor of $\mathrm{Spin}(2N)$ on the line, through a marginally relevant coupling to the $SO(2N)$ current of the singular modes.
    \item {\it $m_\Phi^2<m_c^2$:} The Higgs field condenses, the bulk flows to the $\Z_2$ gauge theory (section~\ref{sssec:hyqed-symmetries}), and the fermions are gapped. On a paired line the condensate winds once, so it can grow into that of the bulk, and the line becomes a vortex of~$\Phi$ with flux~$\pi$. Since no flow that preserves $\mathsf C_\pi$ and $SO(2N)$ changes the class~\eqref{eq:hyqed-classes} of these lines, we expect
    \begin{equation}\label{eq:hyqed-anyons}
    L_e\to e~,\qquad L_m\to m~,\qquad W_1\to f~.
    \end{equation}
    For $N>1$ the zero modes~$c_j$ bind to the vortex, so $e$ and~$m$ carry the two chiral spinors of $\mathrm{Spin}(2N)$ and $f$ its vector. Together with the fractional charges~\eqref{eq:hyqed-classes}, this is the symmetry fractionalization~\cite{Essin:2013rca,Barkeshli:2014cna} of the $\Z_2$ gauge theory, where a one-form symmetry emerges, and it matches the anomalies of the critical point, as at $N=1$~\cite{Dumitrescu:2026vre}.
\end{itemize}

\subsection{Small \texorpdfstring{$N$}{N}: A Test of the Mirror Symmetry}\label{ssec:hyqed-dualities}\label{ssec:hyqed-small}\label{ssec:mirror}

At $N=1$, HYQED$_3$ has been proposed to describe the self-dual multicritical point of the staggered Fradkin-Shenker model, with $\mathsf D$ its self-duality and $q_e$, $q_m$ of~\eqref{eq:hyqed-qeqm} the charges of its $U(1)_e\times U(1)_m$ symmetry. Dumitrescu, Niro and Thorngren conjecture two emergent mirror symmetries at this point, the rotations of the lattice by~$\frac\pi2$ about a vertex, $\mathsf C_m$, and about a plaquette, $\mathsf C_e$~\cite{Dumitrescu:2026vre}. The mirror $\mathsf C_m$ exchanges the magnetic and flavor charges,
\begin{equation}\label{eq:hyqed-mirror}
\mathsf C_m:\quad(q_\CM,q_1)\to(q_1,q_\CM)~,\qquad(q_e,q_m)\to(q_e,-q_m)~,
\end{equation}
so it is not a symmetry of the Lagrangian~\eqref{eq:hyqed-L}. The test of~$\mathsf C_m$ in~\cite{Dumitrescu:2026vre} compares the monopole~$\mathcal M_{(2)}$ of magnetic charge two with the fermion bilinear~$\bar\psi_2\psi_1$ of flavor charge two, which $\mathsf C_m$ exchanges. We extend this test to the endpoints of the vortex lines.

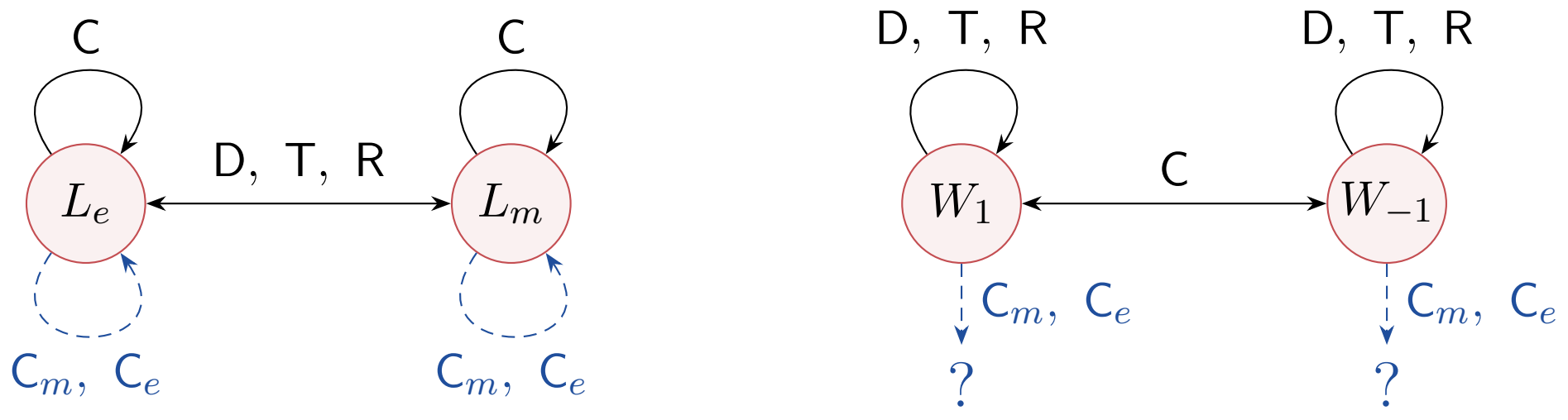
\begin{figure}[!tbp]
\centering
\begin{tikzpicture}[font=\small,>={Stealth[length=4.5pt]},line/.style={circle,draw=phaseB,fill=phaseB!8,minimum size=0.95cm,inner sep=0pt},mirror/.style={phaseA,densely dashed}]
\node[line] (e) at (0,0) {$L_e$};
\node[line] (m) at (3.4,0) {$L_m$};
\draw[<->] (e) -- node[above] {$\mathsf D,\ \mathsf T,\ \mathsf R$} (m);
\foreach \n in {e,m} {
  \draw[->] (\n.125) to[out=125,in=55,looseness=5] node[above] {$\mathsf C$} (\n.55);
  \draw[->,mirror] (\n.-125) to[out=-125,in=-55,looseness=5] node[below] {$\mathsf C_m,\ \mathsf C_e$} (\n.-55);
}
\node[line] (w) at (7.0,0) {$W_1$};
\node[line] (wb) at (10.4,0) {$W_{-1}$};
\draw[<->] (w) -- node[above] {$\mathsf C$} (wb);
\foreach \n/\x in {w/7.0,wb/10.4} {
  \draw[->] (\n.125) to[out=125,in=55,looseness=5] node[above] {$\mathsf D,\ \mathsf T,\ \mathsf R$} (\n.55);
  \node[phaseA] (q\n) at (\x,-1.45) {\large ?};
  \draw[->,mirror] (\n) -- node[right] {$\mathsf C_m,\ \mathsf C_e$} (q\n);
}
\end{tikzpicture}
\caption{Action of the discrete symmetries on the lines at $N=1$. Dashed arrows: the conjectured mirrors, whose action on $L_e$ and~$L_m$ we assume and whose action on~$W_{\pm1}$ we do not know. For $N>1$ the actions of $\mathsf C$ and~$\mathsf D$ are the same, but $\mathsf T$ and~$\mathsf R$ exchange $L_e$ and~$L_m$ only for odd~$N$, since they multiply $m_1\cdots m_N$ by~$(-1)^N$.}
\label{fig:hyqed-symmetry-action}
\end{figure}

Figure~\ref{fig:hyqed-symmetry-action} shows how the discrete symmetries act on the lines. The mirror $\mathsf C_m$ maps each class $1,e,m,f$ to itself, and we assume that it also maps $L_e$ and~$L_m$ to themselves. This is consistent with the relation $\mathsf C_m\mathsf D\mathsf C_m^{-1}=\mathsf C\mathsf D$ of~\cite{Dumitrescu:2026vre}, since $\mathsf D$ and~$\mathsf C\mathsf D$ act on them in the same way. On~$W_{\pm1}$ they act differently, so $\mathsf C_m$ maps $W_1$ neither to itself nor to~$W_{-1}$, and the endpoints of~$W_1$ offer no test for the mirror.\footnote{This is consistent, since there may exist many conformal lines which flow to the anyon $f$.}

\begin{figure}[!tbp]
\centering
\includegraphics{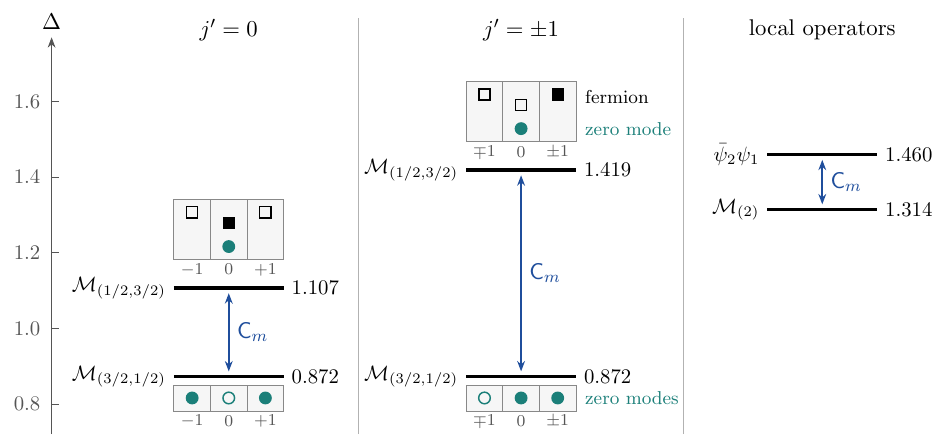}
\caption{The test of the mirror~$\mathsf C_m$ at $N=1$, on the endpoints~\eqref{eq:hyqed-mirror-pair} of~$L_m$ and on local operators~\cite{Dumitrescu:2026vre}. The gap, relative to their mean, is $24(1)\%$ for $j'=0$, $48(1)\%$ for $j'=\pm1$, and $10(1)\%$ for the local pair. The endpoint and monopole dimensions are through $\mathcal{O}(N^0)$, that of the bilinear through $\mathcal{O}(1/N)$. Boxes: the fermion levels by their angular momentum, filled or empty. Circles are zero modes and squares the levels of energy~$\varepsilon(j')$ (heights not to scale).}
\label{fig:hyqed-mirror}
\end{figure}

The lightest endpoints of $L_e$ and~$L_m$, with $(q_\CM,q_1)=(\frac12,\pm\frac12)$, are mapped to themselves or to their charge conjugates by~$\mathsf C_m$. The lightest set of endpoints related by $\mathsf C_m$ and no other manifest symmetry is a pair of endpoints of~$L_m$,
\begin{equation}\label{eq:hyqed-mirror-pair}
\mathsf C_m:\quad\mathcal M_{(1/2,3/2)}\ \longleftrightarrow\ \mathcal M_{(3/2,1/2)}~,
\end{equation}
where $\mathcal M_{(q_\CM,q_1)}$ denotes the endpoint with the charges $q_\CM$ and~$q_1$. In the language of section~\ref{ssec:hyqed-endpoints}, $\mathcal M_{(1/2,3/2)}$ has its zero mode filled and one fermion of charge $q_1=1$ and transverse spin~$j'$ added, and $\mathcal M_{(3/2,1/2)}$ has two of its three zero modes filled, which gives three states with $j'=0,\pm1$. At large~$N$
\begin{equation}\label{eq:hyqed-mirror-LO}
\Delta\big[\mathcal M_{(1/2,3/2)}\big]=\Delta_{1/2}+\varepsilon(j')+\mathcal{O}(1/N)~,\qquad\Delta\big[\mathcal M_{(3/2,1/2)}\big]=\Delta_{3/2}+\mathcal{O}(1/N)~,
\end{equation}
where $\Delta_{1/2}$ and~$\Delta_{3/2}$ are given in~\eqref{eq:hyqed-endpoints}, and $\varepsilon(j')$ is the energy of the lightest nonzero fermion mode on the saddle. The mirror requires the two dimensions to agree for each~$j'$ at $N=1$ (figure~\ref{fig:hyqed-mirror}).

We compare this against the check for emergent $\mathsf{C}_m$ on local operators in~\cite{Dumitrescu:2026vre}, which relates the monopole~$\mathcal M_{(2)}$ to the fermion bilinear of flavor charge two. Through $\mathcal{O}(1/N)$ the bilinear has dimension $2-16/(3\pi^2N)$~\cite[eq.~(10.18)]{Dumitrescu:2026vre}, which is $1.460$ at $N=1$. Through $\mathcal{O}(N^0)$ the monopole has $\Delta[\mathcal M_{(2)}]=1.314$ at $N=1$ (table~\ref{tab:hyqed-monopoles}).\footnote{The values of table~\ref{tab:hyqed-monopoles} correct the $\mathcal{O}(N^0)$ terms obtained in~\cite{Dupuis:2021flq}. In~\cite{Dupuis:2021flq} the Higgs field is given the kernel of the neutral Gross-Neveu field (their eqs.~(7.8) and~(4.9)), although it carries gauge charge two (their eq.~(7.4)). The match across the duality becomes slightly worse for the local operators (figure~\ref{fig:hyqed-mirror}).}

\begin{table}[!tbp]
\centering
\begin{tabular}{cccc}
\toprule
$q_\CM$ & $\mathcal{O}(N_f)$ & $\mathcal{O}(N_f^0)$ & $\Delta$ at $N=1$\\
\midrule
1 & $0.2651\,N_f$ & $\phantom{-}0.0243(3)$ & $0.5545(3)$\\
2 & $0.6732\,N_f$ & $-0.0321(3)$ & $1.3143(3)$\\
3 & $1.1864\,N_f$ & $-0.1343(4)$ & $2.2386(4)$\\
4 & $1.7869\,N_f$ & $-0.2708(6)$ & $3.3030(6)$\\
\bottomrule
\end{tabular}
\caption{Dimensions of the monopole operators $\mathcal M_{(q_\CM)}$ of magnetic charge~$q_\CM$ in HYQED$_3$ with $N_f=2N$ flavors, through $\mathcal{O}(N_f^0)$, with the Higgs field given its kernel of gauge charge two (appendix~\ref{app:sphere}). The $\mathcal{O}(N_f)$ coefficients are those of QED$_3$~\cite{Pufu:2013vpa}.}
\label{tab:hyqed-monopoles}\label{eq:hyqed-M2}
\end{table}

Figure~\ref{fig:hyqed-mirror} compares the evidence for the emergent mirror from the endpoints and from local operators. In both cases the operator with the larger magnetic charge is lighter. The gap of the endpoint pair, through $\mathcal{O}(N^0)$, is $24\%$ for $j'=0$ and $48\%$ for $j'=\pm1$. At the same order, without the $\mathcal{O}(1/N)$ correction of the bilinear, the gap of the local pair is~$41\%$, and this correction reduces it to~$10\%$. For the endpoint pair the analogous correction is the $\mathcal{O}(1/N)$ self-energy of the extra fermion in~$\mathcal M_{(1/2,3/2)}$, which we have not computed. At the same order the endpoints therefore support the mirror at a similar level to the local pair. The splitting of~$\mathcal M_{(1/2,3/2)}$ in~$j'$, which $\mathcal M_{(3/2,1/2)}$ does not have, is a further test: the states with $j'=\pm1$ carry gauge charge on both sides, and the mirror requires their charging energies, of $\mathcal{O}(1/N)$, to make the two splittings equal.

\let\savedFloatBarrier\FloatBarrier\let\FloatBarrier\relax
\section*{Acknowledgments}
\let\FloatBarrier\savedFloatBarrier
We thank T. Dumitrescu and D. Delmastro for invaluable suggestions and conversations, as well as comments on a draft. S. Harder is supported by the Mani L. Bhaumik Institute for Theoretical Physics at UCLA and the Simons Collaboration on Global Categorical Symmetries. A. Sharon is supported by the Mani L. Bhaumik Institute for Theoretical Physics. The code and data for this paper are available at \url{https://github.com/srharder/magnetic-vortex-lines}.

\newpage
\appendix
\addcontentsline{toc}{part}{Appendices}

\section{Conventions}\label{app:conventions}

We work in Euclidean signature with coordinates $(\tau,x_1,x_2)$, where $\tau=it$ is Euclidean time, and the path integral has weight $e^{-S}$ with $S=\int\mathscr L$. Differential forms carry their degree as a superscript, as in $a^{(1)}$ and $f^{(2)}=da^{(1)}$, while their components carry none. Covariant derivatives are $D_\mu=\partial_\mu-iqa_\mu$ for a field of charge~$q$, the Maxwell term is $\frac1{4e^2}f_{\mu\nu}f_{\mu\nu}$, and the magnetic current is $\star j^{(1)}_\CM=f^{(2)}/2\pi$.

The Euclidean gamma matrices are Hermitian,
\begin{equation}\label{eq:app-gamma}
(\gamma^\tau,\gamma^1,\gamma^2)=(\sigma_3,\sigma_1,\sigma_2)~,\qquad \{\gamma^\mu,\gamma^\nu\}=2\delta^{\mu\nu}~,
\end{equation}
and $\psi$ and $\bar\psi$ are independent Grassmann fields, with the Lagrangian $i\bar\psi\gamma^\mu D_\mu\psi$ as in~\eqref{eq:qed-L}. The only transposed gamma matrix that differs from its original is $\gamma^{2T}=-\gamma^2$, so that $\gamma^2\gamma^\mu\gamma^2=-\gamma^{\mu T}$, while conjugation by $\gamma^1$ flips the sign of $\gamma^\tau$ and~$\gamma^2$.

Charge conjugation, time reversal and the reflection of $x_1$ act on $a^{(1)}$ and $A^{(1)}_\CM$ as in~\eqref{eq:uv-CTR}, and on the fermions as
\begin{equation}\label{eq:qed-CTR-fermions}
\begin{alignedat}{3}
    \mathsf C&:\quad & \psi_i(\tau,x_1,x_2)&\mapsto\gamma^2\,\bar\psi_i^T(\tau,x_1,x_2)~, &\qquad \bar\psi_i(\tau,x_1,x_2)&\mapsto-\psi_i^T(\tau,x_1,x_2)\,\gamma^2~,\\
    \mathsf T&:\quad & \psi_i(\tau,x_1,x_2)&\mapsto\gamma^1\,\bar\psi_i^T(-\tau,x_1,x_2)~, &\qquad \bar\psi_i(\tau,x_1,x_2)&\mapsto\psi_i^T(-\tau,x_1,x_2)\,\gamma^1~,\\
    \mathsf R&:\quad & \psi_i(\tau,x_1,x_2)&\mapsto\gamma^1\,\psi_i(\tau,-x_1,x_2)~, &\qquad \bar\psi_i(\tau,x_1,x_2)&\mapsto-\bar\psi_i(\tau,-x_1,x_2)\,\gamma^1~.
\end{alignedat}
\end{equation}
With this kinetic term a Hermitian mass matrix~$M$ enters as $i\bar\psi M\psi$, so that the Dirac operator is $\gamma^\mu D_\mu+M$, which has no zero modes for constant invertible $M$. These maps leave $i\bar\psi\gamma^\mu D_\mu\psi$ invariant, and they act on the mass term $i\bar\psi M\psi$ as in~\eqref{eq:qed-mass-action}. In Lorentzian signature $\mathsf T$ is antiunitary. In Euclidean signature it acts on the fermions as a reflection of $\tau$ combined with charge conjugation, which is why it preserves electric charges, in agreement with~\eqref{eq:uv-CTR}. On the fermions $\mathsf C$ and $\mathsf R$ commute, while $\mathsf C$ and $\mathsf T$ commute up to $(-1)^F$, which is a gauge transformation.

\section{Large-\texorpdfstring{$N_f$}{Nf} Methods}\label{app:determinants}\label{app:harmonic}

This appendix collects the definitions of the functional determinants~\eqref{eq:methods-Gamma} and of their regularization, and the analysis of their fluctuations on $H^2\times S^1$ (section~\ref{ssec:weyl}).

\subsection{Functional Determinants}

On a curved background the scalar operator of~\eqref{eq:methods-Gamma} is conformally coupled, $\mathcal O_S=-D_\mu D_\mu+\frac18\mathcal R+\sigma$. For fermions paired by the Higgs field we use the Nambu basis~\eqref{eq:app-nambu} of appendix~\ref{app:dirac}, in which $\Gamma=-\frac12\log{\rm Det}\,\mathcal D$.

In proper-time regularization, for a scalar,
\begin{equation}\label{eq:app-proper-time}
\Gamma_\Lambda=-\int_{1/\Lambda^2}^\infty\frac{ds}{s}\,{\rm Tr}\,e^{-s\mathcal O_S}~,
\end{equation}
and for fermions we regulate the modulus of the determinant in the same way, through the squared operator $(\gamma^\mu D_\mu+\sigma)^\dagger(\gamma^\mu D_\mu+\sigma)$, or $\mathcal D^\dagger\mathcal D$ for paired fermions, with factors $-\frac12$ and $-\frac14$, respectively. The finite determinant phase is related to the $\eta$-invariant. It gives the worldline levels and the induced charges of section~\ref{ssec:qed-theory}. The cutoff acts on the eigenvalues of a gauge-covariant operator, so the regulated determinant, and every current and bilinear derived from it, is gauge invariant at finite~$\Lambda$.

The heat-kernel expansion ${\rm Tr}\,e^{-s\mathcal O}=(4\pi s)^{-3/2}\int d^3x\sqrt g\,{\rm tr}\big[1+s\,(E+\frac16\mathcal R)+\mathcal{O}(s^2)\big]$, for $\mathcal O=-D_\mu D_\mu-E$~\cite{Vassilevich:2003xt}, gives the divergent terms~\eqref{eq:methods-div},
\begin{equation}\label{eq:app-div}
\begin{aligned}
\text{scalars:}&\qquad \Gamma_{\rm div}=-\frac{\Lambda^3}{12\pi^{3/2}}\int d^3x\sqrt g-\frac{\Lambda}{4\pi^{3/2}}\int d^3x\sqrt g\,\Big(\frac{\mathcal R}{24}-\sigma\Big)~,\\
\text{fermions:}&\qquad \Gamma_{\rm div}=+\frac{\Lambda^3}{12\pi^{3/2}}\int d^3x\sqrt g-\frac{\Lambda}{4\pi^{3/2}}\int d^3x\sqrt g\,\Big(\frac{\mathcal R}{12}+\sigma^2\Big)~,
\end{aligned}
\end{equation}
where for fermions $E=-\sigma^2-\frac14\mathcal R$ up to terms that vanish in the trace over the two-component spinors. For paired fermions in the basis~\eqref{eq:app-nambu}, $\sigma^2$ is replaced by~$|\Phi|^2$. The critical tuning of~$\mathscr U$ (section~\ref{ssec:effective-action}) is, for instance, $1/g_c=\Lambda/4\pi^{3/2}$ in~\eqref{eq:sqed-Lsigma}.

\subsection{Fluctuations on \texorpdfstring{$H^2\times S^1$}{H2 x S1}}

The Weyl rescaling~\eqref{eq:methods-weyl} relates the operators of~\eqref{eq:methods-Gamma} in flat space to those on $H^2\times S^1$, whose scalar curvature is $\mathcal R=-2$:
\begin{equation}\label{eq:app-weyl}
-D_\mu D_\mu+\sigma=r^{-5/2}\Big(-\hat D^2-\tfrac14+r^2\sigma\Big)\,r^{1/2}~,\qquad \gamma^\mu D_\mu+\sigma=r^{-2}\big(\hat\gamma^\mu\hat D_\mu+r\sigma\big)\,r~,
\end{equation}
where $\hat D$ and $\hat\gamma^\mu$ are the covariant derivative and the gamma matrices of $H^2\times S^1$. On the saddle~\eqref{eq:methods-ansatz} the masses $r^2\sigma$ and $r\sigma$ are the constants~$\Sigma$. There is no Weyl anomaly in three dimensions, so the determinants in the two frames agree up to local terms: those of~\eqref{eq:app-div} and a term proportional to the length of the line.

A circular line is mapped to the boundary of $H^2$ in global coordinates, $ds^2=du^2+\sinh^2u\,dt^2$, where $t$ is the angle along the line. Cut off at $u=U$,
\begin{equation}\label{eq:app-volH2}
{\rm vol}(H^2)=2\pi(\cosh U-1)=2\pi\sinh U-2\pi+\mathcal{O}(e^{-U})~.
\end{equation}
The first term grows like the length of the line in units of the cutoff and is removed by a counterterm on the line, which leaves ${\rm vol}(H^2)=-2\pi$. Since $\log\langle L\rangle=-N_f\,{\rm vol}(H^2)\,(V-V_0)$ on a conformal saddle, this gives~\eqref{eq:methods-V}.

On $H^2$ with the metric $(d\tau^2+dr^2)/r^2$, the normalizable eigenfunctions of $-\nabla^2$ form the principal series, $-\nabla^2=\frac14+p^2$ with $p\ge0$, and their Plancherel density per unit area is~\cite{Camporesi:1990wm}
\begin{equation}\label{eq:harm-mu}
\mu(p)=\frac{p\tanh\pi p}{2\pi}~.
\end{equation}
For example, the coincident propagator of a scalar in the mode~$m$ is $\int_0^\infty dp\,\mu(p)/(p^2+\nu_m^2)$, with $\nu_m$ of~\eqref{eq:methods-nu}.

The fluctuation of the gauge field decomposes as
\begin{equation}\label{eq:harm-hodge}
\delta a^{(1)}=b\,d\varphi+d\omega+\star d\xi+h~,
\end{equation}
where $b$, $\omega$ and~$\xi$ are functions on $H^2\times S^1$, the exterior derivative and the Hodge star~$\star$ act on~$H^2$, and $h$ is a square-integrable harmonic one-form on~$H^2$. The holonomy fluctuation~$b$ and the electric potential~$\xi$ decompose into the principal series. The harmonic one-forms form the two discrete series of $SL(2,\R)$, with density $1/2\pi$ per unit area; they are a separate sector, on which stability must be checked as well. In the sector of transverse spin~$\ell$, a gauge transformation with parameter $\omega'\propto e^{i\ell\varphi}$ shifts $\omega$ by~$\omega'$ and $b$ by $i\ell\omega'$, and it rotates the charged field, $\delta\Phi\to\delta\Phi+2i\omega'\Phi$. At $\ell=0$ it does not act on~$b$, which is therefore gauge invariant. In every sector we fix the gauge by setting $\omega=0$. The Faddeev-Popov operator is then the Laplacian of~$H^2$, which does not depend on the line. With a Higgs field this gauge leaves the phase of~$\delta\Phi$, which carries the longitudinal mode of the photon.

When the line breaks $\mathsf{CT}$ and $\mathsf{CR}$, the holonomy fluctuation and the electric potential mix. The mixing $\tilde K_{b\mathcal E}=\tilde K_{\mathcal E b}$ is imaginary, because the electric potential couples to the charge density as an imaginary chemical potential. Eliminating~$\xi$ by its equation, which is Gauss's law, gives
\begin{equation}\label{eq:methods-schur}
\tilde K_{\rm phys}=\tilde K_{bb}-\frac{\tilde K_{b\mathcal E}\tilde K_{\mathcal E b}}{\tilde K_{\mathcal E\mathcal E}}=\tilde K_{bb}+\frac{|\tilde K_{b\mathcal E}|^2}{\tilde K_{\mathcal E\mathcal E}}~,
\end{equation}
with $\tilde K_{\mathcal E\mathcal E}>0$, so the elimination can only raise the kernel of the holonomy.

When a kernel is negative on $0\le p<p_0$, wave packets built from $r^{1/2}\cos(p\log r)$ with $p<p_0$ are normalizable per unit time and lower the action. For configurations that do not depend on~$\tau$, a range of radii that spans $L$ e-folds contains about $p_0L/\pi$ such negative modes, so the instability grows with the range of scales.

The kernel~$K$ of~\eqref{eq:methods-S2} commutes with the isometries of $H^2\times S^1$, so it is diagonal in the transverse spin~$\ell$ and in the representations of $SL(2,\R)$. On the principal series it is a matrix $\tilde K_\ell(p)$ in the collective fields. A mode that behaves as $r^{\hat\Delta}$ near the line has $-\nabla^2=\hat\Delta(1-\hat\Delta)$, so the defect operators of transverse spin~$\ell$ are the zeros of $\det\tilde K_\ell$ continued to $p^2=-(\hat\Delta-\frac12)^2$. The two roots $\hat\Delta$ and $1-\hat\Delta$ are the two falloffs of the same mode, and the boundary condition selects one of them. The field~$\sigma$ of scalar QED$_3$ is eliminated by its equation before the sign of the kernel is examined.

The Gaussian integral over the collective fields gives $V_1=\frac12\log\det K$ per unit area of~$H^2$ in~\eqref{eq:methods-logg1}: the integral over the principal series, with the density~\eqref{eq:harm-mu}, of $\frac12\log\det\tilde K_\ell(p)$ summed over~$\ell$, the corresponding sum over the harmonic one-forms of the gauge field, and the ghosts in gauges where they depend on the line. $V_{1,0}$ is the same quantity on the trivial line. Differences of $V_1$ between lines are finite, but their sum over~$\ell$ and integral over~$p$ can converge only conditionally. They must then be cut off together: the covariant cutoff above is a function of the Laplacian, with eigenvalues $\frac14+p^2+\ell^2$, so it cuts off $\ell$ and~$p$ together, while separate cutoffs on~$\ell$ and on~$p$ give a different constant. Corrections of $\mathcal{O}(1/N_f)$ to the dimensions of defect operators need the cubic and quartic vertices of the collective fields as well; where we use them, the theory sections state where they come from.

\section{Fermions at \texorpdfstring{$\pi$}{pi} Flux}\label{app:dirac}\label{app:paired}

With a Higgs field~$\Phi$ we use the Nambu basis
\begin{equation}\label{eq:app-nambu}
\Psi_i=\big(\psi_i,\,-i\,Y_{ij}\,\gamma^2\bar\psi_j^T\big)~,\qquad \mathcal D=\begin{pmatrix}\gamma^\mu(\partial_\mu-ia_\mu) & \Phi\\ \Phi^* & \gamma^\mu(\partial_\mu+ia_\mu)\end{pmatrix}~,
\end{equation}
so that the fermion terms of~\eqref{eq:hyqed-L} are $\frac i2\bar\Psi_i\mathcal D\Psi_i$ with $\bar\Psi_i=\big(\bar\psi_i,\,-i\,Y_{ij}\,\psi_j^T\gamma^2\big)$. The basis lists every fermion twice, once as $\psi_i$ and once through its conjugate, so $\Gamma=-\frac12\log{\rm Det}\,\mathcal D$. A gauge transformation $a^{(1)}\to a^{(1)}+d\omega$, $\Phi\to e^{2i\omega}\Phi$ conjugates~$\mathcal D$ by $e^{i\omega\tau_3}$, where $\tau_3$ is the Pauli matrix on the Nambu index, so~$\Gamma$ is gauge invariant.

\subsection{Boundary Conditions from the Tube}

How a microscopic line selects its boundary condition follows from the zero-energy radial equation of the singular mode in the tube~\cite{Alford:1989ie,Hagen:1989vm}, which is a first-order flow of the reflection matrix~\eqref{eq:hyqed-R} along the radius. Without pairing, $V=0$ and it is a flow of~$W$. The simplest definition is a smooth flux tube of radius~$\epsilon$ in which the fermions are massless and have no other couplings (section~\ref{ssec:uv-data}). It gives $W=-\mathbf 1$, that is, $L[\pi]$, for every profile of the flux~\cite{Milstein:2010mt}. A constant flavor potential~$A_0$ in the region where the flux is complete rotates it to $W=-\exp\big(2i\int A_0\,dr\big)$, so every~$W$ is realized. A mass~$M$ in a core of radius~$\epsilon$, with the flux at its wall, gives
\begin{equation}\label{eq:qed-core}
\theta=\pi+2\arctan\frac{I_1(M\epsilon)}{I_0(M\epsilon)}~,
\end{equation}
where $\chi_+$ is the incoming and $\chi_-$ the outgoing wave. It interpolates between the smooth flux tube at $M=0$ and the current-free lines $L[\mp\frac\pi2]$ as $M\epsilon\to\pm\infty$.

With pairing, the radial equation is a flow of the full matrix~\eqref{eq:hyqed-R}. A Higgs field of winding~$w$ conserves $J_z-\frac w2Q$, where $J_z$ is the angular momentum, so only $w=1$ pairs the singular mode with itself. A core that acts on a single flavor always ends on a normal boundary condition, since the pair operator $\chi_+\chi_-$ of one flavor vanishes on $\chi_+=e^{i\theta}\chi_-$. We have checked this statement numerically on random cores. A core in which the condensate of~$\Phi$ winds once, and in which a mass distinguishes $\psi_j$ from~$\psi_{N+j}$, gives the paired boundary condition. We construct it in section~\ref{app:paired-tube}.

Outside the tube, in the Majorana basis of the singular modes, the boundary condition splits into sectors, each labeled by a phase~$\theta$, which at zero energy runs as
\begin{equation}\label{eq:app-paired-flow}
r\frac{d\theta}{dr}=-2s(r)\cos\theta
\end{equation}
at $a_\varphi=\frac12$ for any Higgs profile $\Phi=s(r)\,e^{i\varphi}/r$. The paired boundary condition is its fixed point $\theta=\frac{3\pi}2$, and for constant $s>0$ nearby boundary conditions approach it as~$r^{-2s}$.

\subsection{The Tube of the Paired Lines}\label{app:paired-tube}

The paired lines of section~\ref{ssec:hyqed-lines} are defined by a tube of radius $\epsilon\ll1/y^2,1/\lambda$ with a center of radius $r_1<\epsilon$ (figure~\ref{fig:hyqed-tube}):
\begin{itemize}
    \item {\it Flux:} The flux~$\pi$ sits at $r=r_1$.
    \item {\it Mass:} For $r<r_1$ the fermions have the mass term $i\bar\psi M\psi$ with
    \begin{equation}\label{eq:app-tube-mass}
    M={\rm diag}(m_1,\ldots,m_N,-m_1,\ldots,-m_N)~,\qquad |m_j|\,r_1\gg1~.
    \end{equation}
    \item {\it Potential:} For $r_1<r<\epsilon$ the Higgs field has the additional potential $-\frac{N}{y^2}\frac{v}{\epsilon^2}\,|\Phi|^2$ with $v>0$, in which it condenses as $\Phi=|\Phi|\,e^{i\varphi}$.
\end{itemize}
Nothing is imposed at the wall $r=\epsilon$. The signs of the masses decide between $L_e$ and~$L_m$~\eqref{eq:app-tube-class}.

At $r=r_1$ the partners have the phases $\theta_j$ and $\theta_{N+j}=2\pi-\theta_j$ of~\eqref{eq:qed-core}. Integrating their zero-energy equation through the condensate, with $\vartheta=0$ and $\varrho=\int_{r_1}^\epsilon|\Phi|\,dr$, we find at the wall
\begin{equation}\label{eq:app-tube-wall}
\chi_{j,+}=\frac{e^{i\theta_j}\,\chi_{j,-}+\big(1-e^{i(\theta_j-\theta_{N+j})}\big)\sinh\varrho\,\cosh\varrho\;\chi_{N+j,-}^*}{\cosh^2\varrho-e^{i(\theta_j-\theta_{N+j})}\sinh^2\varrho}~.
\end{equation}
For $|m_j|\,r_1\gg1$ the two phases differ by~$\pi$, and the coefficients become $e^{i\theta_j}/\cosh2\varrho$ and $\tanh2\varrho$. This is the paired boundary condition up to corrections of $\mathcal{O}(e^{-2\varrho})$, which decay outside the tube as~$r^{-2s}$~\eqref{eq:app-paired-flow}. Without the mass the two phases agree and the second term vanishes: a tube that preserves $SO(2N)$ cannot produce the anomaly~\eqref{eq:hyqed-w2}.

The sign of~$m_j$ decides whether the zero mode of the $j$-th pair in the tube is filled. On the sphere around an endpoint this gives the tube the charge $q_j=\frac12\,{\rm sgn}(m_j)$, as we have confirmed numerically. We take the exterior flux to cancel the tube flux, so by~\eqref{eq:hyqed-selection} the total flavor charge is even,
\begin{equation}\label{eq:app-tube-gauss}
\sum_{j=1}^N\Big(c_j^\dagger c_j-\tfrac12+\tfrac12\,{\rm sgn}(m_j)\Big)\in2\Z\qquad\Longrightarrow\qquad(-1)^F={\rm sgn}(m_1\cdots m_N)~,
\end{equation}
which gives~\eqref{eq:app-tube-class}.

We have solved the gap equation~\eqref{eq:hyqed-gap} with the well included, from $r=r_1$ to the IR. The holonomy stays~$\frac12$, the condensate extends out of the tube, and $s(r)$ settles to~$s_0$ independently of $\epsilon$, $\lambda_4$ and~$v$. Even an arbitrarily weak well suffices, since the tube without it violates~\eqref{eq:hyqed-phi-unstable}.

\subsection{Kernels}

After the Weyl map, each angular channel $j\in\Z+\frac12$ is a two-dimensional Dirac fermion on~$H^2$ with the mass~$\nu_j$ of~\eqref{eq:methods-nu}. At $\pi$-flux with $\Sigma=\Phi=0$, the mode $j=\frac12$ is massless, and with the boundary condition $\chi_+=e^{i\theta}\chi_-$ its propagator $(\gamma^\mu D_\mu)^{-1}$ at geodesic distance~$u$ in parallel frames~\cite{Camporesi:1995fb} is
\begin{equation}\label{eq:app-Stheta}
S_\theta=\frac{\gamma^{\hat u}}{4\pi\sinh(u/2)}-\frac{\sin\theta-i\cos\theta\,\gamma^\varphi}{4\pi\cosh(u/2)}~,
\end{equation}
where $\hat u$ points from source to observation point. The phase enters only through the second, reflected, part. The kernels of~\eqref{eq:methods-S2} are one-loop bubbles of these propagators, normalized to $2\pi$ times the one-flavor polarization. At large $q=\sqrt{\frac14+p^2+\ell^2}$ the transverse photon and $\sigma$ kernels approach $\pi q/8$ and $\pi q/4$, respectively. A bubble is a function of~$u$, and its eigenvalue on the principal series is its spherical transform; for powers of $w=\cosh^{-2}(u/2)$,
\begin{equation}\label{eq:app-MF}
T[w^a](p)=2\pi\int_0^\infty du\,\sinh u\;w^a\,P_{-\frac12+ip}(\cosh u)=\frac{4\pi\,|\Gamma(a-\frac12+ip)|^2}{\Gamma(a)^2}~,
\end{equation}
where $P_{-\frac12+ip}$ is the Legendre function, and the integral converges for $a>\frac12$.

The bubble of two reflected parts is proportional to~$w$, with $T[w]=4\pi^2/\cosh\pi p$. It gives the terms in $1/\cosh\pi p$ of~\eqref{eq:qed-Keff} and~\eqref{eq:qedgn-K}, weighted by the averages of $\sin^2\theta$ for the holonomy, of $\cos^2\theta$ for~$\sigma$, and of $\sin\theta\cos\theta$ for their mixing. The rest of each kernel does not depend on~$\theta$: $K_{\rm std}$ is the holonomy kernel for $\theta\in\{0,\pi\}$, $K_\sigma$ is the kernel of~$\sigma$ for $\theta=\pm\frac\pi2$, and the electric potential~$\xi$ of~\eqref{eq:harm-hodge}, which carries the electric field along the line, has the kernel $\tilde K_{\mathcal E\mathcal E}=(\frac14+p^2)\,K_{\mathcal E}$. Its mixing with the holonomy is a contact term, $i s_1/\pi$, which through~\eqref{eq:methods-schur} gives the last term of~\eqref{eq:qed-Keff}. These parts need the sum over all channels: we transform each bubble numerically, sum the channels up to $|j-\frac12|=30$, and complete the sum by its expansion at large~$|j|$. Besides $K_{\rm std}(0)$ of~\eqref{eq:qed-stable}, this gives $K_{\mathcal E}(0)=0.35711$ and $K_\sigma(0)=0.44097$. At $p=\frac i2$, where the fluctuations are constant on~$H^2$, the kernels take the exact values $K_{\rm std}=\frac1{2\pi}$ and $K_{\mathcal E}=K_\sigma=\frac1\pi$, which the continuation of the numerical kernels reproduces.

At $\mathcal{O}(N_f^0)$ the current-free lines differ only through the photon, which couples to sums over the flavors. A flavor with phase~$\theta$ enters these sums through its condensate $4\pi^2r^2\langle i\bar\psi\psi\rangle=\sin\theta$, which mixes the holonomy with~$a_\tau$, and through $\sin^2\theta$ in its holonomy kernel. Since $\sum_i\cos\theta_i=0$, the kernels and the potential~$V_1$ therefore depend on~$W$ only through the averages $s_1$ and~$s_2$ of~\eqref{eq:qed-s}. By the Cauchy-Schwarz inequality they lie in the triangle $s_1^2\le s_2\le1$ of figure~\ref{fig:qed-stability}, whose edges are
\begin{itemize}
    \item $s_1=0$: represented by the $\mathsf T$-family of pairs $(\theta,\theta+\pi)$;
    \item $s_2=s_1^2$: the $\mathsf C$-family, in which all $\sin\theta_i$ are equal, made of pairs $(\theta,\pi-\theta)$;
    \item $s_2=1$: the lines $L[(\frac\pi2)^p,(-\frac\pi2)^q]$, with $s_1=(p-q)/N_f$.
\end{itemize}
Lines that mix these sets of phases fill the interior as $N_f\to\infty$. For $N_f=2$ the condition $\cos\theta_1+\cos\theta_2=0$ allows only the two families.

Gauss's law has to be imposed on the fluctuations, as in~\eqref{eq:methods-schur}. With $a_\tau$ held at zero, the holonomy kernel of $L[\pm\frac\pi2]$ would be $K_{\rm std}-1/\cosh\pi p$, which is negative for $p<0.574$. These negative modes are spurious: eliminating~$a_\tau$ adds the last term of~\eqref{eq:qed-Keff}, and the kernel becomes positive. The same elimination is needed in the second variation of the radial saddles of section~\ref{ssec:qed-flows}.

\subsection{Paired Lines}

With $\Phi=s\,e^{i\varphi}/r$ the Nambu operator~\eqref{eq:app-nambu} decomposes into channels labeled by~$j$, in each of which the pairing acts as a mass~$s$. The exponents are therefore $\frac12\pm\nu_j$ with $\nu_j=\sqrt{(j-\frac12)^2+s^2}$, as for a condensate $\Sigma=s$ in~\eqref{eq:methods-nu}, and for $s<\frac12$ only the singular mode $j=\frac12$, with $\nu=s$, admits a choice of boundary condition. The saddle-point equation $P=0$ of~\eqref{eq:methods-conformal} is the gap equation
\begin{equation}\label{eq:app-gap}
s=\int_0^\infty dk\,\frac{k}{E}\big(\coth\pi k\,\coth\pi E-1\big)~,\qquad E=\sqrt{k^2+s^2}~,
\end{equation}
whose only root, $s_0=0.3135856$, gives~\eqref{eq:hyqed-LeLm}; it equals $|\Sigma_*|$ of~\eqref{eq:qedgn-cloud}. The kernel of the fluctuations of~$\Phi$, in the sector of transverse spin~$\ell$ counted from the winding of~$\Phi$, is built from the Nambu propagators in the same way. Its zeros are the defect operators of~\eqref{eq:hyqed-spectrum}, and the two-fermion defect states appear as its poles. At $p=0$ the kernels of the holonomy and of the amplitude of~$\Phi$ on the paired lines are $0.1558$ and~$0.1278$, and the holonomy does not mix with~$a_\tau$.

\section{Numerical Methods}\label{app:sqed}\label{app:sphere}

This appendix describes how we solve the saddle-point equations of sections~\ref{ssec:screened} and~\ref{ssec:sphere}. The profiles depend on one coordinate, so the operators of~\eqref{eq:methods-Gamma} split into ordinary differential operators, one for each angular momentum. We find the profiles by Newton's method, and we compute every subtraction with the same regulator as the determinant.

\subsection{Radial Flows}

{\it Scalars:} We discretize $\log r$ with spacing $h=0.2$ and the angle around the line with $n_\varphi=24$ sites. The mode~$m$ then has the angular momentum $\frac{n_\varphi}\pi\sin\frac{\pi(m-a_\varphi)}{n_\varphi}$, which respects large gauge transformations. The direction along the line stays continuous, and the energy per unit length is the sum of the frequencies of all modes minus that of the vacuum, with the critical coupling fixed such that the vacuum has $\Sigma=0$. The profiles are linear in~$\log r$ between neighboring sites, from the tube at $\lambda\epsilon=e^{-4}$ to $\lambda r=e^{14}$ or beyond. At the outer end $\Sigma=0$, while the holonomy is free, so its value far from the line is a result. For the $\pi$-flux line this gives
\begin{equation}\label{eq:app-rs}
\begin{array}{c|ccccccccc}
\lambda/\lambda_4 & 0 & 10^{-2} & 10^{-1} & 1 & 10 & 10^2 & 10^3 & 10^4 & \infty\\ \hline
\lambda r_s & 104.8 & 105.0 & 106.7 & 118.4 & 170.1 & 318.8 & 588.2 & 797.3 & 863.3
\end{array}
\end{equation}
and the second variation around each of these screened saddles is positive. At $\lambda/\lambda_4=0$ the lattices with $n_\varphi=36$ and~$48$ give $\lambda r_s=106.9$ and~$107.6$, and $h=0.1$ gives~$105.3$. Refining $h$ and~$1/n_\varphi$ together gives the continuum limits $\lambda r_s\approx115$ and $1.4\times10^3$ at $\lambda/\lambda_4=0$ and~$\infty$; figure~\ref{fig:sqed-potential}b,c shows $h=\frac1{40}$, $n_\varphi=192$. A rescaling of~$r$ requires the energy of the scalars, relative to the $\mathsf C_\pi$-symmetric profile, to be $-2$ times that of the Maxwell and quartic terms, and all saddles obey this to a relative accuracy of $3\times10^{-4}$. In figure~\ref{fig:sqed-phases} the open symbols are the continuum limits of~$m_c$ obtained in the same way, from eight lattices at $\lambda/\lambda_4=0$ and~$\infty$ and from four at $1$ and~$10^2$.

With the alternate boundary condition for a fraction $0.1$ or~$0.3$ of the flavors, at $\alpha=0.3$ and~$0.4$, the holonomy also decreases toward zero. In eight of the ten flows that we computed the alternate flavors bind a state, so the saddle is unstable, and the other two did not converge. We have not determined where these lines end. At the critical point, homogeneous saddles with alternate flavors and nonzero holonomy exist only for $0.395<\alpha<0.605$, and all those that we have examined are unstable.

{\it Fermions:} For each mode and each imaginary frequency the Dirac equation is a linear system for two components, whose ratio obeys a first-order equation in~$\log r$. We integrate this equation from the tube outward and from the outer end inward. The two solutions give the propagator at coincident points, and its integral over the frequency gives the sources of~\eqref{eq:methods-ampere} and the charge density. The phase~$\theta_i$ enters only as the initial value of the ratio in the singular mode. We add the modes in the pairs that $\mathsf C_\pi$ exchanges. The sum over the terms linear in $a_\varphi-\frac12$ and~$\Sigma$ is known in closed form and contains the critical coupling, and the remainder converges. When the profiles of a line induce a charge density, we solve Gauss's law for the electric potential together with the other equations. For constant profiles the current agrees with~\eqref{eq:qed-CJ} to~$10^{-8}$. Extrapolating in the number of pairs and in~$h$ gives $\lambda r_s=21.77(1)$ for~$L[\pi]$.

With the Higgs field the spinors have four components, and the ratio becomes a $2\times2$ matrix. An independent computation on a staggered lattice in~$\log r$ with spacing $\frac14$, $\frac18$ and~$\frac1{16}$ agrees with the profile~$s(r)$ up to $0.016$, $0.004$ and~$0.001$.

\subsection{Pierced Sphere}

In each sector of fixed angular momentum we expand the spinors in Jacobi polynomials of~$\cos\theta$, multiplied by the powers of $\sin\frac\theta2$ and $\cos\frac\theta2$ that the boundary conditions at the two poles prescribe. The boundary conditions at the puncture are then exact, and we need no cutoff there. In the regularization of appendix~\ref{app:determinants} the energy of one fermion flavor with the levels~$E_n$ is
\begin{equation}\label{eq:app-sphere-E}
\begin{aligned}
E_\Lambda&=-\frac12\sum_n\mathcal F_\Lambda(|E_n|)+\sum_nf_nE_n+\frac{\Lambda}{4\pi^{3/2}}\int d\Omega\,\big(\Sigma(\theta)^2-\mu(\theta)^2\big)~,\\
\mathcal F_\Lambda(E)&=E\,{\rm erfc}(E/\Lambda)-\frac{\Lambda}{\sqrt\pi}\,e^{-E^2/\Lambda^2}~.
\end{aligned}
\end{equation}
Here $f_n$ is the change of the filling of the $n$th level relative to the filled negative-energy levels, as required by Gauss's law, and $a_t=i\mu(\theta)$ is the electric potential, which is present when the line breaks the reflection of section~\ref{ssec:sphere}. Since $\mathcal F_\Lambda'(E)={\rm erfc}(E/\Lambda)$, the levels well above~$\Lambda$ do not contribute to the saddle-point equations. The last term removes the mass divergence of~\eqref{eq:app-div} and the term quadratic in~$\mu$ that the cutoff induces. For paired fermions the $E_n$ are the levels of the Nambu Hamiltonian, the factor is $-\frac14$, and $|\Phi|^2$ replaces~$\Sigma^2$.

The profiles are
\begin{equation}\label{eq:app-sphere-A}
A(\theta)=A(0)+\big(A(\pi)-A(0)\big)\sin^2\tfrac\theta2+\sin^2\theta\sum_{k=0}^{P-1}a_kP_k(\cos\theta)~,\qquad \mu(\theta)=\sum_{k=1}^{P}\mu_k\big(P_k(\cos\theta)-1\big)~,
\end{equation}
with the Legendre polynomials~$P_k$, and correspondingly for $\Sigma(\theta)$ and~$H(\theta)$, whose first term obeys~\eqref{eq:methods-puncture} and has the required zero at the smooth pole. At the saddle the energy is stationary in all coefficients. Stationarity in~$\mu_k$ is Gauss's law. We insert $E_\Lambda$ in~\eqref{eq:methods-Dend} and extrapolate with a constant, $1/\Lambda$ and~$1/\Lambda^2$ (and~$1/\Lambda^3$ in~\eqref{eq:app-sphere-P}) over $12\le\Lambda\le32$. A condensate at the puncture adds a term $\log\Lambda/\Lambda$, which we include in the fit. For the paired lines we instead combine the cutoffs $\frac\Lambda4$, $\frac\Lambda2$ and~$\Lambda\le32$ such that the two leading corrections cancel.

For the endpoints~\eqref{eq:qed-Dend} of QED$_3$ the result depends on the number~$P$ of functions as
\begin{equation}\label{eq:app-sphere-P}
\begin{array}{c|c|ccc|c|ccc}
 & L[\pm\frac\pi2] & \multicolumn{3}{c|}{\mathsf C\text{-family}} & L[(0)^{N_f/2},(\pi)^{N_f/2}] & \multicolumn{3}{c}{\mathsf T\text{-family}}\\
P & & 70^\circ & 45^\circ & 20^\circ & & 10^\circ & 15^\circ & 25^\circ\\ \hline
4 & 0.1345 & 0.1158 & 0.0981 & 0.0877 & 0.0850 & 0.0842 & 0.0831 & 0.0796\\
7 & 0.1345 & 0.1158 & 0.0981 & 0.0875 & 0.0849 & 0.0840 & 0.0829 & 0.0792\\
10 & 0.1345 & 0.1158 & 0.0981 & 0.0875 & 0.0848 & 0.0839 & 0.0828 & 0.0790\\
14 & 0.1345 & 0.1158 & 0.0981 & 0.0875 & 0.0848 & 0.0839 & 0.0827 & 0.0788
\end{array}
\end{equation}
The $\mathsf T$-family converges most slowly. Near the puncture the fluctuation of $A(\theta)$ falls off as $\theta^{\hat\Delta}$, with $\hat\Delta$ the lowest dimension of a holonomy operator, which decreases to $\frac12$ at the instability, and the functions in~\eqref{eq:app-sphere-A} contain only even powers of~$\theta$. For the endpoint of~$L_e$ with $|q_\CM|=\frac12$, increasing $\Lambda$ from~$16$ to~$32$ and $P$ from~$6$ to~$8$ changes the energy per flavor by~$1.4\times10^{-5}$.

Two checks test the regulator. On the smooth sphere with flux one and two, whose states are the local monopole operators~\cite{Borokhov:2002ib,Pufu:2013vpa,Dyer:2015zha}, the energy~\eqref{eq:app-sphere-E} gives the dimensions $0.265096\,N_f$ and $0.673153\,N_f$, in agreement with~\cite{Pufu:2013vpa,Dumitrescu:2026vre}. On the sphere pierced twice, the response of the energy of $L[\pm\frac\pi2]$ to a change of~$\Sigma$, integrated from $0$ to~$\Sigma_*$ of~\eqref{eq:qedgn-cloud}, gives $2\pi\,\Delta V=-0.17768(10)$, against $-0.177681$ for the homogeneous saddle on $H^2\times S^1$.

The $\mathcal{O}(N_f^0)$ terms of table~\ref{tab:hyqed-monopoles} are $\frac12\log\det$ of the transverse photon kernel and $\log\det$ of the kernel of the complex Higgs field on $S^2\times\R$ around the monopole, relative to the vacuum~\cite{Pufu:2013vpa,Dupuis:2021flq}. With gauge charge two the Higgs harmonics start at $l=q_\CM$, with eigenvalues $l(l+1)-q_\CM^2$ of the Laplacian. We cut off the modes smoothly in $l(l+1)+\omega^2$ at~$L^2$ and extrapolate from $L=32$ to~$96$. The errors are the changes under other cutoffs, fits and vacuum subtractions. Without the Higgs field this reproduces the QED$_3$ values of~\cite{Dupuis:2021flq} within $10^{-5}$, and with the neutral kernel their values of eq.~(7.10) within $5\times10^{-5}$.

The $\mathcal{O}(N_f^0)$ terms of the endpoints of QED$_3$ in section~\ref{ssec:qed-conformal} and of GNQED$_3$~\eqref{eq:qedgn-Dend} are $\frac12\log\det$ of the kernel of the photon, and of~$\sigma$ in GNQED$_3$, with Gauss's law imposed, on the three spheres of~\eqref{eq:methods-Dend} at the leading filling, with the same cutoff and $8\le L\le16$. For $L[\pm\frac\pi2]$ in QED$_3$ the condensate at the puncture adds a tail $\log L/L$, whose coefficient we fix from the leading-order saddle. The errors are the changes under other cutoffs and fits. In GNQED$_3$ the value at $L=16$ is $0.36$ to~$0.37$ and still rises by $0.004$ per unit of~$L$, and the fits give $0.42$ to~$0.45$.

\section{The Halon on the Fuzzy Sphere}\label{app:fuzzy}

We regularize the $O(2)$ Wilson-Fisher fixed point on the fuzzy sphere~\cite{Zhu:2022gjc}, with the Hamiltonian and the couplings of~\cite{Guo:2025odn}. A spin-$\frac12$ impurity at a pole couples to the order parameter~$\phi$ on the orbital at that pole through $h\,(S^-\phi_++S^+\phi_-)$. This coupling preserves the $U(1)$ symmetry, under which the impurity carries charge~$S^z$, the charge conjugation~$\mathsf C$ and the rotations about the axis. The coupling $S^z$ is odd under~$\mathsf C$ and needs no tuning. A straight line through the origin pierces the sphere at both poles, so the states with an impurity at each pole are the defect operators of the halon~\cite{Hu:2023ghk}. The states with a single impurity have half-integer charge and give the endpoint, with $\Delta_{\rm end}=\big(E_{1}-\frac12(E_0+E_2)\big)/v$ in terms of the ground-state energies with $0$, $1$ and~$2$ impurities. The speed~$v$ is fixed by the stress tensor of the bulk, at $\Delta=3$. With this calibration the bulk order parameter has $\Delta_\phi=0.515$ at $N_{\rm orb}=11$, and the displacement operator lies at $1.987$. Calibrating with the conserved current instead shifts all dimensions by about $3\%$, which does not affect their ratios.

We compute~$g$ from the overlaps of the ground states with zero, one and two impurities~\cite{Zhou:2023fqu}, normalized so that a decoupled spin has $g=2$. We use exact diagonalization for $N_{\rm orb}=4$ to~$11$ and DMRG~\cite{White:1992zz} with FuzzifiED~\cite{Zhou:2025liv} for $N_{\rm orb}=12$ and~$13$, with bond dimensions up to~$3000$, for couplings between $h=0.02$ and~$4$. At $h=1$ we find, with DMRG bond dimension~$3000$,
\begin{equation}\label{eq:app-fuzzy-g}
\begin{array}{c|cccccccccc}
N_{\rm orb} & 4 & 5 & 6 & 7 & 8 & 9 & 10 & 11 & 12 & 13\\ \hline
g & 1.243 & 1.262 & 1.276 & 1.287 & 1.295 & 1.303 & 1.309 & 1.315 & 1.320 & 1.324
\end{array}
\end{equation}
The approach to $N_{\rm orb}\to\infty$ is slow. Joint fits of three couplings with a common limit give corrections $\propto N_{\rm orb}^{-0.30}$ to~$N_{\rm orb}^{-0.375}$, which corresponds to an irrelevant defect operator of dimension $1.60$--$1.75$, close to the lowest $\mathsf C$-even neutral defect operator, at about~$1.7$. Fits in $1/N_{\rm orb}$ are therefore biased low. Two couplings bracket the limit: at $h=0.1$, $g$ rises to $1.429$ at $N_{\rm orb}=12$, and at $h=0.07$ it falls to $1.492$ at $N_{\rm orb}=13$. The joint fits give $1.46$--$1.49$, and we quote $g=1.46(3)$.

The sequences of the defect dimensions for different couplings approach their limits from different sides. We quote the values at the largest sizes for the couplings at which they are flattest, $\Delta_{\rm end}=0.068(4)$, $\hat\Delta(S^\pm)=0.138(12)$ and $\hat\Delta(S^z)=0.52(5)$. At fixed size and coupling the calibration cancels in ratios. We find $\hat\Delta(S^\pm)/\Delta_{\rm end}=2.10$--$2.16$ for $N_{\rm orb}=10$--$13$, $h=0.07,0.1$, and $\hat\Delta(S^z)/\Delta_{\rm end}=7.4(5)$. The first decreases with~$N_{\rm orb}$ at every coupling, so a limit of~$2$ is possible but not established.

Appendix~C of~\cite{Sarma:2026lte} finds $g\approx1.7$ for the same defect at $N_{\rm orb}=8$. The definition of~$g$ is the same, but their coupling corresponds to $h\approx0.04$ in our normalization. At $h=0.04$ and $N_{\rm orb}=8$ we find $g=1.666$ and reproduce eleven levels of their spectrum to $3\%$. At this coupling the impurity is still in the crossover from the free spin, with $g$ falling slowly from~$2$, far from the fixed point. The monodromy defects of the same bulk model studied in~\cite{Tang:2026kzf,Qian:2026lrp,Tang:2026xny} are dual~\cite{Metlitski:2007fu} to Wilson lines of fractional charge in the Abelian Higgs model, the electric counterparts of the vortex lines of this paper. The bulk spectrum of~\cite{Tang:2026xny} agrees with ours.

\bibliographystyle{JHEP}
\bibliography{refs}

\end{document}